\documentclass[journal]{IEEEtran}
\usepackage{braket}
\usepackage{ amsmath, amssymb, amsfonts}
\usepackage{amsthm}
\usepackage{indentfirst}
\usepackage{cases}
\usepackage{cite}
\usepackage{caption}
\usepackage{bm}
\usepackage{amsfonts,amsmath}
\usepackage{graphicx}
\usepackage{subfigure}
\usepackage{multirow}
\usepackage{xcolor}
\usepackage{amssymb}
\usepackage{setspace}
\usepackage{cases}
\usepackage{cite}
\usepackage{booktabs}
\usepackage{needspace}
\usepackage{bm}
\usepackage{amsfonts}
\usepackage{yhmath}
\ifdefined\pdfmapfile\pdfmapfile{+yhmath.map}\fi
\usepackage{graphicx}
\usepackage{multirow}
\usepackage{xcolor}
\usepackage{amssymb}
\usepackage{setspace}
\usepackage{gensymb}
\usepackage{bbm}
\usepackage{makecell}
\usepackage{textcomp}
\usepackage{url}
\usepackage[hidelinks]{hyperref}
\usepackage[english]{babel}

\allowdisplaybreaks

\usepackage{etoolbox}
\newcommand{\COneReferenceColor}[1]{
  \color{reviewtext}
  \ifstrequal{#1}{poe2009deployment}{\color{black}}{}
  \ifstrequal{#1}{poe2013design}{\color{black}}{}
  \ifstrequal{#1}{yen2006expected}{\color{black}}{}
  \ifstrequal{#1}{asadzadeh2013kcoverage}{\color{black}}{}
  \ifstrequal{#1}{kumar2008kcoverage}{\color{black}}{}
  \ifstrequal{#1}{zhang2005coverage}{\color{black}}{}
  \ifstrequal{#1}{kumar2007barrier}{\color{black}}{}
}
\AtBeginDocument{
  \let\COneOriginalBibitem\bibitem
  \renewcommand{\bibitem}[2][]{
    \COneReferenceColor{#2}
    \ifstrempty{#1}{\COneOriginalBibitem{#2}}{\COneOriginalBibitem[#1]{#2}}
    \COneReferenceColor{#2}
  }
}

\colorlet{reviewtext}{black}
\hypersetup{pdftitle={Traceable Geometric Analysis and Design of Multi-Sensor Coverage in Fixed Underwater Deployments},pdfauthor={Heyou Liu and coauthors},bookmarksnumbered=true}

\newtheorem{definition}{Definition}
\newtheorem{remark}{Remark}
\newtheorem{proposition}{Proposition}

\begin{document}

\title{{\color{black}Traceable Geometric Analysis and Design of Multi-Sensor Coverage in Fixed Underwater Deployments}}

\author{
Heyou Liu,~\IEEEmembership{Member, IEEE,} Jiajie Xu,~\IEEEmembership{Member, IEEE,} Yingquan Li,
Mohamed-Slim Alouini,~\IEEEmembership{Fellow,~IEEE}
\thanks{Heyou Liu, Jiajie Xu, and Mohamed-Slim Alouini are with the Computer, Electrical, and Mathematical Science and Engineering (CEMSE) Division, King Abdullah University of Science
		and Technology (KAUST), Thuwal 23955, Makkah Province, Saudi Arabia. Yingquan Li is with the National Mobile Communications Research Laboratory, School of Information Science and Engineering, Southeast University, Nanjing 211189, China. (e-mail:
		\{heyou.liu, jiajie.xu.1, slim.alouini\}@kaust.edu.sa, yingquan.li@seu.edu.cn)}
}

\maketitle

\begin{abstract}
\textcolor{black}{This paper investigates {\color{black}multi-sensor coverage in a preconfigured and fixed underwater sensor deployment} for nearshore surveillance, where an intrusion target appears at an arbitrary location and must not only be detected but also localized.} Leveraging the fact that practical sensing nodes often possess a non-negligible vertical sensing span, we model the three-dimensional (3D) sensing process using an equivalent planar geometry in which the horizontal deployment dominates the sensing overlap. {\color{black}We study regular triangular and square grids and a finite multi-layer circular deployment as complementary idealized baselines for periodic area coverage and radial expansion from a designated center.}
{\color{reviewtext}
{\color{black}
To parameterize the sensing geometry, we use the dimensionless ratio
} {\color{black}$x\triangleq R_p/R_i$, where $R_p$ denotes the perception radius and $R_i$ denotes {\color{black}the nearest-neighbor spacing in the triangular and square layouts or the radial layer spacing in the circular layout}.} We define the $k$th-order coverage probability $\mathrm{cp}_k(x)$ as the probability that a uniformly distributed target in the detection region is observed by exactly $k$ sensors.
}
{\color{black}
Using geometric partitions, we derive piecewise analytical expressions
} {\color{black}of $\mathrm{cp}_k(x)$ and localization-related metrics across distinct regimes of $x$, where the overlap topology changes.} {\color{black}
The resulting expressions identify thresholds for at-least-three-sensor observability and support sensing-radius and spacing selection under specified coverage requirements. A worked deployment example translates the normalized curves into physical sensing radii under an area requirement and a sensor budget.
}
{\color{black}
The proposed framework serves as a geometry-level network-planning tool for fixed nearshore surveillance, quantifying how the perception radius, {\color{black}deployment spacing}, deployment layout, and network scale affect detection and localizability, and providing interpretable design inputs for subsequent fusion and localization modules.}
\end{abstract}

\begin{IEEEkeywords}
\textcolor{black}{Underwater target localization, Underwater network deployment, UIoT, {\color{black}Multi-sensor coverage}, Coverage Probability.}
\end{IEEEkeywords}

\section{Introduction}

\subsection{Motivation}

Nearshore and continental-shelf waters host dense human activities and high-value marine industries (e.g., coastal recreation, marine ranching, and aquaculture) \cite{qiu2019underwater,jahanbakht2021internet
}. In these environments, intrusive and potentially dangerous marine organisms (e.g., sharks)  can trigger severe safety hazards and substantial economic losses \cite{morozs2023target}. Practical underwater protection therefore requires continuous surveillance together with fast and reliable localization of a target that may appear at an arbitrary location in the monitored region \cite{ghafoor2019overview}. This is fundamentally different from ad-hoc inspections: the sensing system must provide quantified region-wide detection and localizability guarantees under a fixed deployment.

A key engineering characteristic of many underwater sensing nodes is that they possess a non-negligible vertical sensing span. When this vertical span is sufficiently large relative to the local water depth, the three-dimensional (3D) sensing process can be accurately captured by an equivalent two-dimensional planar geometry, where the horizontal deployment becomes the dominant factor shaping sensing overlap and, consequently, {\color{black}multi-sensor coverage and geometric localizability} \cite{teymorian20093d}. This motivates a planar modeling and analysis framework for non-deep sea surveillance networks: it preserves the essential geometric structure of engineered deployments while enabling tractable and design-oriented performance evaluation \cite{xu2022coverage}.

{\color{black}
A practical planning question is how to choose the sensing radius or node spacing to meet prescribed coverage requirements in a fixed surveillance deployment. This question depends on the fractions of the surveillance region observed by different numbers of sensors. Established $k$-coverage studies provide the relevant foundations \cite{poe2009deployment,yen2006expected,asadzadeh2013kcoverage}. Monte Carlo simulation and numerical integration can evaluate these probabilities and support numerical parameter searches. The purpose of the present framework is to connect changes in coverage geometry to deployment requirements through explicit probability relations. Under a homogeneous planar disk model, we identify the radius-to-spacing thresholds at which the overlap structure changes and derive the coverage probabilities within the resulting regimes. This characterization explains how additional overlap redistributes area among coverage orders and affects detection and geometric localizability. The resulting relations provide a geometrically interpretable basis for determining which parameter intervals satisfy prescribed coverage requirements within the analyzed range. Numerical evaluation complements this analysis by checking finite deployments and evaluating configurations outside the closed-form cases.
}

{\color{black}
For this planning problem, we study
} {\color{black}a preconfigured and fixed underwater sensor deployment} {\color{black}for non-deep sea areas and} {\color{black}
quantify the probability that a randomly located target is observed by at least one sensor or by at least three sensors.
} {\color{black}We consider regular triangular and square grids and a finite multi-layer circular deployment as complementary idealized baselines. The triangular layout represents staggered sensor placement on an equilateral triangular lattice, whereas the square layout represents deployment along orthogonal rows and columns. The circular layout represents concentric placement around a designated monitoring center, with the network expanded by adding sensor rings. The two grids provide distinct periodic neighborhood and overlap structures, while the circular layout captures finite radial expansion and a circular monitoring boundary. Their representativeness is therefore limited to these deployment categories. They provide analytically tractable references for comparing local coverage geometry and finite-network effects, without implying an exhaustive description of practical underwater deployments.

}
{\color{black}
This work focuses on geometry-level sensing coverage and localizability analysis for a preconfigured and fixed underwater surveillance network. {\color{black}The analysis characterizes the number of sensing disks covering a uniformly located target and the resulting multi-sensor observability.} Accordingly, the design quantities considered in this work are the deployment layout $\mathcal T$, the {\color{black}deployment spacing} $R_i$, the perception radius $R_p$, the normalized ratio $x=R_p/R_i$, and the network-scale parameter $N$. Protocol design, packet-level networking, and estimator implementation are complementary stages that can use the proposed geometric planning results as analytical inputs.
}

{\color{black}
We use the standard dimensionless ratio $x\triangleq R_p/R_i$ and the exactly-$k$ coverage probability $\mathrm{cp}_k(x)$ to describe the overlap distribution. For a uniformly distributed target, this probability equals the fraction of the detection region covered by exactly $k$ sensing disks. Its sums give the probabilities of at-least-one-sensor detection and at-least-three-sensor observability. Here, the latter is a geometric screening metric for localization. It does not quantify the error of a localization estimator. For deployment selection, the normalized requirements must be converted back to physical radii or spacing, with the intended area, node budget, and boundary geometry specified.
}

\subsection{Related Work}
{\color{black}
\textit{Coverage multiplicity, critical coverage, connectivity, and barriers.}
Multi-coverage is an established topic in sensor-network analysis. For square-grid and Tri-Hexagon Tiling (THT) deployments, the relative frequencies of exactly-$k$-covered points have been calculated using geometric coverage maps, and coverage has been examined together with energy consumption and delay \cite{poe2009deployment}. The disk-sensing analysis in that study sets the sensing radius equal to the unit-cell side length, corresponding to $x=1$ here. Our square-cell expressions reproduce the reported coverage-area fractions at $x=1$ and characterize their variation over the three overlap regimes in $0<x\le1$. THT should be distinguished from the triangular lattice in this paper. Periodic triangular- and square-cell exactly-$k$ areas at $x=1$ have also been given in a subsequent dissertation \cite{poe2013design}. Thus, the triangular fixed-radius case has a precedent as well. The present analysis describes the radius-dependent overlap regimes. For random deployments, expected $k$-coverage has been analyzed with border effects included \cite{yen2006expected}. For triangular, square, and hexagonal regular deployments, bounds on the sensor spacing required to cover every point by at least $k$ sensors have been derived \cite{asadzadeh2013kcoverage}. These studies show that neither coverage multiplicity nor radius-to-spacing normalization is, by itself, a new analytical concept.

The coverage event also matters. Critical conditions for full-area $k$-coverage have been established for grid, uniform-random, and Poisson deployments with independently active sensors \cite{kumar2008kcoverage}. This all-points guarantee differs from an area fraction for a uniformly located target. Complete sensing coverage has been related to connectivity under explicit assumptions on the communication and sensing radii, and a density-control algorithm has been developed \cite{zhang2005coverage}. For intrusion detection, $k$-barrier coverage has been studied, requiring an intruder to be detected by at least $k$ distinct sensors along a crossing trajectory \cite{kumar2007barrier}. This path-based event differs from simultaneous multi-sensor observability at one target location. Table~\ref{tab:coverage_literature} summarizes these relationships.

\begin{table*}[t]
\color{black}
\captionsetup{labelfont={color=black}}
\centering
\caption{\color{black} Coverage analyses relevant to the present geometric model.}
\label{tab:coverage_literature}
\footnotesize
\setlength{\tabcolsep}{4pt}
\renewcommand{\arraystretch}{1.16}
\begin{tabular}{@{}p{0.08\textwidth}p{0.24\textwidth}p{0.31\textwidth}p{0.31\textwidth}@{}}
\toprule
\textbf{Study} & \textbf{Deployment or model} & \textbf{Coverage object and output} & \textbf{Relationship to this paper} \\
\midrule
\cite{poe2009deployment} & Square grid and THT with sensing radius equal to cell side ($x=1$), with a random comparator & Exactly-$k$ spatial frequencies from geometric maps, together with coverage, energy, and delay tradeoffs & Our square formulas reproduce the reported $x=1$ fractions and describe variation over $0<x\le1$. THT is a different construction. \\
\cite{poe2013design} & Periodic triangular, square, and other tilings at fixed $x=1$ & Exactly-$k$ cell areas, including triangular exact-three and exact-four regions & Direct triangular and square fixed-radius precedents for comparison with the radius-dependent regimes here. \\
\cite{yen2006expected} & Uniform random deployment in a finite region & Expected area covered by at least $k$ sensors, with border effects & Prior probabilistic multi-coverage analysis with random rather than prescribed node positions. \\
\cite{asadzadeh2013kcoverage} & Triangular, square, and hexagonal regular deployments & Bounds on spacing and density for every-point, at-least-$k$ coverage & Shares regular deployment geometry and studies full-area requirements rather than prescribed area fractions. \\
\cite{kumar2008kcoverage} & Grid, uniform random, and Poisson deployments with sleeping sensors & Critical conditions for full-area $k$-coverage & Addresses a global coverage guarantee and random activation. \\
\cite{zhang2005coverage} & Disk sensing and communication model & Coverage--connectivity relationship and active-node selection & Provides connectivity conditions. A sensing-overlap probability alone does not establish connectivity. \\
\cite{kumar2007barrier} & Deterministic and random deployments protecting a region & $k$-barrier coverage along crossing trajectories and weak-barrier critical conditions & Intrusion-detection context is shared, but the coverage event is path-based. \\
Present study & Periodic triangular/square cells and finite circular deployments under homogeneous disk sensing & Radius-dependent regimes for triangular/square cells and circular $N=1,2$, together with an adjacent-layer bound and finite-coordinate evaluation & Uses established coverage measures for radius/spacing selection. Finite candidates are checked under stated area and node constraints. \\
\bottomrule
\end{tabular}
\end{table*}

}
\textit{Deployment analysis for underwater sensor and detection networks.}
Deployment geometry is a primary determinant of sensing coverage, connectivity, and localization performance in underwater systems. Prior works have studied coverage and connectivity in 3D underwater acoustic sensor networks and proposed deployment strategies and analytical tools for 3D settings, often under assumptions linking communication and sensing ranges \cite{pompili2009three}. Joint coverage-connectivity and node-activation problems have been investigated for random 3D deployments, including energy-aware designs and space-filling deployment principles \cite{alam2015coverage}. To counter environmental impacts such as depth variations and flow-induced drift, mobility- or redeployment-based methods have been proposed to improve coverage under constraints \cite{wang2017novel,luo2021three}. Practical deployment optimization under energy and event-distribution constraints has also been explored \cite{dong2023energy}. Deployment choices further affect localization accuracy and feasibility. For example, placement patterns can change localization error statistics and the probability of successful localization under shared constraints \cite{han2014impacts}, and geometric optimization for reference nodes has been studied via CRLB/FIM-based criteria under realistic propagation effects \cite{10818765}. 
Related IoUT localization studies also account for anchor perturbations and stratified propagation, and quantify the localization limits via CRLB analysis \cite{mei2024localization}.
{\color{black}
These studies motivate the underwater deployment context and the need to state the sensing and propagation assumptions when using a planar model.
}

\textit{Underwater target detection based on a pre-built network.}
Another major line of research assumes a given network and focuses on measurement fusion, localization algorithms, and tracking. Multistage 3D localization algorithms for underwater acoustic sensor networks were studied in early works \cite{isik2009three}. 
More recently, robust target localization algorithms have also been developed for underwater-IoT-based networks under uncertain parameters, such as the coarse-to-fine 3D localization framework in \cite{xian2025robust}.
Asynchronous cooperative localization under unsynchronized clocks has also been investigated via consensus-based unscented Kalman filtering (UKF) \cite{yan2019asynchronous}.
Building on such localization modules, fusion-based detection schemes have been developed using active and passive measurements \cite{yan2023target}, and passive tracking of noncooperative targets has been enhanced via feature-aided designs that depend on network localization quality \cite{tian2022feature}. Distributed tracking under stochastic communication has also been considered \cite{tang2023distributed}. From an IoUT perspective, ubiquitous tracking frameworks have been proposed to balance tracking accuracy and energy consumption via graph-based strategies \cite{zhao2021ubiquitous}. Overall, these approaches primarily optimize inference given a network, rather than deriving geometry-driven closed-form laws that quantify, for a randomly located target, the probability of detection and the probability of being localizable under different structured deployments.

\textit{Collaborative detection for unknown/random underwater targets.}
Collaborative detection combines multiple sensors to improve reliability when target presence and location are unknown. Decision-fusion-based distributed detection under underwater channels was analyzed in \cite{rossi2014energy}, and multi-platform sonar systems that transmit local decisions to reduce communication burden were studied in \cite{tucker2011coherence}. Heterogeneous sensing fusion (e.g., active, passive) can further improve detection accuracy \cite{yan2023target}. More recently, multi-target collaborative detection has been formulated under hypothesis-testing perspectives and enhanced with learning-based inference \cite{10887038}. {\color{black}Underwater collaborative detection networks} provide a system-level view by emphasizing the interaction among layout, sensing, and inference modules \cite{10793067}. {\color{black}
These works address inference and system operation, for which the availability of simultaneous sensor observations is a relevant deployment input.
}

{\color{black}
The present study uses established exactly-$k$ coverage probabilities, their first moment, and radius-to-spacing normalization in its analysis of the radius-dependent overlap regimes for periodic triangular and square cells and finite one- and two-layer circular deployments. The resulting expressions are then used for coverage-based radius and spacing selection. The worked example in Section~\ref{sec:worked_design} states the intended area, admissible boundary shapes, and maximum node budget, and independently evaluates the selected candidates using finite node coordinates.
}

\Needspace{5\baselineskip}
\begin{samepage}
\subsection{Contributions}
{\color{black}
Under the stated planar disk-sensing assumptions, the paper presents the following analysis and design results.\par}
\end{samepage}
{\color{black}
\begin{itemize}
  \item \textit{Regime-wise coverage characterization.}
  For $0<x\le1$, we identify the overlap transitions and derive the corresponding coverage expressions for periodic triangular and square cells and for finite one- and two-layer circular deployments. The triangular and square expressions recover the established fixed-radius coverage fractions at $x=1$ and describe their variation over the analyzed radius range. For larger circular deployments, we provide a bound on the probability change caused by adding one layer and evaluate coverage from the finite sensor coordinates.

  \item \textit{Coverage-based sensing-radius and spacing selection.}
  We translate prescribed detection and at-least-three-sensor observability requirements into radius-to-spacing constraints within the analyzed range. A worked example fixes an intended area and a maximum node budget, obtains physical sensing-radius candidates, and checks their coverage using the actual finite sensor coordinates. This procedure makes the deployment constraints and the distinction between analytical radius selection and finite-deployment validation explicit.
\end{itemize}

}

\begin{figure*}
    \centering
    \subfigure[Triangular Network Layout, $\rm Tri$]{\includegraphics[width=0.28\linewidth]{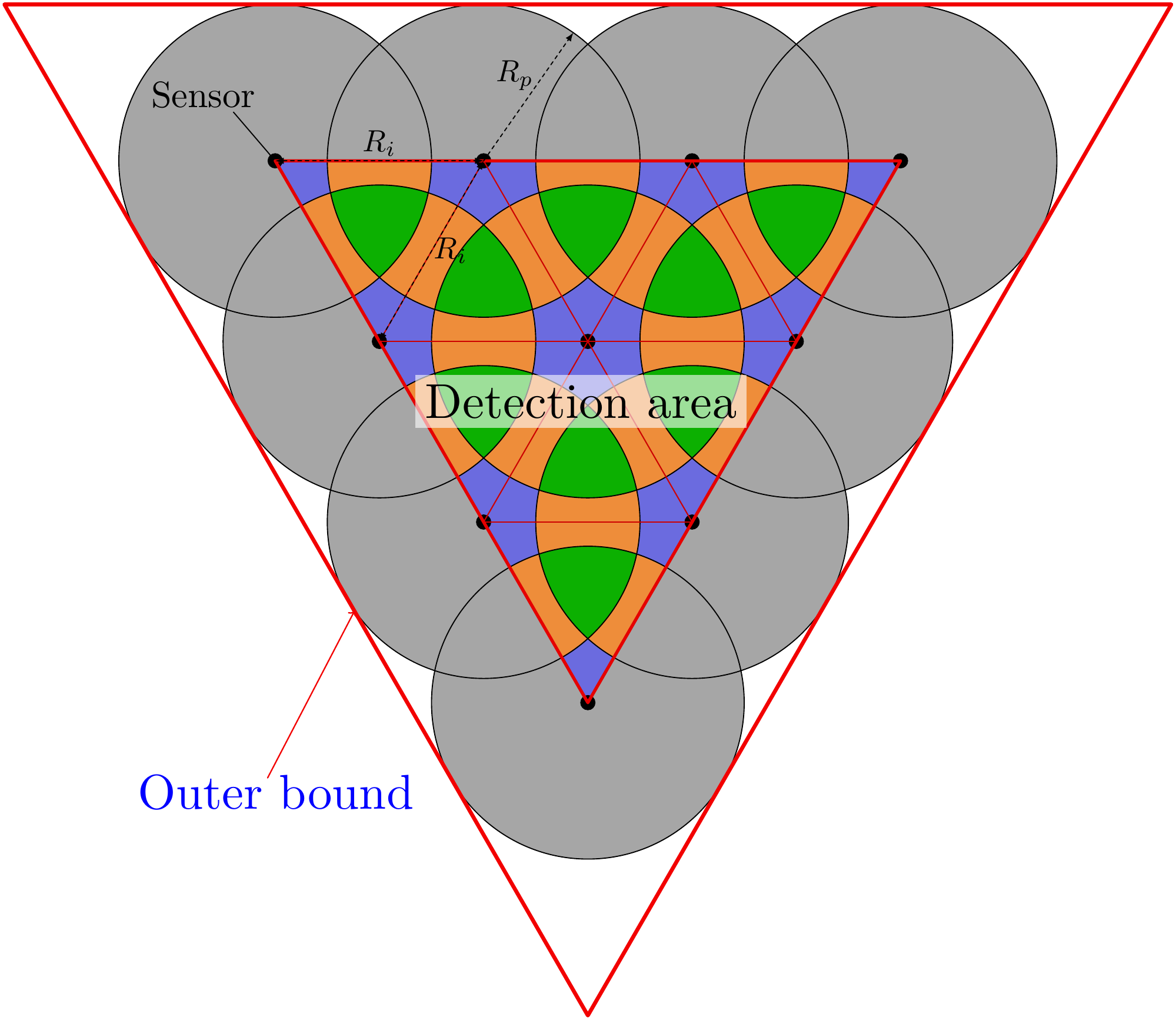}\label{fig:triangular_layout}}
    \hspace{2mm}
    \subfigure[Square Network Layout, $\rm Sq$]{\includegraphics[width=0.32\linewidth]{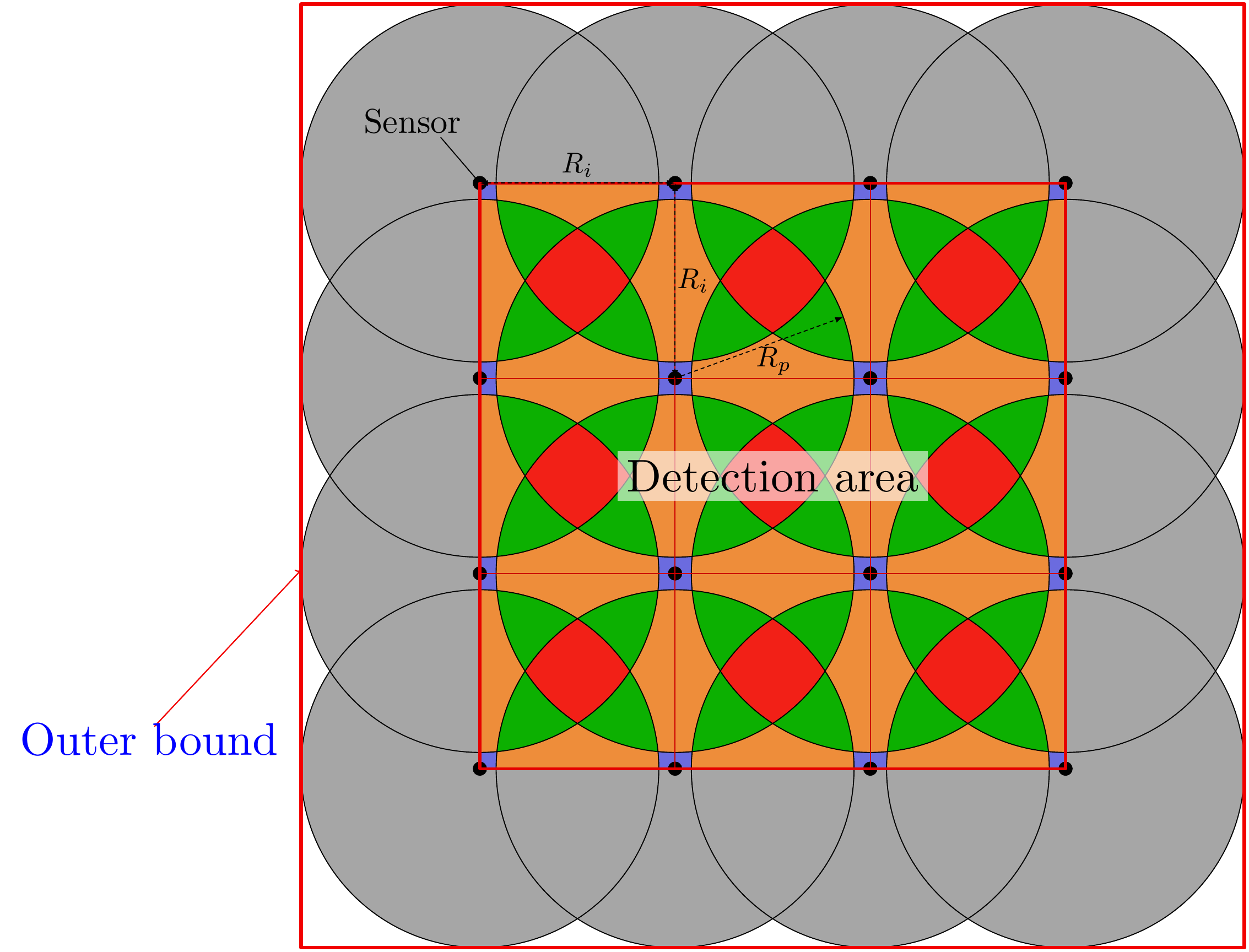}\label{fig:square_layout}}
    \hspace{8mm}
    \subfigure[Circular Network Layout, $\rm Cir$]{\includegraphics[width=0.29\linewidth]{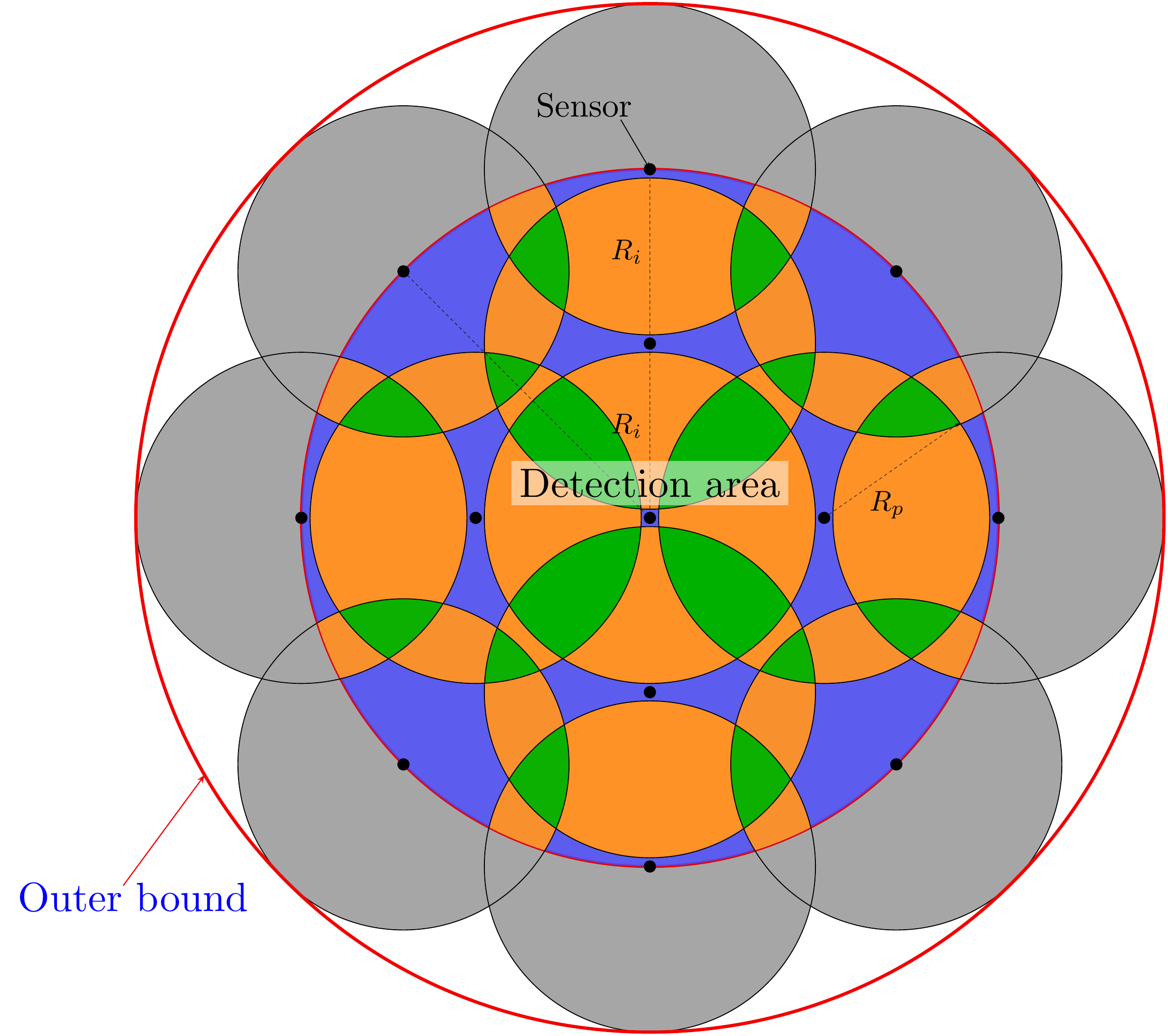}\label{fig:circular_layout}}
    \caption{{\color{reviewtext}
{\color{black}Geometric layouts used for the multi-sensor coverage analysis.} The triangular and square layouts are periodic deployments and are later analyzed through a representative unit cell. The circular layout is a finite multi-layer deployment with detection region $\mathcal A_{\mathrm{det}}^{\mathrm{Cir}}(N)$ given by the disk of radius $NR_i$. {\color{black}{\color{black}In all panels, black points denote sensors, gray disks denote perception disks of radius $R_p$, and the {\color{black}inner} red boundary denotes the intended detection region used for evaluating the $k$-coverage probabilities.} The outer red boundary is a geometric enclosure of the sensing-disk union.}
}}
  \label{fig:system_model}
\end{figure*}

\section{System Model and Performance Metrics}

{\color{reviewtext}
{\color{black}We consider a fixed underwater sensor network deployed on a horizontal plane at a given depth.}
{\color{black}Fig.~\ref{fig:system_model} illustrates the three representative deployment layouts considered in this paper.}
{\color{black}For the triangular and square layouts in Fig.~\ref{fig:triangular_layout} and Fig.~\ref{fig:square_layout}, periodic unit cells provide the exactly-$k$ coverage distributions. Their relationship to the detection and localization probabilities of the complete finite deployments is specified in Remark~\ref{rem:unit_cell_scope}.}
For the circular layout in Fig.~\ref{fig:circular_layout}, we consider a finite $N$-layer deployment and use the disk of radius $NR_i$ as the intended detection region.
In the following, $\mathrm{Tri}$, $\mathrm{Sq}$, and $\mathrm{Cir}$ denote the triangular, square, and circular layouts, respectively.
{\color{black}A target is drawn uniformly from the region being evaluated. The periodic triangular and square analyses use a representative unit cell, while the finite-deployment evaluations use the complete monitoring regions in Fig.~\ref{fig:system_model}. For the circular layout, this region is the disk of radius $R_{\mathrm{det}}(N)=NR_i$.}}

\Needspace{4\baselineskip}
\begin{definition}[{\color{reviewtext}Sensor Deployment and Layouts}]
{\color{black}
{\color{black}All sensors have the same perception radius $R_p$. We consider the layouts $\mathcal T\in\{\mathrm{Tri},\mathrm{Sq},\mathrm{Cir}\}$, where the circular layout has one or multiple concentric sensor layers.} The deployment spacing $R_i$ is the nearest-neighbor distance in the triangular and square layouts and the radial increment between successive circular layers. {\color{black}The normalized perception radius $x\triangleq R_p/R_i$ parameterizes the sensing geometry within each layout.} Equal $x$ does not imply equal nearest-neighbor spacing or sensor density across layouts.
}
\end{definition}

{\color{black}
The perception radius $R_p$ is a prescribed input to the geometric sensing model. A continuous, nonincreasing detection-probability curve $p_{\mathrm d}(r;\mathcal E)$, when independently available for environmental condition $\mathcal E$, can be used to select an effective disk radius at a reliability threshold $\tau_{\mathrm d}\in(0,1)$. If the distances satisfying $p_{\mathrm d}(r;\mathcal E)\ge\tau_{\mathrm d}$ form a nonempty bounded interval, this selection is written as
\begin{equation}\color{black}\label{eq:radius_calibration}
R_p(\tau_{\mathrm d},\mathcal E)
\triangleq
\sup\left\{
 r\ge0: p_{\mathrm d}(r;\mathcal E)\ge\tau_{\mathrm d}
\right\}.
\end{equation}
This relation explains how an independently obtained detector curve can supply an effective radius to the geometric model. The present study uses prescribed radii and does not provide an acoustic detection curve. Accordingly, $P_{\mathrm{det}}$ denotes the probability of geometric coverage under the disk model. Section~\ref{sec:drift_validation} evaluates sensitivity to bounded node displacement using this same model.
}

{\color{black}
\begin{remark}[{\color{reviewtext}Validity range of the geometric sensing abstraction}]
The homogeneous disk model isolates horizontal sensing coverage under specified node coordinates and a common effective radius. Its geometric design results are appropriate when horizontal placement dominates sensing overlap and the intended depth interval is covered by the sensors' vertical sensing span. Large displacement breaks the nominal deployment symmetry. Obstacles, directional acoustic propagation, and depth-dependent sensing can also change the assumed footprints. The closed-form results should then be treated as nominal references, and the actual coordinates and appropriate sensing model must be evaluated separately. Section~\ref{sec:drift_validation} quantifies bounded coordinate perturbations within the disk model.
\end{remark}
}

{\color{black}
The closed-form results and comparisons among the nominal layouts do not directly extend to irregular deployments constrained by coastlines, seabed terrain, obstacles, or exclusion zones. Such sites require evaluation of the actual node coordinates, monitoring boundary, and sensing footprints. Deployments across multiple depths require a volumetric treatment when vertical separation materially affects sensing overlap. Linear or barrier deployments along pipelines, shorelines, or channels may require along-line coverage or detection along crossing trajectories, which differ from the area-based target-location events studied here. Mobile sensors and dynamically reconfigured deployments require time-dependent models to assess coverage duration and continuous observation. The random-placement comparison and bounded-displacement experiment evaluate specific unstructured and perturbed configurations. They do not establish general performance guarantees for terrain-constrained or mobile deployments.
}

\Needspace{3\baselineskip}
Fix a layout $\mathcal{T} \in \{\mathrm{Tri},\,\mathrm{Sq},\,\mathrm{Cir}\}$ and a normalized perception radius $x$.
{\color{black}
Let $K_{\mathcal T}$ denote the maximum coverage order attained on a region of positive area within the detection region. Its dependence on $x$ and $N$ is suppressed. For $0<x\le1$, the considered triangular and square layouts satisfy $K_{\rm Tri},K_{\rm Sq}\le4$. Within the same range, the nominal circular layout satisfies $K_{\rm Cir}(x;N)\le3$ when $N=1,2$, whereas the bound $K_{\rm Cir}(x;N)\le6$ for $N\ge3$ is established in Supplementary Section~S2.3. These are upper bounds. Higher-than-three coverage can occur in multilayer circular deployments. The normalization and coverage-count sums below include all orders up to $K_{\mathcal T}$.
}

We further define a \emph{detection area} $\mathcal A_{\mathrm{det}}^{\mathcal T}(N)$ as the intended surveillance region enclosed by the finite network geometry (as marked in Fig.~\ref{fig:system_model}), where their areas are
{\color{reviewtext}
\begin{align}\label{A_det}
\begin{cases}
|\mathcal A_{\mathrm{det}}^{\mathrm{Tri}}(N)|
=\frac{\sqrt3}{4}\big((N-1)R_i\big)^2,\\
|\mathcal A_{\mathrm{det}}^{\mathrm{Sq}}(N)|
=\big((N-1)R_i\big)^2,\\
|\mathcal A_{\mathrm{det}}^{\mathrm{Cir}}(N)|
=\pi (NR_i)^2.
\end{cases}
\end{align}
}

\begin{definition}[Coverage probabilities of the proposed layouts]
For a given layout $\mathcal T\in\{\mathrm{Tri},\mathrm{Sq},\mathrm{Cir}\}$ and layer number $N$, let $\mathcal A_{\mathrm{det}}^{\mathcal T}(N)$ denote the corresponding detection area.
With the normalized ratio $x\triangleq R_p/R_i$, we denote by $A_{k}^{\mathcal T}(x;N)$ the area of $\mathcal A_{\mathrm{det}}^{\mathcal T}(N)$ that is covered by \emph{exactly} $k \in \{0,1,\ldots,K_{\mathcal{T}}\}$ sensors. The $k$-coverage probability is defined as
\begin{equation}
\mathrm{cp}_{k}^{\mathcal T}(x;N)\triangleq \frac{A_{k}^{\mathcal T}(x;N)}{\left|\mathcal A_{\mathrm{det}}^{\mathcal T}(N)\right|},\qquad x>0,
\end{equation}
{\color{black}where $\sum_{k= 0}^{K_{\mathcal{T}}} \mathrm{cp}_{k}^{\mathcal T}(x;N)=1$. {\color{black}We set $\mathrm{cp}_k^{\mathcal T}(x;N)=0$ for $k>K_{\mathcal T}$.}}
\end{definition}

{\color{black}
The expected number of sensors geometrically observing a random target is the first moment of the coverage-count distribution, {\color{black}$\bar K^{\mathcal T}(x;N)\triangleq\sum_{k=0}^{K_{\mathcal T}}k\,\mathrm{cp}_{k}^{\mathcal T}(x;N)$}. This descriptive measure of sensing redundancy summarizes observation availability, while the number of reports delivered to a fusion module additionally depends on the reporting and communication mechanisms.
}

\begin{remark}[Unit-cell reduction for periodic layouts]\label{rem:unit_cell_scope}
{\color{black}
The triangular and square exactly-$k$ coverage expressions describe periodic unit cells. For the complete nominal finite deployments in Fig.~\ref{fig:system_model}, with uniformly distributed targets over the respective polygonal monitoring regions, the detection and at-least-three-sensor probabilities coincide with the periodic-cell values for $N\ge2$ and $0<x\le1$. {\color{black}The proof is provided in Supplementary Section~S5.} This equality concerns these two task probabilities. The finite triangular exactly-$k$ distribution can differ near the boundary, where an exterior fourth observer may be absent while three observing sensors remain.}
In contrast, the circular layout is not translationally periodic and does not admit a unit-cell decomposition. Therefore, its $k$-covered areas are evaluated directly over $\mathcal A_{\mathrm{det}}^{\mathrm{Cir}}(N)$.
{\color{black}
For the circular layout, Section~\ref{sec:adjacent_layer} bounds the probability change between successive layer counts by the area fraction of the added monitoring annulus. This finite-step result does not establish an $N$-independent limiting coverage curve.
}
\end{remark}

{\color{reviewtext}
For finite deployments, the total sensor count is $M=M_{\mathcal T}(N)$.
In the triangular and square layouts, $N\ge2$ is the number of sensors on
each side of the outer boundary, whose side length is $(N-1)R_i$.
Their sensor counts are $M_{\mathrm{Tri}}(N)=N(N+1)/2$ and
$M_{\mathrm{Sq}}(N)=N^2$, respectively.

The circular layout has one sensor at the origin ($n=0$).
Its first layer contains four sensors on the circle of radius $R_i$ at
$0^\circ$, $90^\circ$, $180^\circ$, and $270^\circ$.
For $n\ge2$, layer $n$ has radius $r_n=nR_i$ and angular spacing
$\Delta\theta_n=90^\circ/[2(n-1)]$, giving
$n_{\rm Cir}=360^\circ/\Delta\theta_n=8(n-1)$ sensors.
{\color{black}The distance between adjacent sensors on layer $n\ge2$ is $d_n=2nR_i\sin\!\bigl(\pi/[8(n-1)]\bigr)$, which varies with $n$ and differs from the radial spacing $R_i$.}
The total number of sensors in an $N$-layer circular network is given by
\begin{equation}
M_{\mathrm{Cir}}(N)
=1+4+\sum_{n=2}^{N}8(n-1)=4N(N-1)+5.
\end{equation}
}

{\color{black}
For a finite deployment, the covered region is the union of its sensing disks, $\mathcal A_{\mathrm{cov}}^{\mathcal T}(x;N)=\bigcup_{i=1}^{M_{\mathcal T}(N)}B(\mathbf s_i,R_p)$, where $B(\mathbf s_i,R_p)$ is the disk centered at sensor $i$ with radius $R_p$. The early-warning region is the covered portion outside the intended detection region,
\begin{equation}\color{black}\label{A_ew}
\mathcal A_{\mathrm{ew}}^{\mathcal T}({\color{black}x};N)\triangleq
\mathcal A_{\mathrm{cov}}^{\mathcal T}({\color{black}x};N)\setminus\mathcal A_{\mathrm{det}}^{\mathcal T}(N).
\end{equation}
The total covered area is the sum of the interior covered area and the early-warning area. The interior term is $|\mathcal A_{\mathrm{det}}^{\mathcal T}(N)|P_{\mathrm{det,fin}}^{\mathcal T}(x;N)$, where $P_{\mathrm{det,fin}}^{\mathcal T}$ is evaluated over the finite monitoring region. This decomposition applies whether or not that region is fully covered. Section~\ref{sec:early_warning} gives the exact early-warning areas for the three layouts.
}

\begin{definition}[Detection efficiency]
{\color{reviewtext}
{\color{black}{\color{black}For a given underwater sensor deployment,} the detection efficiency (DE) is defined as the average intended detection area supported by each deployed sensor.} For a given layout $\mathcal T$ and network scale $N$, it is written as
\begin{equation}
\eta_{\mathrm{det}}^{\mathcal T}(N)\triangleq 
\frac{\textcolor{reviewtext}{|\mathcal A_{\mathrm{det}}^{\mathcal T}(N)|}}{M_{\mathcal T}(N)}, \ \ \mathcal{T}\in \{\mathrm{Tri}, \mathrm{Sq}, \mathrm{Cir}\}.
\end{equation}}
{\color{reviewtext}
A larger $\eta_{\mathrm{det}}^{\mathcal T}(N)$ indicates that each sensor supports a larger intended surveillance area under the corresponding deployment geometry.}
\end{definition}
For the given layout $\mathcal{T}\in \{\mathrm{Tri}, \mathrm{Sq}, \mathrm{Cir}\}$, $\eta_{\mathrm{det}}^{\mathcal T}(N)$ admits the following closed forms:
\begin{align}
\begin{cases}
\eta_{\mathrm{det}}^{\mathrm{Tri}}(N)
=\frac{\frac{\sqrt3}{4}\big((N-1)R_i\big)^2}{\frac{N(N+1)}{2}}
=\frac{\sqrt3}{2}\frac{(N-1)^2}{N(N+1)}\,R_i^2,\\
\eta_{\mathrm{det}}^{\mathrm{Sq}}(N)
=\frac{\big((N-1)R_i\big)^2}{N^2}
=\left(\frac{N-1}{N}\right)^2 R_i^2,\\
\eta_{\mathrm{det}}^{\mathrm{Cir}}(N)
=\frac{\pi (N R_i)^2}{4N(N-1)+5}
=\frac{\pi N^2}{4N(N-1)+5}\,R_i^2.\label{effi 3}
\end{cases}
\end{align}
Moreover, $\eta_{\mathrm{det}}^{\mathcal T}(N)$ is independent of $x=R_p/R_i$, and it converges to a layout-dependent constant as $N$ tends to infinity, where $\lim_{N\to\infty}\eta_{\mathrm{det}}^{\mathrm{Tri}}(N)=\frac{\sqrt3}{2}R_i^2,\,
\lim_{N\to\infty}\eta_{\mathrm{det}}^{\mathrm{Sq}}(N)=R_i^2,\,
\lim_{N\to\infty}\eta_{\mathrm{det}}^{\mathrm{Cir}}(N)=\frac{\pi}{4}R_i^2$.

\begin{figure}
    \centering
    \includegraphics[width=\columnwidth]{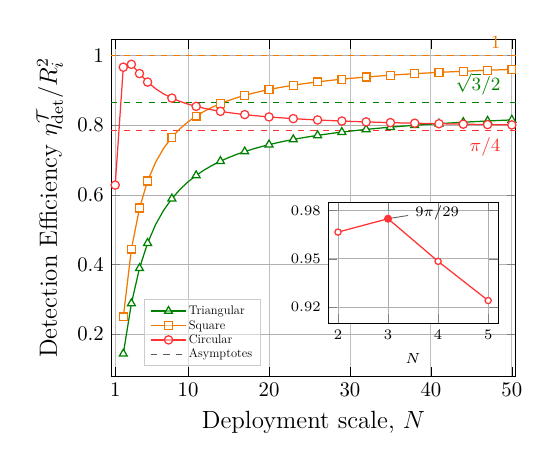}
    \captionsetup{labelfont={color=black}}
    \caption{\color{black}Detection efficiency normalized by $R_i^2$ versus deployment scale $N$ for triangular, square, and circular layouts. Dashed lines indicate asymptotic limits, and the inset shows the circular maximum at $N=3$.}
    \label{fig:efficiency}
\end{figure}

\Needspace{3\baselineskip}
{\color{black}
Fig.~\ref{fig:efficiency} shows the detection efficiency at a fixed spacing parameter $R_i$. The triangular and square efficiencies increase monotonically toward $\sqrt{3}R_i^2/2$ and $R_i^2$, respectively. The circular efficiency increases from $N=1$ to $N=3$, attains its maximum $9\pi R_i^2/29\simeq0.975R_i^2$, and then decreases toward $\pi R_i^2/4$. The dashed lines denote asymptotic limits. The triangular and square curves approach their limits from below. For the circular layout, the single-layer value $\pi R_i^2/5$ lies below the limit, whereas every integer $N\ge2$ gives a value above it. This follows directly from \eqref{effi 3}: the sensor count $4N^2-4N+5$ exceeds $4N^2$ at $N=1$ and is smaller than $4N^2$ for $N\ge2$.

The decrease after $N=3$ concerns the intended area per sensor. The total circular monitoring area continues to grow with $N$. The square layout has the highest asymptotic efficiency, followed by the triangular and circular layouts. These area-per-sensor values do not by themselves determine detection or localizability probabilities, which also depend on the sensing radius and spatial coverage distribution. Using the intended detection area keeps this deployment metric tied to the prescribed monitoring region. Sensing outside its boundary contributes to the separately defined early-warning area.
}

\begin{definition}[Boundary-effect ratio]\label{re: bound}
{\color{black}The boundary-effect ratio is the early-warning area relative to the intended detection area. For a layout $\mathcal T$ and normalized perception radius $x=R_p/R_i$, it is
\begin{equation}\color{black}
\beta^{\mathcal T}(x;N)\triangleq
\frac{|\mathcal A_{\mathrm{ew}}^{\mathcal T}({\color{black}x};N)|}
{|\mathcal A_{\mathrm{det}}^{\mathcal T}(N)|},\quad
\mathcal T\in\{\mathrm{Tri},\mathrm{Sq},\mathrm{Cir}\}.
\end{equation}}
\end{definition}

\begin{figure}
    \centering
    \includegraphics[width=\columnwidth]{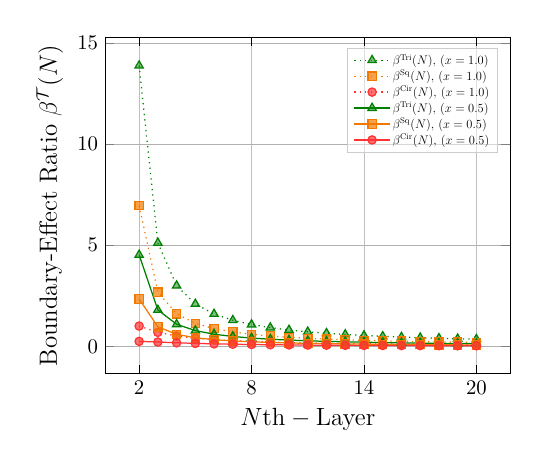}
    \captionsetup{labelfont={color=black}}
    \caption{\color{black}Boundary-effect ratio $\beta^{\mathcal T}(x;N)$ versus deployment scale $N$ for triangular, square, and circular layouts at $x=0.5$ and $x=1.0$, evaluated from the actual early-warning area outside each intended monitoring region.}
    \label{fig:bound}
\end{figure}

{\color{black}
Fig.~\ref{fig:bound} evaluates $\beta^{\mathcal T}(x;N)$ using the actual early-warning areas derived in Section~\ref{sec:early_warning}. Over the displayed layer counts, the ratios decrease with $N$ as exterior coverage occupies a smaller fraction of the intended detection area. The $x=1.0$ curves lie above the $x=0.5$ curves, and the circular layout has the smallest ratios in this comparison. This exterior-area ratio does not measure or bound the discrepancy between finite-deployment and periodic-cell coverage probabilities. The localization probabilities over complete finite deployments are compared separately in Section~\ref{sec:numerical}.
}

\begin{definition}[Under-perception and localization coverage]\label{un and loc}
For a given layout $\mathcal T\in\{\mathrm{Tri},\mathrm{Sq},\mathrm{Cir}\}$, layer number $N$, and normalized sensing radius $x$, we define
\begin{align}
P_{\mathrm{up}}^{\mathcal T}(x;N) &\triangleq \sum_{k=0}^{2}\mathrm{cp}_k^{\mathcal T}(x;N), \\
P_{\mathrm{loc}}^{\mathcal T}(x;N) &\triangleq \sum_{k=3}^{K_{\mathcal T}}\mathrm{cp}_k^{\mathcal T}(x;N),
\end{align}
{\color{reviewtext}
where $P_{\mathrm{up}}^{\mathcal T}(x;N)$ corresponds to the event that the target is observed by fewer than three sensors and therefore does not satisfy the geometric localizability condition. In contrast, $P_{\mathrm{loc}}^{\mathcal T}(x;N)$ is the probability that the target is simultaneously observed by at least three sensors and therefore satisfies the geometric localizability condition. This metric should be interpreted as a localizability-feasibility probability rather than an estimator-level localization accuracy. Measurement noise, acoustic channel variation, synchronization error, and fusion algorithms affect the final localization error after this geometric prerequisite is met. Here we adopt a standard range/bearing-based 2D localization model, under which three non-collinear sensors provide sufficient geometric observability. For the considered layouts and a randomly located target, the degenerate collinearity case occurs with probability zero and is thus ignored.
}

\end{definition}

{\color{reviewtext}
{\color{black}
This coverage metric describes the availability of at least three sensor observations, while measurement noise and the localization estimator determine the subsequent position error. Section~\ref{sec:drift_validation} therefore evaluates node-displacement sensitivity by recomputing coverage from displaced coordinates, without evaluating an estimator-level localization error bound. For a finite deployment with specified node coordinates and sensing radii, consider a general sensor set
} 
{\color{black}$\mathcal V=\{\mathbf s_i\}_{i=1}^{M}$ deployed over a detection region $\mathcal A$, where sensor $i$ has perception radius $R_{p,i}$.} For a target location $\mathbf z\in\mathcal A$, define the coverage-count function
\begin{equation}
C(\mathbf z)
\triangleq
\sum_{i=1}^{M}
\mathbbm{1}\!\left\{
\|\mathbf z-\mathbf s_i\|\le R_{p,i}
\right\}.
\label{eq:general_coverage_count}
\end{equation}
The corresponding $k$-coverage probability for this general deployment is
\begin{equation}
\mathrm{cp}_{k}^{\mathrm{gen}}
\triangleq
\frac{1}{|\mathcal A|}
\int_{\mathcal A}
\mathbbm{1}\!\left\{
C(\mathbf z)=k
\right\}
\,\mathrm d\mathbf z .
\label{eq:general_cp_k}
\end{equation}
Accordingly, the under-perception, detection, and geometric localizability probabilities can be written as
\begin{equation}
P_{\mathrm{up}}^{\mathrm{gen}}
=
\sum_{k=0}^{2}\mathrm{cp}_{k}^{\mathrm{gen}},
\quad
P_{\mathrm{det}}^{\mathrm{gen}}
=
1-\mathrm{cp}_{0}^{\mathrm{gen}},
\quad
P_{\mathrm{loc}}^{\mathrm{gen}}
=
\sum_{k=3}^{M}\mathrm{cp}_{k}^{\mathrm{gen}}.
\label{eq:general_task_prob}
\end{equation}
{\color{black}
Equations~\eqref{eq:general_coverage_count}--\eqref{eq:general_task_prob} provide a numerical evaluation for specified finite coordinates and sensing radii. Section~\ref{sec:drift_validation} uses them after node displacement breaks the nominal geometry. The closed forms in Sections~\ref{sec:periodic} and~\ref{sec:circular} retain their homogeneous-radius and geometric assumptions. Analytical extensions to general irregular deployments are left for future work.
}
}

{\color{black}
The same general formulation also covers heterogeneous perception radii. In this case, {\color{black}
each sensor is assigned its own effective radius $R_{p,i}$ for the specified sensing configuration. A detector model or measurement dataset is needed to connect these inputs to a particular environment.
} {\color{black}Setting $R_{p,i}=R_p$ gives a homogeneous finite deployment. The closed forms in Sections~\ref{sec:periodic} and~\ref{sec:circular} additionally require the specified nominal geometry and analysis region.} When only a conservative guarantee is needed, one may define
{\color{black}$R_{p,\min}\triangleq\min_{1\le i\le M}R_{p,i}$}
and {\color{black}evaluate the same sensor coordinates with the common radius $R_p=R_{p,\min}$}. Since the coverage count obtained with $R_{p,\min}$ is no larger than the true heterogeneous coverage count, this gives
{\color{black}$P_{\mathrm{det}}^{\min}\le P_{\mathrm{det}}^{\mathrm{het}}$, $P_{\mathrm{loc}}^{\min}\le P_{\mathrm{loc}}^{\mathrm{het}}$, and $P_{\mathrm{up}}^{\min}\ge P_{\mathrm{up}}^{\mathrm{het}}$.}
For a less conservative evaluation, the actual radii $\{R_{p,i}\}_{i=1}^{M}$ can be inserted into the coverage-count function $C(\mathbf z)$ and evaluated by numerical integration or Monte Carlo sampling.
{\color{black}A sufficient radius adjustment for bounded coordinate uncertainty is established in Section~\ref{sec:drift_margin} and evaluated in Section~\ref{sec:drift_validation}.}
}

As discussed earlier, the triangular and square layouts are periodic. 
{\color{black}The subsequent analysis derives their periodic exactly-$k$ coverage probabilities from a representative unit cell. Remark~\ref{rem:unit_cell_scope} specifies the corresponding finite-deployment detection and localization results.} In contrast, the circular layout is a finite multi-layer deployment indexed by $N$ and is analyzed directly for each given $N$. Moreover, as the normalized sensing radius $x=R_p/R_i$ varies, the geometry of the overlap regions changes, which leads to multiple geometric regimes for each layout.
For later reference, we label the expression of $\mathrm{cp}_k(x)$ in each geometric regime by attaching
the layout and regime index to the superscript.
In particular, for the triangular, square, and circular layouts we write
{\color{reviewtext}$\mathrm{cp}_k^{\mathrm{Tri},r}(x)\triangleq\mathrm{cp}_k^{\mathrm{Tri}}(x)$, $\mathrm{cp}_k^{\mathrm{Sq},r}(x)\triangleq\mathrm{cp}_k^{\mathrm{Sq}}(x)$, and $\mathrm{cp}_k^{\mathrm{Cir},r}(x;N)\triangleq\mathrm{cp}_k^{\mathrm{Cir}}(x;N)$,}
and we use the subscript $\mathcal{G}$ only to indicate that the corresponding expression is valid in
the $r$-th geometric regime of the specified layout.
For example, $\mathrm{cp}_3^{\mathrm{Tri},3}(x)$ denotes the probability of being covered by three sensors
in the third regime of the triangular layout, and
$\mathrm{cp}_0^{\mathrm{Cir,2}}(x;N)$ denotes the under-perception probability in the second regime
of the $N$-layer circular layout.
For the special case of the two-layer circular layout we simply write $\mathrm{CCir}$ and use the shorthand
$\mathrm{cp}_k^{\mathrm{CCir}, r}(x) \triangleq \mathrm{cp}_k^{\mathrm{Cir}, r}(x;N=2)$.

{\color{reviewtext}
In the following sections, we study the coverage and localizability performance of regular sensor deployments using the unified definitions introduced above. 
The frequently used symbols in this analysis are summarized in Table~\ref{tab:notation}. 
We first consider the triangular and square layouts. 
Both layouts are periodic, so they can be analyzed through a cell-based geometric pipeline that identifies a fundamental region and a finite set of neighboring sensors. 
They also serve as clear baselines because their different symmetries and overlap patterns lead to different $\mathrm{cp}_k^{\mathcal T}(x;N)$ behaviors. 
This comparison then motivates the circular layout, which uses a layered structure and provides a more flexible deployment geometry. 
For each layout, we follow the same analysis order: identify the critical ranges of $x$ where the overlap topology changes, compute the areas covered by exactly $k$ sensors in each range, and normalize these areas to obtain $\mathrm{cp}_k^{\mathcal T}(x;N)$ and the corresponding task-level probabilities.
}

\begin{table}[t]
\color{reviewtext}
\centering
\caption{{\color{reviewtext}Summary of main notation.}}
\label{tab:notation}
\scriptsize
\setlength{\tabcolsep}{3pt}
\renewcommand{\arraystretch}{1.2}
\begin{tabular}{@{}p{0.30\columnwidth}p{0.62\columnwidth}@{}}
\hline
\textbf{Symbol} & \textbf{Meaning} \\
\hline
$\mathcal T$ & Deployment layout, with $\mathcal T\in\{\mathrm{Tri},\mathrm{Sq},\mathrm{Cir}\}$. \\
$\mathrm{Tri}$, $\mathrm{Sq}$, $\mathrm{Cir}$ & Triangular, square, and circular layouts. \\
$R_p$, $R_i$ & {\color{black}Perception radius and layout-dependent deployment spacing.} \\
$x=R_p/R_i$ & Normalized perception radius. \\
$N$, $M_{\mathcal T}(N)$ & Network scale and number of sensors under layout $\mathcal T$. \\
$\mathcal A_{\mathrm{det}}^{\mathcal T}(N)$ & Intended detection region. \\
{\color{black}$\mathcal A_{\mathrm{ew}}^{\mathcal T}(x;N)$} & {\color{black}Covered region outside $\mathcal A_{\mathrm{det}}^{\mathcal T}(N)$.} \\
$A_k^{\mathcal T}(x;N)$ & Area covered by exactly $k$ sensors. \\
$\mathrm{cp}_{k}^{\mathcal T}(x;N)$ & Probability that a target covered by exactly $k$ sensors. \\
$K_{\mathcal T}$ & {\color{black}Maximum positive-area coverage order, depending on $x$ and $N$.} \\
$\bar K^{\mathcal T}(x;N)$ & Expected number of sensors observing a random target. \\
$P_{\mathrm{det}}^{\mathcal T}(x;N)$ & Detection probability, equal to $1-\mathrm{cp}_{0}^{\mathcal T}(x;N)$. \\
$P_{\mathrm{up}}^{\mathcal T}(x;N)$ & Under-perception probability. \\
$P_{\mathrm{loc}}^{\mathcal T}(x;N)$ & Geometric localizability probability. \\
$\eta_{\mathrm{det}}^{\mathcal T}(N)$ & Detection area per sensor. \\
$\beta^{\mathcal T}(x;N)$ & Boundary-effect ratio. \\
$\mathcal V$, $\mathbf s_i$, $\mathbf z$ & Sensor set, sensor coordinate, and target location for a general deployment. \\
$R_{p,i}$ & Perception radius of sensor $i$. \\
$C(\mathbf z)$ & Coverage count at target location $\mathbf z$. \\
$\mathrm{cp}_{k}^{\mathrm{gen}}$ & $k$-coverage probability for a general finite deployment. \\
$P_{\mathrm{det}}^{\mathrm{req}}$& Required detection probability. \\
$P_{\mathrm{loc}}^{\mathrm{req}}$ & Required geometric localizability probability. \\
$x_{\mathrm{det}}^{\mathcal T,N}$, $x_{\mathrm{loc}}^{\mathcal T,N}$, $x_{\mathrm{req}}^{\mathcal T,N}$ & Required normalized radii for detection, localizability, and joint requirements. \\
$M_{\max}$ & Maximum allowable sensor budget. \\
\hline
\end{tabular}
\end{table}

\section{\textcolor{reviewtext}{Coverage of Periodic Layouts}}\label{sec:periodic}
\subsection{Triangular Layout}

\begin{figure*}
    \centering
    \subfigure[Regime 1]{\includegraphics[width=0.23\linewidth]{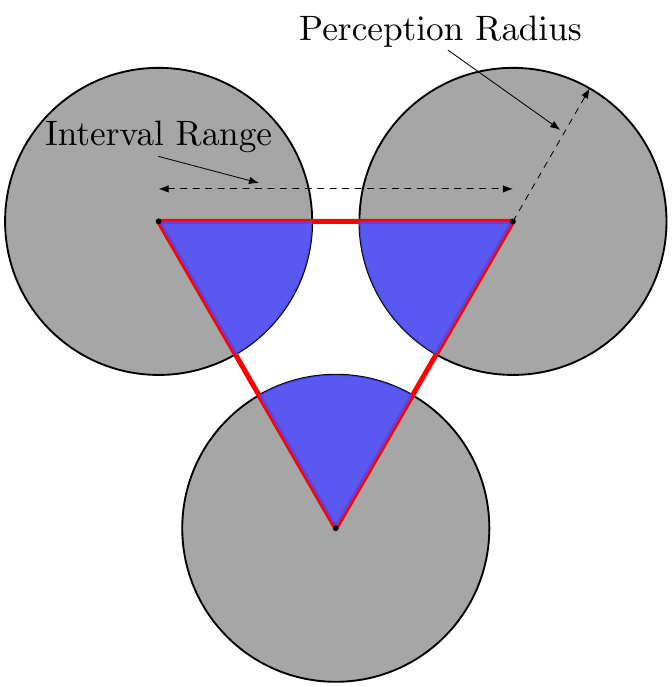}\label{Tri,111}}
    \subfigure[Regime 2]{\includegraphics[width=0.23\linewidth]{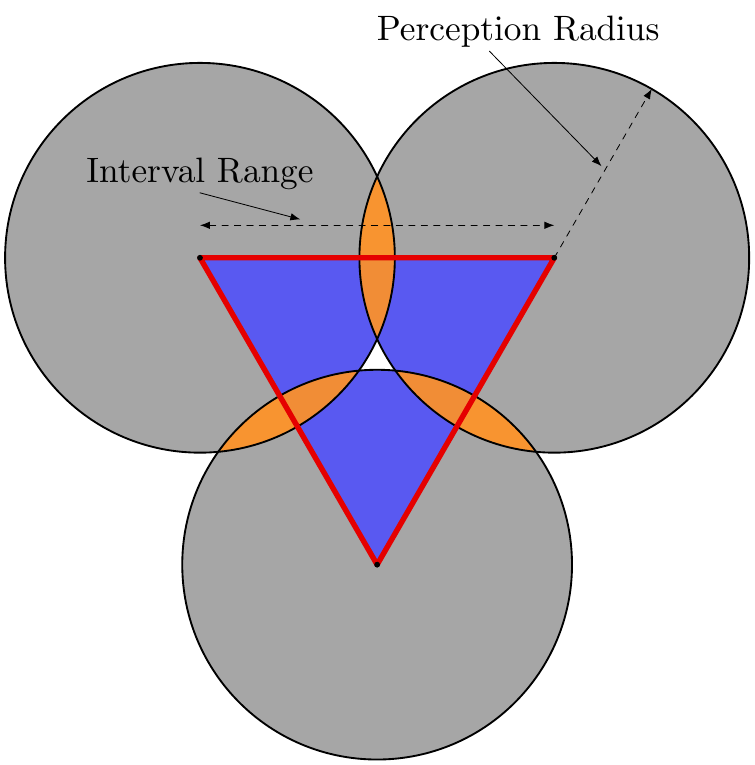}\label{Tri,222}}
    \subfigure[Regime 3]{\includegraphics[width=0.23\linewidth]{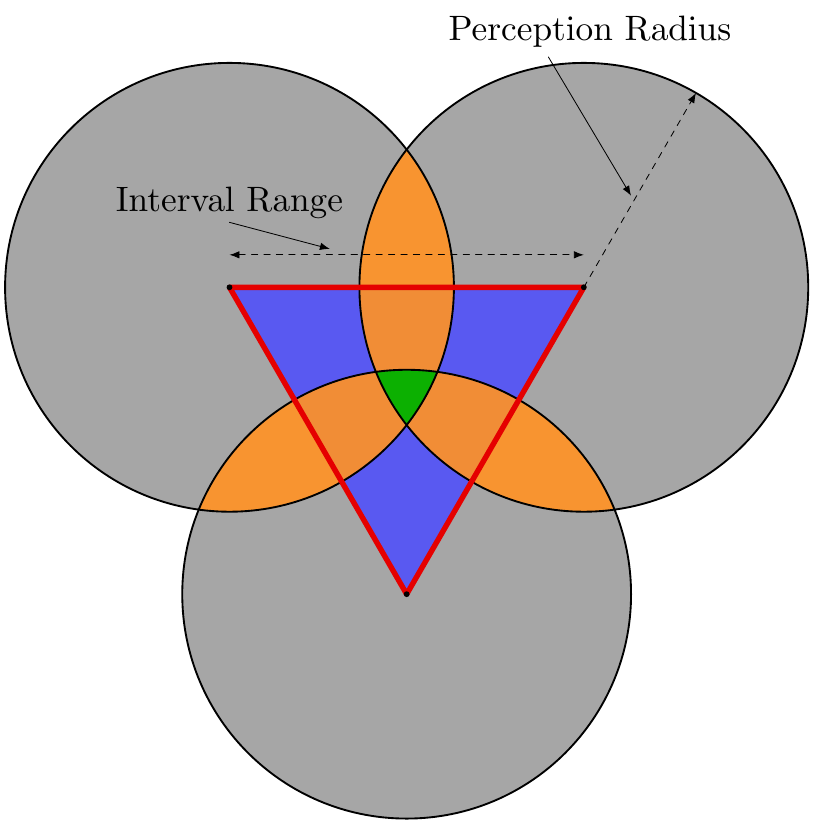}\label{Tri,333}}
    \subfigure[Regime 4]{\includegraphics[width=0.23\linewidth]{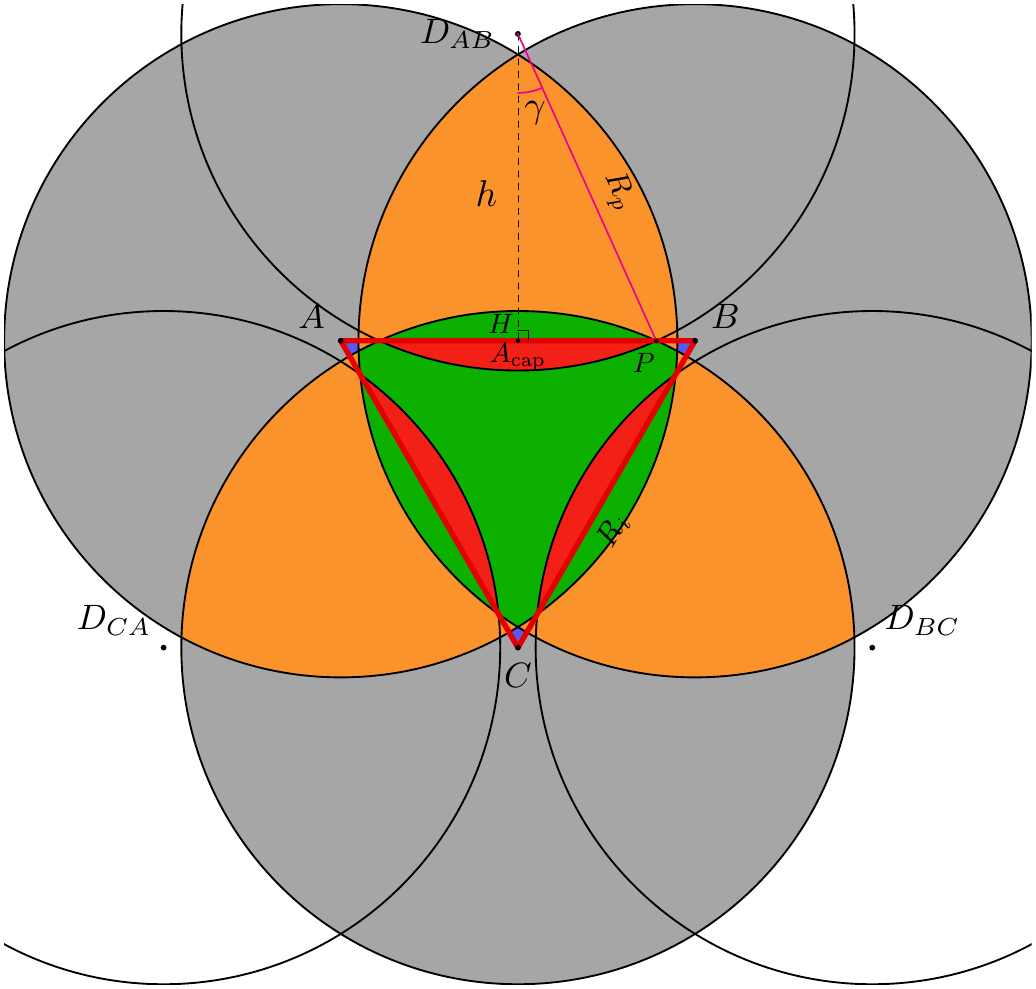}\label{Tri,444}}
    \caption{{\color{reviewtext}
Geometric regimes of the triangular unit cell.
The dark-red outline denotes the representative target cell formed by
three neighboring sensors, and the circle boundaries denote perception
disks with radius $R_p$.
Blue, orange, green, and red filled regions denote areas covered by
exactly one, two, three, and four sensors, respectively.
In Regime~4, the three additional perception disks are centered at the
periodic neighboring sensors opposite the cell edges, and their
intersections with the cell create the red exactly-four-covered regions.
The four regimes correspond to $0<x\le 1/2$,
$1/2<x<1/\sqrt{3}$,
$1/\sqrt{3}\le x\le \sqrt{3}/2$, and
$\sqrt{3}/2<x\le 1$, respectively.
}}
    \label{fig: tri layout}
\end{figure*}

In this layout, we consider a planar triangular network with inter-node spacing $R_i$ and the sensor with perception radius $R_p$. The unit detection cell is the equilateral triangle formed by three neighboring sensors with side length $R_i$.
The detection area of the equilateral triangle is {\color{reviewtext}$|\mathcal A_{\mathrm{det}}^{\rm Tri}| = \frac{\sqrt{3}}{4}R_i^2$}.
Here we refer to the four regimes in Fig.~\ref{fig: tri layout} as $r = 1,2,3,4$.

For the case when $0<R_p\le \frac{R_i}{2}$, as shown in Fig.~\ref{Tri,111}, the three disks centered at the triangle vertices do not overlap inside the cell. {\color{reviewtext}The coverage probability that exactly one sensor detects the target is}
\begin{align}
    \mathrm{cp}_1^{\rm Tri,1}(x)= \frac{2\sqrt{3}\,\pi}{3}x^2,
\label{eq:tri-regime1-single}
\end{align}
where the rest of detect coverage probability are
\begin{align}
&\mathrm{cp}_0^{\rm Tri,1}(x)=1-\mathrm{cp}_1^{\rm Tri,1}(x)=1-\frac{2\sqrt{3}\,\pi}{3}x^2,\\
&\mathrm{cp}_2^{\rm Tri,1}(x)=\mathrm{cp}_3^{\rm Tri,1}(x) = \mathrm{cp}_4^{\rm Tri,1}(x)=0.
\label{eq:tri-regime1}
\end{align}

For the next regime with pairwise overlaps but no triple overlap, as shown in Fig. \ref{Tri,222}, the range is
$
\frac{R_i}{2}< R_p < \frac{R_i}{\sqrt{3}},
$
where the two disks centered at the endpoints of any edge intersect inside the cell, while the three disks do not share a common intersection. Let
\begin{align}
\begin{cases}
    a=\sqrt{R_p^{2}-\left(\frac{R_i}{2}\right)^{2}}=R_i\sqrt{x^{2}-\frac{1}{4}},\\
\alpha=\arccos(\frac{R_i}{2R_p})=\arccos(\frac{1}{2x}),
\end{cases}
 \label{alpha alpha}
\end{align}
where \(a\) is the {\color{reviewtext}half-length} of the chord formed by two disks of radius \(R_p\) at separation \(R_i\) and \(\alpha\) is the corresponding half subtended angle at each center.
{\color{reviewtext}The coverage fractions are}
\begin{align}
\begin{cases}
    \mathrm{cp}_2^{\rm Tri,2}(x)&=4\sqrt{3}\big(\alpha x^{2}-\frac{1}{2}\sqrt{x^{2}-\frac{1}{4}}\big),\\
\mathrm{cp}_1^{\rm Tri,2}(x)&=\frac{4}{\sqrt{3}}\big((\frac{\pi}{2}-6\alpha)x^{2}
+3\sqrt{x^{2}-\frac{1}{4}}\big),\\
\mathrm{cp}_0^{\rm Tri,2}(x)&=1-\frac{4}{\sqrt{3}}\big(\big(\frac{\pi}{2}-3\alpha\big)x^{2}
+\frac{3}{2}\sqrt{x^{2}-\frac{1}{4}}\big),\\
\mathrm{cp}_3^{\rm Tri,2}(x)&=\mathrm{cp}_4^{\rm Tri,2}(x)=0 .
\end{cases}
\label{eq:tri-regime2}
\end{align}

\begin{figure*}
    \centering
    \subfigure[Regime 1]{\includegraphics[width=0.25\linewidth]{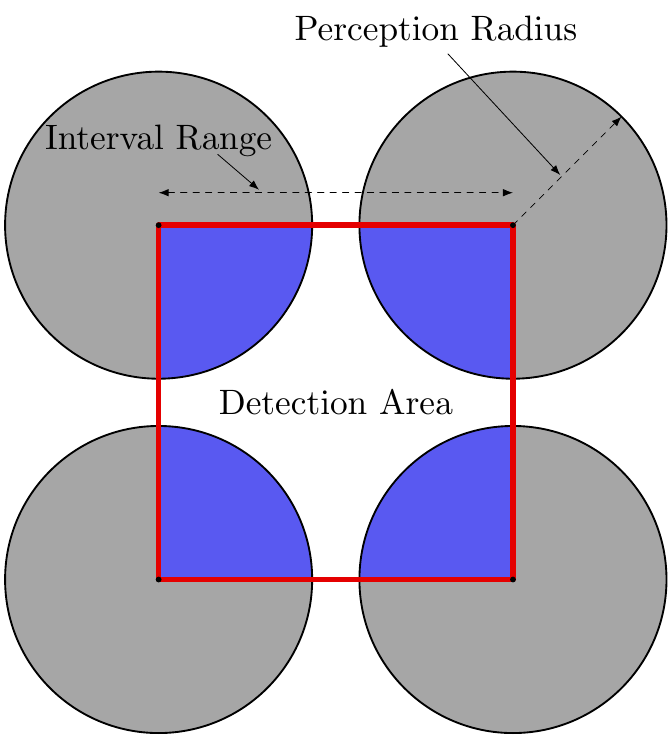}\label{squ111}}
    \hspace{6mm}
    \subfigure[Regime 2]{\includegraphics[width=0.25\linewidth]{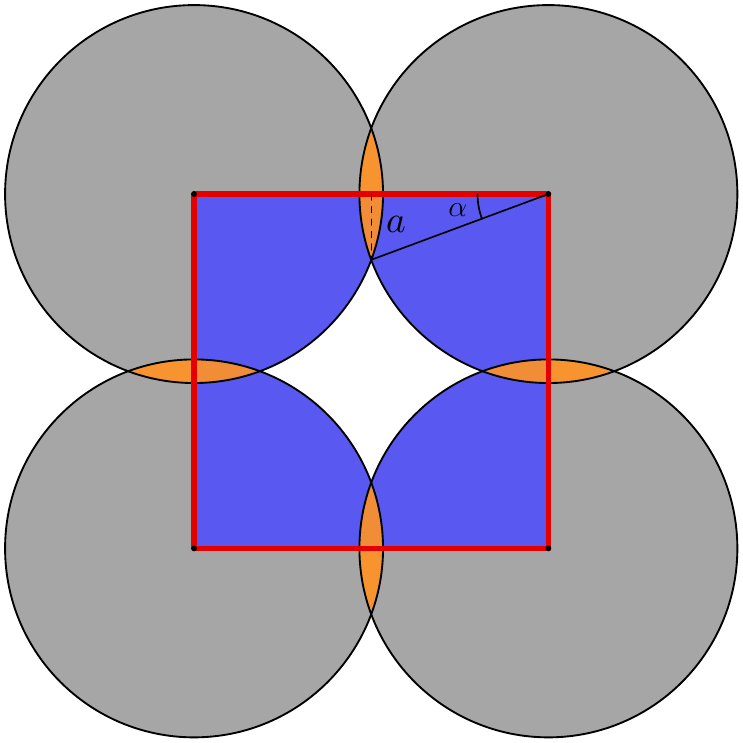}\label{squ222}}
    \hspace{6mm}
    \subfigure[Regime 3]
    {\includegraphics[width=0.25\linewidth]{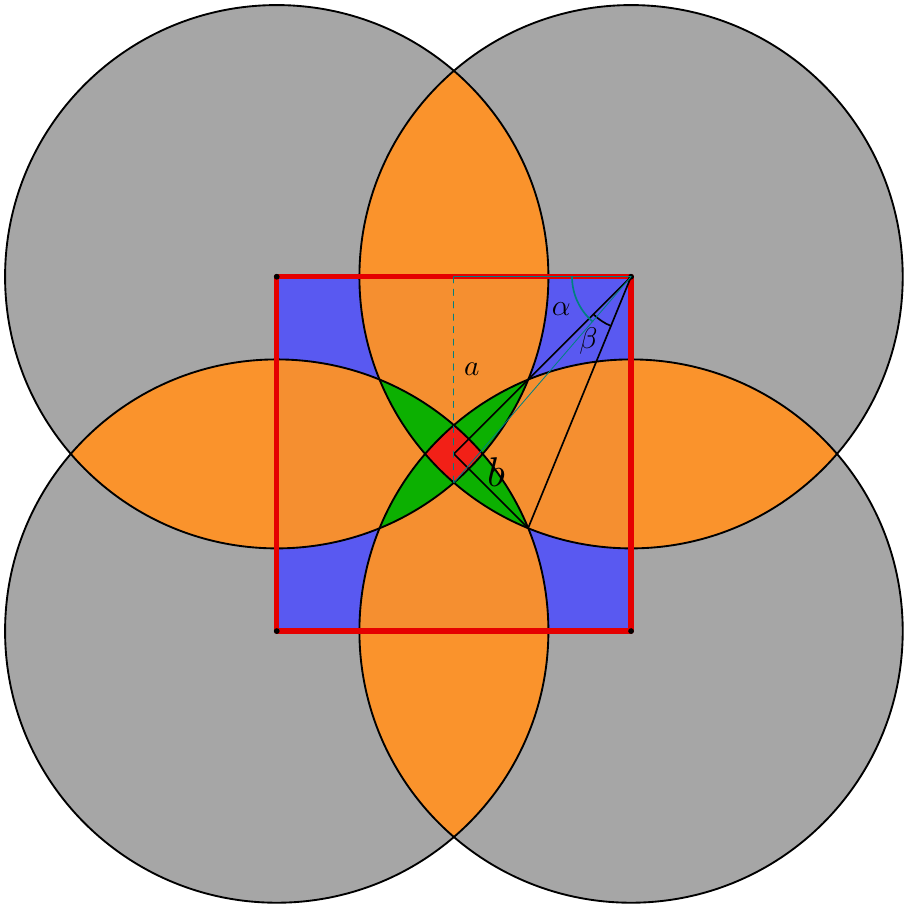}\label{squ333}}
    \caption{{\color{reviewtext}
Geometric regimes of the square unit cell. The red square denotes the detection cell formed by four neighboring sensors, and the gray disks denote perception disks with radius $R_p$. Blue regions indicate one-sensor coverage, orange regions indicate pairwise overlap, and the green center region indicates four-sensor overlap in the strong-overlap regime. The three regimes correspond to $0<x\le 1/2$, $1/2<x<1/\sqrt{2}$, and $1/\sqrt{2}\le x\le 1$.
}}
    \label{fig: square layout}
\end{figure*}

For the third regime where a common intersection exists, as shown in Fig.~\ref{Tri,333}, corresponding to the range $
\frac{R_i}{\sqrt{3}}\le R_p \le \frac{\sqrt{3}}{2}R_i$, where the three disks have a triple overlap inside the cell, marked in green, and the union already covers the entire equilateral triangle, thus we have ${\color{reviewtext}\mathrm{cp}_0=0}$.

{\color{reviewtext}The fractions covered by exactly $k$ disks are}
\begin{align}
\begin{cases}
    \mathrm{cp}_3^{\rm Tri,3}(x)&= 1-\frac{2\pi}{\sqrt{3}}x^{2}
+\frac{12}{\sqrt{3}}\alpha x^{2}-\frac{6}{\sqrt{3}}\sqrt{x^{2}-\frac{1}{4}},\\
\mathrm{cp}_2^{\rm Tri,3}(x)&=-3+\frac{6\pi}{\sqrt{3}}x^{2}
-\frac{24}{\sqrt{3}}\alpha x^{2}+\frac{12}{\sqrt{3}}\sqrt{x^{2}-\frac{1}{4}},\\
\mathrm{cp}_1^{\rm Tri,3}(x)&=3-\frac{4\pi}{\sqrt{3}}x^{2}
+\frac{12}{\sqrt{3}}\alpha x^{2}-\frac{6}{\sqrt{3}}\sqrt{x^{2}-\frac{1}{4}},\\
\mathrm{cp}_0^{\rm Tri,3}(x)&=\mathrm{cp}_4^{\rm Tri,3}(x)=0 .
\end{cases}
\label{eq:tri-regime3}
\end{align}

For the final regime shown in Fig.~\ref{Tri,444}, the range is
$\frac{\sqrt{3}}{2}R_i<R_p\le R_i$.
In a periodic triangular deployment, the coverage count inside the representative cell must include not only the three sensors at its vertices, denoted by $A$, $B$, and $C$, but also the three neighboring sensors located opposite its edges.
{\color{reviewtext}Let $\gamma=\arccos(\sqrt{3}/(2x))$. The normalized area of one opposite-edge cap is}
\begin{align}
\delta(x)=\frac{4}{\sqrt{3}}x^2\gamma-\sqrt{3}\tan\gamma.
\label{eq:tri-cap-fraction}
\end{align}
Therefore, the normalized coverage probabilities in this regime are
\begin{align}
\begin{cases}
\mathrm{cp}_0^{\rm Tri,4}(x)=0,\\
\mathrm{cp}_1^{\rm Tri,4}(x)=\mathrm{cp}_1^{\rm Tri,3}(x),\\
\mathrm{cp}_2^{\rm Tri,4}(x)=\mathrm{cp}_2^{\rm Tri,3}(x)+3\delta(x),\\
\mathrm{cp}_3^{\rm Tri,4}(x)=\mathrm{cp}_3^{\rm Tri,3}(x)-6\delta(x),\\
\mathrm{cp}_4^{\rm Tri,4}(x)=3\delta(x).
\end{cases}
\label{eq:tri-regime4}
\end{align}

{\color{reviewtext}
\begin{samepage}
\begin{proof}
The detailed geometric derivations of \eqref{eq:tri-regime1-single}--\eqref{eq:tri-regime4} for all four regimes of the triangular layout are provided in Supplementary Section~S3.
\end{proof}
\end{samepage}
}

At $x=\sqrt{3}/2$, $\delta(x)=0$, so the expressions are continuous with Regime~3.
At $x=1$, they give
$\mathrm{cp}_3^{\rm Tri,4}(1)=4-2\pi/\sqrt{3}\approx0.372401$ and
$\mathrm{cp}_4^{\rm Tri,4}(1)=2\pi/\sqrt{3}-3\approx0.627599$.
Furthermore, $P_{\rm loc}^{\rm Tri}=\mathrm{cp}_3^{\rm Tri}+\mathrm{cp}_4^{\rm Tri}$ equals the former aggregate at-least-three curve, so the task-level localizability probability is unchanged by this exact-order correction.

{\color{black}
For the periodic triangular lattice at $x=1$, the expressions give $\mathrm{cp}_3^{\rm Tri}=0.372401$ and $\mathrm{cp}_4^{\rm Tri}=0.627599$, agreeing with the cell-area results reported in Section~3.7.1 of the dissertation \cite{poe2013design}. The fourth observing node comes from an adjacent triangle, so this comparison includes neighboring-cell sensors. These are periodic-cell results. They do not establish the complete exactly-$k$ distribution of every finite triangular deployment. Our regime analysis describes how the cell coverage changes as $x$ varies.

}

\subsection{Square Layout}

In this layout, we consider a planar square network with spacing $R_i$. The unit cell contains four disks with a perception radius of $R_p$ centered at the corners of a square with an edge length of $R_i$. The cell detection area is {\color{reviewtext}$|\mathcal A_{\mathrm{det}}^{\rm Sq}| = R_i^2$}.
As shown in Fig.~\ref{fig: square layout}, the number of geometric regimes is $r = 1,2,3$.

For $0<R_p\le \frac{R_i}{2}$, as shown in Fig.~\ref{squ111}, the four disks do not intersect inside the cell. {\color{reviewtext}The probability that exactly one sensor detects the target is}
\begin{align}
\mathrm{cp}_1^{\rm Sq,1}(x)=\pi x^2.
\label{eq:square-regime1-single}
\end{align}
The remaining probabilities are
\begin{align}
\begin{cases}
    \mathrm{cp}_0^{\rm Sq,1}(x) = 1-\pi x^2,\\
\mathrm{cp}_2^{\rm Sq,1}(x)=\mathrm{cp}_3^{\rm Sq,1}(x)=\mathrm{cp}_4^{\rm Sq,1}(x)=0 .
\end{cases}
\label{eq:square-regime1}
\end{align}

\begin{figure*}
    \centering
    \subfigure[Regime 1]{\includegraphics[width=0.24\linewidth]{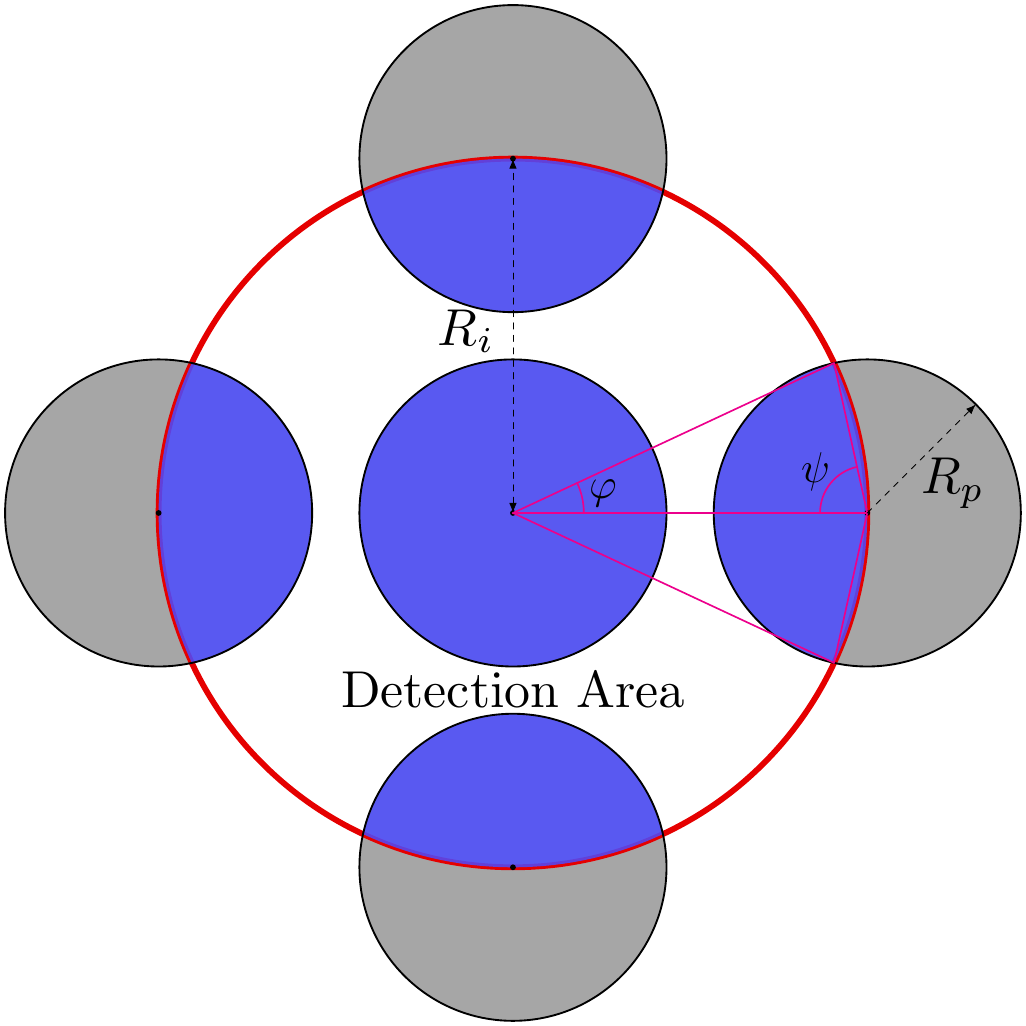}\label{Cir,111}}
    \subfigure[Regime 2]{\includegraphics[width=0.24\linewidth]{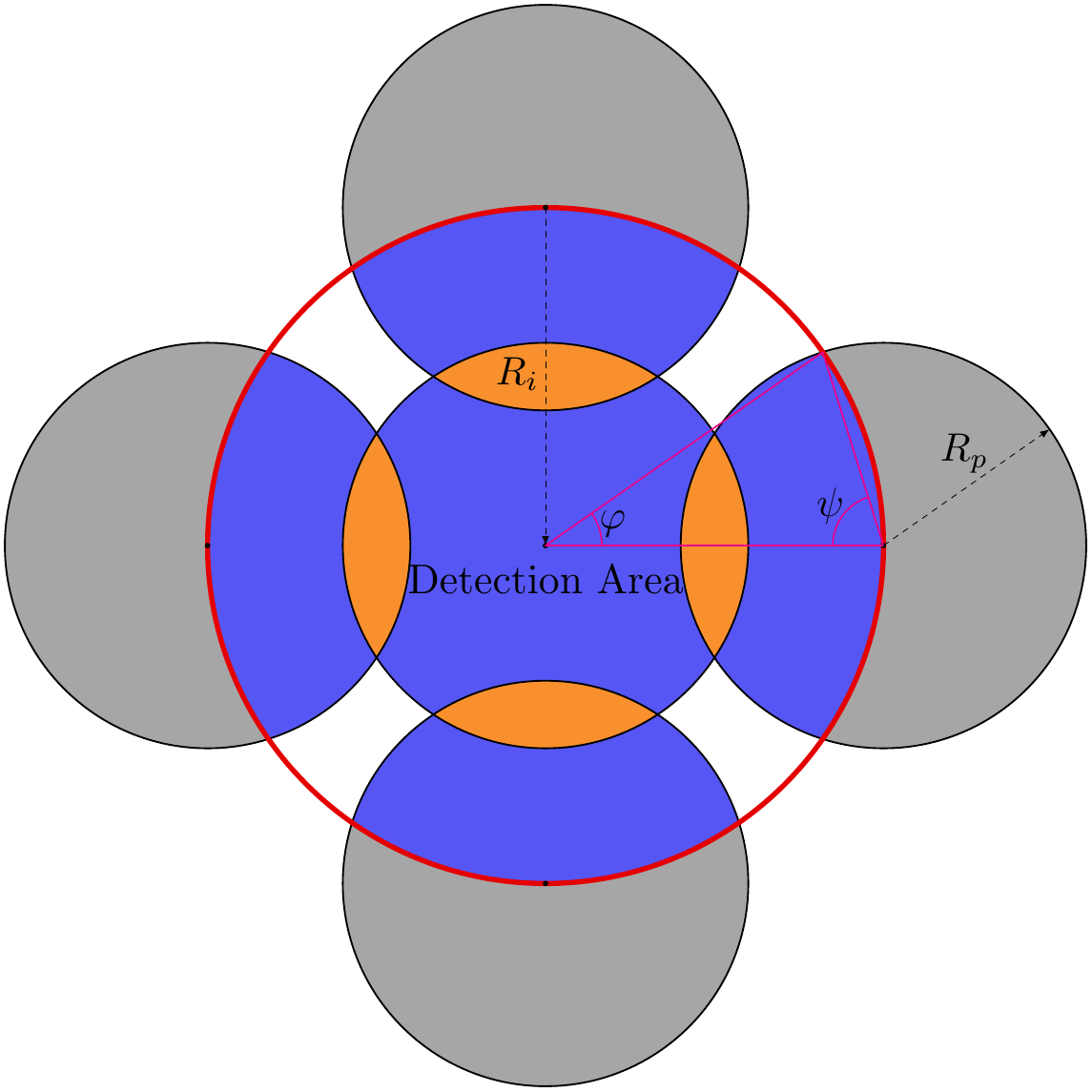}\label{Cir,222}}
    \subfigure[Regime 3]{\includegraphics[width=0.24\linewidth]{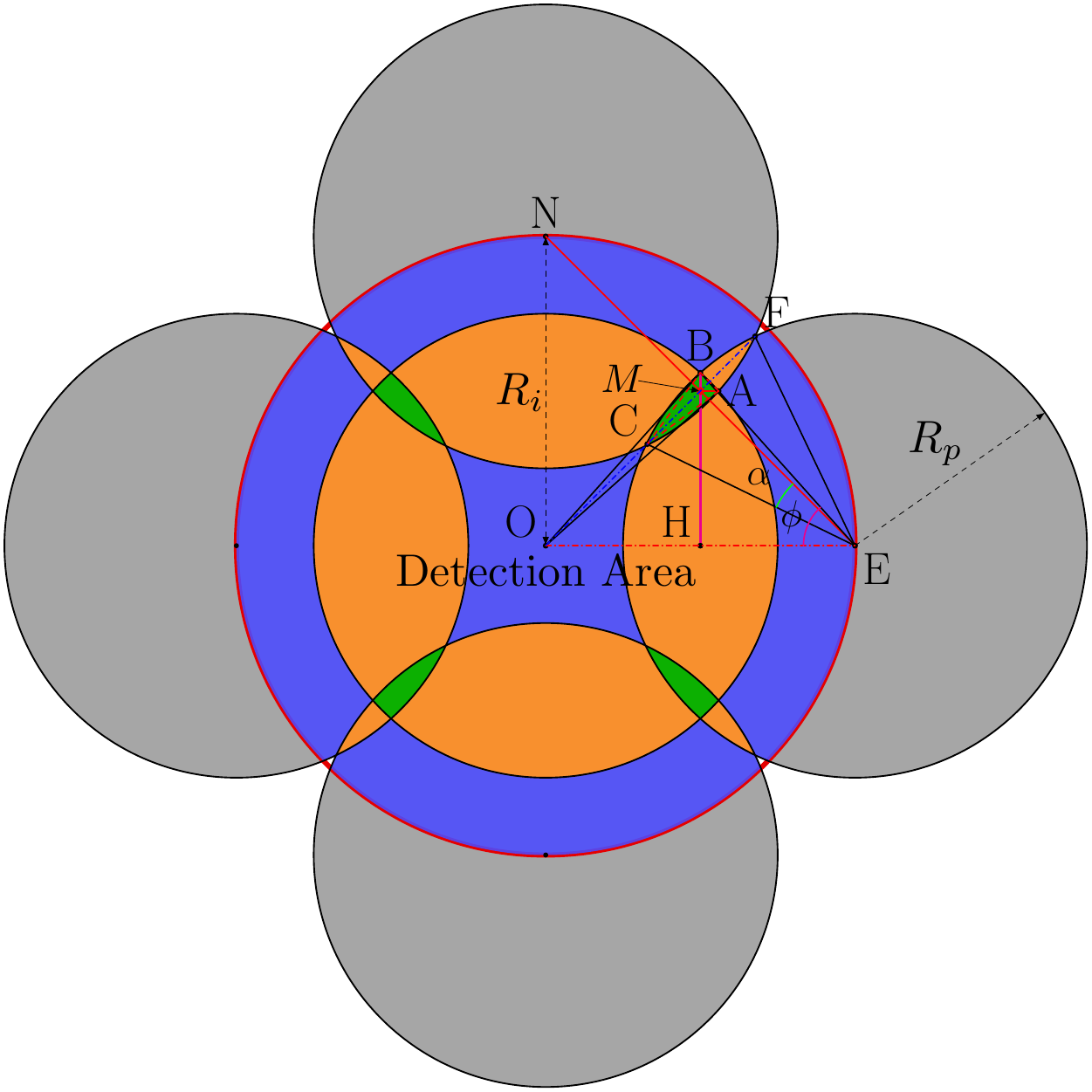}\label{Cir,333}}
    \subfigure[Regime 4]{\includegraphics[width=0.24\linewidth]{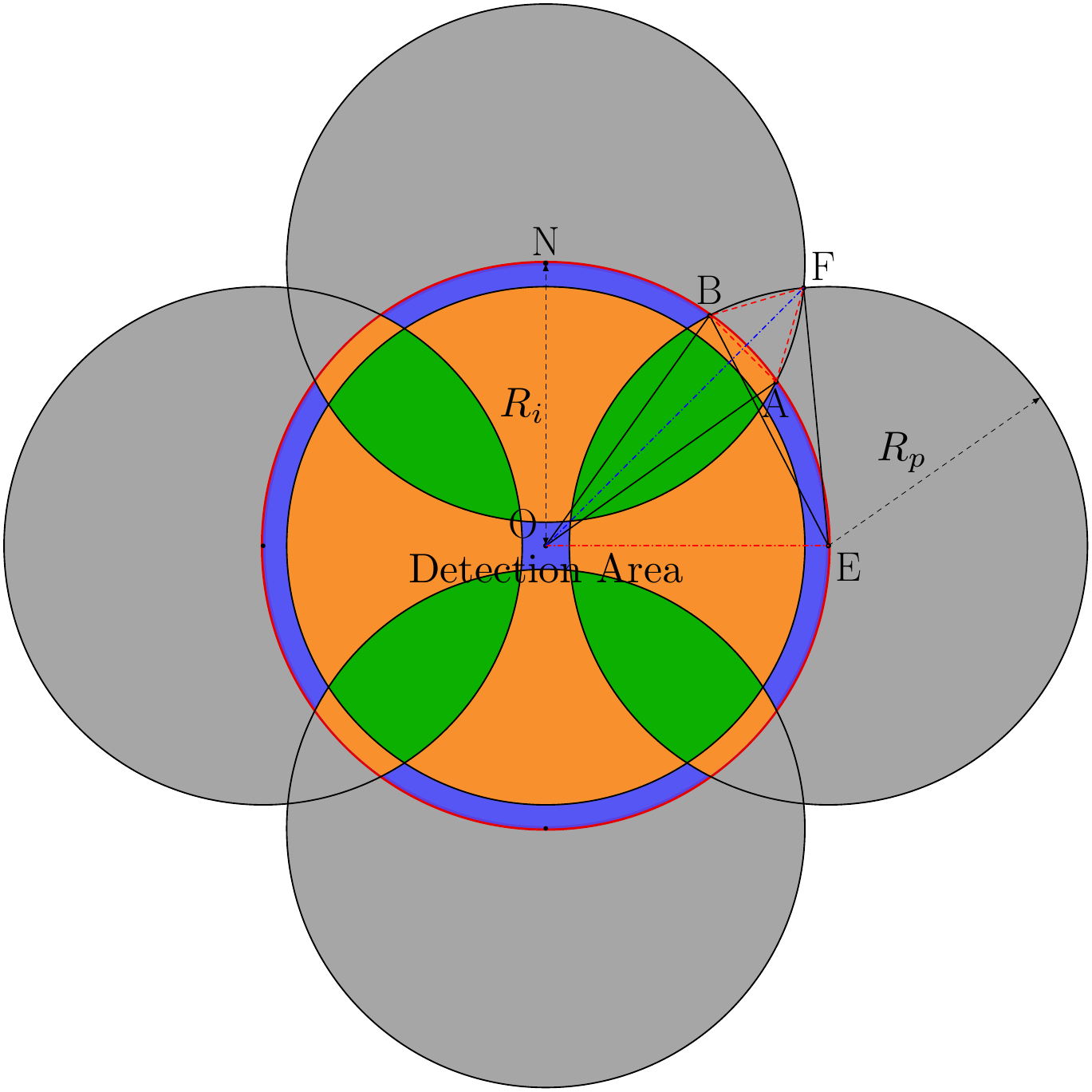}\label{Cir,444}}
    \caption{{\color{reviewtext}
Geometric regimes of the single-layer circular layout. The red circle denotes the circular detection region, and the gray disks denote the perception disks of the center sensor and four neighboring sensors. Blue, orange, and green regions denote different coverage orders used to compute $\mathrm{cp}_k^{\mathrm{Cir},r}(x)$ in each regime. The regimes are separated by topology changes of the disk intersections as $x=R_p/R_i$ increases.
}}
    \label{fig: Cir,1}
\end{figure*}

For the regime $\frac{R_i}{2}<R_p\leq\frac{R_i}{\sqrt{2}},$
as shown in Fig. \ref{squ222}, adjacent disks across each edge overlap while no triple or quadruple intersection appears inside the cell.
{\color{reviewtext}With the similar method in \eqref{alpha alpha}, let $a=\sqrt{R_p^2-(R_i/2)^2}=R_i\sqrt{x^2-1/4}$ and $\alpha=\arccos(R_i/(2R_p))=\arccos(1/(2x))$, where $a$ is the half-length of the edge chord and $\alpha$ is the half subtended angle at either center.}

{\color{reviewtext}The coverage probabilities in this regime are}
\begin{align}
\begin{cases}
    \mathrm{cp}_2^{\rm Sq,2}(x)&=4\alpha x^2-2\sqrt{x^2-\frac14},\\
\mathrm{cp}_1^{\rm Sq,2}(x)&=(\pi-8\alpha)x^2+4\sqrt{x^2-\frac14},\\
\mathrm{cp}_0^{\rm Sq,2}(x)&=1-(\pi-4\alpha)x^2-2\sqrt{x^2-\frac14},\\
\mathrm{cp}_3^{\rm Sq,2}(x)&=\mathrm{cp}_4^{\rm Sq,2}(x)=0 .
\end{cases}
\label{eq:square-regime2}
\end{align}

For the strong-overlap regime {\color{reviewtext}$1/\sqrt{2}\le x\le1$}, the four disks cover the
entire square cell, so that the probability of no coverage is zero, i.e.,
$\mathrm{cp}_0^{\mathrm{Sq,3}}(x)=0$.
{\color{reviewtext}Here we need the adjacent and diagonal pairs in the square cell to solve $A_2$, as shown in Fig.~\ref{squ333}, with $\beta\triangleq\arccos(R_i/(\sqrt{2}R_p))$ and $b\triangleq\sqrt{R_p^2-R_i^2/2}$.}
Then the normalized quadruple-overlap probability is given by
\begin{equation}
\mathrm{cp}_4^{\rm Sq,3}(x)\triangleq\frac{A_4}{R_i^2}
= 1 - 2\sqrt{x^2-\frac14}
+
x^2\big(\pi-4\arcsin\frac{1}{2x}\big),
\label{eq:cp4-final-ri2}
\end{equation}
Moreover, the remaining probabilities
admit closed-form expressions and can be compactly written as
\begin{align}
 \! \begin{cases}
    \mathrm{cp}_3^{\mathrm{Sq,3}}(x)
  \!\! \!\! &= 1 - \pi x^2
      + 4(\alpha+\beta)x^2
      \\
      \!\! \!\! &-2(\sqrt{x^2-\frac14}
                 + \sqrt{2}\sqrt{x^2-\frac12})
      - 3\mathrm{cp}_4^{\mathrm{Sq,3}}(x),\\
\mathrm{cp}_2^{\mathrm{Sq,3}}(x)\!\! \!\! &=
    -3 + (3\pi - 8(\alpha+\beta))x^2
      \\
      \!\! \!\! &+4(\sqrt{x^2-\frac{1}{4}}
      + \sqrt{2}\sqrt{x^2-\frac{1}{2}})
      + 3\mathrm{cp}_4^{\mathrm{Sq,3}}(x),
  \\
 \mathrm{cp}_1^{\mathrm{Sq,3}}(x)\!\! \!\!  &=
    3 - 2\pi x^2
      + 4(\alpha+\beta)x^2
      \\
    \!\!  \!\!  &-2(\sqrt{x^2-\frac{1}{4}}
      + \sqrt{2}\sqrt{x^2-\frac{1}{2}})
      - \mathrm{cp}_4^{\mathrm{Sq,3}}(x).
\end{cases}
 \label{eq:c2-final}
\end{align}

{\color{reviewtext}
\begin{samepage}
\begin{proof}
The detailed geometric derivations of \eqref{eq:square-regime1-single}--\eqref{eq:c2-final} for all three regimes of the square layout are provided in Supplementary Sections~S1.1 and~S1.2.
\end{proof}
\end{samepage}
}

{\color{black}
At $x=1$, the above expressions give $\mathrm{cp}_2^{\rm Sq}=0.173554$, $\mathrm{cp}_3^{\rm Sq}=0.511299$, and $\mathrm{cp}_4^{\rm Sq}=0.315147$. These agree with the exact-two, exact-three, and exact-four area fractions obtained from Eqs.~(4)--(9) in \cite{poe2009deployment}. The square-cell model in that study fixes the sensing radius to the cell side. Here, the expressions describe the continuous radius dependence and the transitions at $x=1/2$ and $x=1/\sqrt{2}$, allowing requirements below full coverage to be inverted for radius or spacing selection.

}

\section{\textcolor{reviewtext}{Coverage of Circular Layouts}}\label{sec:circular}

In this section, we analyze the circular layout, where sensors are placed on concentric layers around a central node.
For an $N$-layer deployment, we model the detection region as the disk $D_N=\{\mathbf{z}\in\mathbb{R}^2:\|\mathbf{z}\|\le NR_i\}$ and assume a random target is uniformly distributed in $D_N$.
{\color{black}
For $N=1$ and $N=2$, the geometric partitions give piecewise closed-form coverage probabilities as $x$ varies. For higher layer counts, Section~\ref{sec:adjacent_layer} derives a finite-step bound on the change in a fixed coverage-event probability when one additional circular layer is introduced.
}

\subsection{Single-Layer Circular Deployment}

In this scenario, we consider a circular detection cell of radius $R_i$ centered at the middle sensor shown in Fig~\ref{fig: Cir,1}.
The perception radius is $R_p$ and the four neighbors are at distance $R_i$ along the
cardinal directions. In the non–overlap regime $0<R_p\le R_i/2$, inside the cell there is no
pairwise overlap among the four neighbor disks, and the covered set equals the union of
the full center disk and four identical intersection lenses between the detection circle
and a neighbor disk.

{\color{reviewtext}The area of each boundary lens has the closed form}
\begin{align}
A_{\text{blue}}^{\rm Cir,1}
= R_i^2\big[
x^2\arccos \frac{x}{2}
+\arccos(1-\frac{x^2}{2})
-\frac{x}{2}\sqrt{4-x^2}
\big]. \label{eq:Cir,1 blue}
\end{align}

{\color{reviewtext}The coverage fractions in this non-overlap regime are
\begin{equation}
\left\{\begin{aligned}
&\mathrm{cp}_1^{\rm Cir,1}(x)=x^2+\frac{4A_{\rm blue}^{\rm Cir,1}}{\pi R_i^2},\\
&\mathrm{cp}_0^{\rm Cir,1}(x)=1-\mathrm{cp}_1^{\rm Cir,1}(x),\\
&\mathrm{cp}_k^{\rm Cir,1}(x)=0,\quad k\ge2.
\end{aligned}\right.
\label{eq:cir1-probabilities}
\end{equation}}

For the regime \(\frac12 < x \le \frac{1}{\sqrt2}\),
the area of the intersection between one neighbor disk and
the detection circle is given in \eqref{eq:Cir,1 blue}.
{\color{reviewtext}The area of one center--neighbor overlap is}
\begin{align}
A_{\rm orange}^{\rm Cir,2}(x)=R_i^2\Big[
2x^2\arccos(\frac{1}{2x})
-\frac{1}{2}\sqrt{\,4x^2-1\,}\Big].      \label{eq:circular orange lens}
\end{align}

{\color{reviewtext}
The four center--neighbor overlaps are disjoint, with no triple overlap.
The corresponding probabilities are
\begin{equation}
\left\{\begin{aligned}
&\mathrm{cp}_2^{\rm Cir,2}(x)=\frac{4A_{\rm orange}^{\rm Cir,2}}{\pi R_i^2},\\*
&\mathrm{cp}_1^{\rm Cir,2}(x)=x^2+\frac{4A_{\rm blue}^{\rm Cir,1}
-8A_{\rm orange}^{\rm Cir,2}}{\pi R_i^2},\\*
&\mathrm{cp}_0^{\rm Cir,2}(x)=1-\mathrm{cp}_1^{\rm Cir,2}(x)-\mathrm{cp}_2^{\rm Cir,2}(x),\\*
&\mathrm{cp}_k^{\rm Cir,2}(x)=0,\quad k\ge3.
\end{aligned}\right.
\label{eq:cir2-probabilities}
\end{equation}
}

{\color{reviewtext}
\begin{samepage}
\begin{proof}
The detailed geometric derivations of \eqref{eq:Cir,1 blue}--\eqref{eq:cir2-probabilities} for Regimes~1 and~2 of the single-layer circular layout are provided in Supplementary Sections~S2.1.1 and~S2.1.2.
\end{proof}
\end{samepage}
}

{\color{reviewtext}
For $1/\sqrt2\le x\le\sqrt{2-\sqrt2}$, four symmetric triple-overlap regions appear, as shown in Fig.~\ref{Cir,333}. Normalizing their total area by $\pi R_i^2$ gives the exactly-three coverage probability
}
\begin{equation}
\begin{aligned}
&\mathrm{cp_3^{Cir,3}}(x)
= \frac{4}{\pi}\bigg[
  2x^2\arccos(\frac{1}{2x})
 + x^2\arccos(\frac{1}{\sqrt2\,x})
 \\
 &\quad{}- \frac{\pi}{2}x^2
 + \frac{1}{2}
 - \frac{1}{2}\big(\sqrt{4x^2-1}+\sqrt{2x^2-1}\big)
\bigg],
\end{aligned}
\label{circular 3}
\end{equation}
The corresponding coverage probability of the target detected by $k=0,1,2$ sensors is
\begin{align}
\begin{cases}
    \mathrm{cp}_2^{\rm Cir,3}(x) = \frac{1}{\pi}\bigg[-16x^2 \arccos(\frac{1}{2x})
   \\
   \quad - 4x^2 \arccos(\frac{1}{\sqrt{2}\,x})
     \\
   \quad +6\pi x^2- 6
   + 4\sqrt{4x^2-1}
   + 2\sqrt{2x^2-1}\bigg],\\
   \mathrm{cp}_1^{\rm Cir,3}(x) =-5x^2
+\frac{4}{\pi}\Big[
x^2\arccos(\frac{x}{2})
+2x^2\arccos(\frac{1}{2x})
\\
\quad -x^2\arccos(\frac{1}{\sqrt{2}\,x})
+\arccos(1-\frac{x^2}{2})
\\
\quad -\frac{x}{2}\sqrt{4-x^2}
-\frac{1}{2}\sqrt{\,4x^2-1\,} +\frac{1}{2}\sqrt{\,2x^2-1\,}
+\frac{3}{2}\Big],\\
    \mathrm{cp}_0^{\rm Cir,3}(x) = 1 - \sum_{i=1}^3\mathrm{cp}_i^{\rm Cir,3}(x).
\end{cases}
\label{circular3 1}
\end{align}

{\color{reviewtext}
\begin{samepage}
\begin{proof}
The detailed geometric derivations of \eqref{circular 3} and \eqref{circular3 1} for Regime~3 of the single-layer circular layout are provided in Supplementary Section~S2.1.3.
\end{proof}
\end{samepage}
}

{\color{reviewtext}
For $\sqrt{2-\sqrt2}<x\le1$, four adjacent-neighbor overlap lenses extend
beyond the monitoring disk. Let $A_{\rm gray}^{\rm Cir,4}$ denote one
excluded portion. Define the angles
\begin{equation}
\left\{\begin{aligned}
&\eta(x)=\arccos\frac{1}{\sqrt2x}-\arccos\frac{x}{2}+\frac\pi4,\\
&\zeta(x)=2\arccos\left(1-\frac{x^2}{2}\right)-\frac\pi2.
\end{aligned}\right.
\end{equation}
The excluded area has the closed form
\begin{equation}
\begin{aligned}
&A_{\rm gray}^{\rm Cir,4}
=\frac{R_i^2}{8}\left(x\sqrt{4-x^2}+x^2-2\right)\\
&\quad{}\times\left(x^2-x\sqrt{4-x^2}+2\sqrt{2x^2-1}\right)\\
&\quad{}+R_i^2x^2\bigl(\eta-\sin\eta\bigr)
-\frac{R_i^2}{2}\bigl(\zeta-\sin\zeta\bigr).
\end{aligned}
\label{eq:gray_closed_main}
\end{equation}
Only the exactly-two region is clipped. The resulting probabilities are
\begin{equation}
\left\{\begin{aligned}
&\mathrm{cp}_3^{\rm Cir,4}(x)=\mathrm{cp}_3^{\rm Cir,3}(x),\\
&\mathrm{cp}_2^{\rm Cir,4}(x)=\mathrm{cp}_2^{\rm Cir,3}(x)
-\frac{4A_{\rm gray}^{\rm Cir,4}}{\pi R_i^2},\\
&\mathrm{cp}_1^{\rm Cir,4}(x)=1-\mathrm{cp}_2^{\rm Cir,4}(x)-\mathrm{cp}_3^{\rm Cir,4}(x),\\
&\mathrm{cp}_0^{\rm Cir,4}(x)=0.
\end{aligned}\right.
\label{eq:cir4_prob}
\end{equation}
\begin{samepage}
\begin{proof}
The detailed geometric derivations of \eqref{eq:gray_closed_main} and \eqref{eq:cir4_prob} for Regime~4 of the single-layer circular layout are provided in Supplementary Section~S2.1.4.
\end{proof}
\end{samepage}
}

{\color{reviewtext}
\subsection{Second-Layer Circular Deployment}
For the two-layer deployment, the monitoring disk has radius $2R_i$.
The center sensor and four first-ring sensors have fully contained perception
disks for $0<x\le1$, while each of the eight outer-ring disks contributes the
clipped area
\begin{equation}
\begin{aligned}
&A_{\rm blue}^{\rm CCir,1}(x)
=R_i^2\bigg[x^2\arccos\frac{x}{4}
 +4\arccos\left(1-\frac{x^2}{8}\right)\\
&\quad{}-\frac{x}{2}\sqrt{16-x^2}\bigg].
\end{aligned}
\label{eq:two_layer_core_blue}
\end{equation}
There are eight overlap regimes, with boundaries $t_0=0$, $t_8=1$, and
\begin{equation}
\left\{\begin{aligned}
&t_1=\frac12,\quad t_2=\frac1{\sqrt2},\quad
 t_3=\frac{\sqrt{5-2\sqrt2}}2,\\
&t_4=\sqrt{2-\sqrt2},\quad
 t_5=\sqrt{8-4\sqrt{2+\sqrt2}},\\
&t_6=\sqrt{\frac{14-9\sqrt2}{2}},\quad
 t_7=\sqrt{\frac{137-48\sqrt2}{98}}.
\end{aligned}\right.
\label{eq:two_layer_core_thresholds}
\end{equation}
Regime $r$ corresponds to $t_{r-1}<x\le t_r$, with continuous values at
the boundaries. For compactness, write $A_k^{(r)}$ for the area covered by
exactly $k$ sensors in this regime. Table~\ref{tab:two_layer_core_areas}
gives the two- and three-sensor areas.
The complete distribution follows from
\begin{equation}
\left\{\begin{aligned}
&A_1^{(r)}=5\pi R_p^2+8A_{\rm blue}^{\rm CCir,1}
             -2A_2^{(r)}-3A_3^{(r)},\\
&A_0^{(r)}=4\pi R_i^2-\sum_{k=1}^3 A_k^{(r)},\\
&\mathrm{cp}_k^{\rm CCir,r}(x)=\frac{A_k^{(r)}}{4\pi R_i^2},\quad k=0,1,2,3.
\end{aligned}\right.
\label{eq:two_layer_core_prob}
\end{equation}
Here $A_{\rm orange}^{\rm Cir,2}$ is a lens between sensors separated by
$R_i$, and $A_{\rm green}^{\rm Cir,3}$ and
$A_{\rm orange}^{\rm Cir,3}$ are the central triple-overlap and aggregate
exactly-two areas. They are available directly from the preceding results as
$A_{\rm green}^{\rm Cir,3}=\pi R_i^2\mathrm{cp}_3^{\rm Cir,3}/4$ and
$A_{\rm orange}^{\rm Cir,3}=\pi R_i^2\mathrm{cp}_2^{\rm Cir,3}$.
In Table~\ref{tab:two_layer_core_areas}, the superscripts identify these area functions, and any earlier-regime expression is evaluated algebraically at the current $x$.

\begin{table}[t]
\color{reviewtext}
\centering
\caption{Area construction for the eight two-layer regimes. Arguments $x$ are omitted.}
\label{tab:two_layer_core_areas}
\setlength{\tabcolsep}{2pt}
\renewcommand{\arraystretch}{1.32}
\begin{tabular}{@{}cll@{}}
\toprule
$r$ & $A_2^{(r)}$ & $A_3^{(r)}$ \\
\midrule
1 & $0$ & $0$ \\
2 & $8A_{\rm orange}^{\rm Cir,2}$ & $0$ \\
3 & $4A_{\rm orange}^{\rm Cir,2}+A_{\rm orange}^{\rm Cir,3}$ & $4A_{\rm green}^{\rm Cir,3}$ \\
4 & $A_2^{(3)}+8A_{\rm orange}^{\rm small}$ & $4A_{\rm green}^{\rm Cir,3}$ \\
5 & $A_2^{(4)}+8A_{\rm orange}^{\rm small,out}$ & $4A_{\rm green}^{\rm Cir,3}$ \\
6 & $A_2^{(4)}+8A_{\rm orange}^{\rm small,in}$ & $4A_{\rm green}^{\rm Cir,3}$ \\
7 & $A_2^{(6)}-24A_{\rm green}^{\rm corner}$ & $A_3^{(6)}+8A_{\rm green}^{\rm corner}$ \\
8 & $A_2^{(7)}-12A_{\rm green}^{\rm NEP_1}$ & $A_3^{(7)}+4A_{\rm green}^{\rm NEP_1}$ \\
\bottomrule
\end{tabular}
\end{table}

The additional pairwise area $A_{\rm orange}^{\rm small}$ comes from an
inner-ring sensor and an outer-ring diagonal sensor.
The areas $A_{\rm orange}^{\rm small,out}$ and
$A_{\rm orange}^{\rm small,in}$ describe an adjacent outer-ring lens
before and after clipping by the monitoring boundary.
The final two regimes add eight corner triple-overlap patches
$A_{\rm green}^{\rm corner}$ and four patches
$A_{\rm green}^{\rm NEP_1}$.
Each additional triple patch changes the exactly-one, exactly-two, and
exactly-three areas in the proportions $3,-3,1$, explaining the last two
rows of the table.

\begin{samepage}
\begin{proof}
The detailed geometric derivations of the eight-regime areas in Table~\ref{tab:two_layer_core_areas} and the probabilities in \eqref{eq:two_layer_core_prob} are provided in Supplementary Section~S2.2.
\end{proof}
\end{samepage}
}

{\color{black}
\subsection{Effect of adding a circular layer}\label{sec:adjacent_layer}
We consider expansion from $N$ to $N+1$ layers with the existing sensor coordinates unchanged. Let $D_N=\{\bm z\in\mathbb R^2:\|\bm z\|\le NR_i\}$ denote the monitoring disk. It expands to $D_{N+1}$, and the new sensors lie at radius $(N+1)R_i$.

\begin{samepage}
\begin{proposition}[Adjacent-layer coverage-probability bound]\label{prop:circular_finite_step}
Fix $0<x\le1$. Let $p_N$ denote $\mathrm{cp}_k^{\mathrm{Cir}}(x;N)$ for a fixed $k$, $P_{\mathrm{det}}^{\mathrm{Cir}}(x;N)$, or $P_{\mathrm{loc}}^{\mathrm{Cir}}(x;N)$, evaluated over $D_N$. For every $N\ge1$,
\begin{equation}
|p_{N+1}-p_N|\le\frac{2N+1}{(N+1)^2}.
\label{eq:cp-difference-final}
\end{equation}
\end{proposition}
\end{samepage}
\begin{proof}
Every new sensor is more than $R_i\ge R_p$ from every interior point of $D_N$, so adding the ring leaves coverage counts there unchanged. Possible tangencies at $x=1$ have zero area. Let $q$ be the probability of the same event over the added annulus $D_{N+1}\setminus D_N$, evaluated using all nodes of the $(N+1)$-layer deployment. Area-weighted averaging gives
\begin{equation}
p_{N+1}=\frac{N^2p_N+(2N+1)q}{(N+1)^2}.
\label{eq:circular_layer_mixture}
\end{equation}
Therefore, $p_{N+1}-p_N=(2N+1)(q-p_N)/(N+1)^2$. The result follows from $0\le p_N,q\le1$.
\end{proof}

This result bounds the change caused by one added layer. It provides neither an error bound to an infinite-layer limit nor a sign for the probability change. The trends in Fig.~\ref{fig:covergence} describe the tested finite layer counts. Convergence of the circular construction remains an open analytical question.
}

\section{\textcolor{reviewtext}{Deployment Analysis and Design}}\label{sec:radius_design}
{\color{black}
\subsection{Early-warning area}\label{sec:early_warning}
For the complete nominal triangular and square deployments with $N\ge2$ and $0<x\le1$, the early-warning areas are
\begin{equation}\label{eq:early_warning_polygon}
\left\{\begin{aligned}
&|\mathcal A_{\mathrm{ew}}^{\mathrm{Tri}}(x;N)|=R_i^2\bigl[3(N-1)g(x)+\pi x^2\bigr],\\
&|\mathcal A_{\mathrm{ew}}^{\mathrm{Sq}}(x;N)|=R_i^2\bigl[4(N-1)g(x)+\pi x^2\bigr],
\end{aligned}\right.
\end{equation}
where the contribution along a boundary interval of length $R_i$ is determined by
\begin{equation}\label{eq:early_warning_strip}
g(x)=\begin{cases}
\pi x^2/2,&0<x\le1/2,\\
\frac12\sqrt{x^2-\frac14}+x^2\arcsin\!\left(\frac{1}{2x}\right),&1/2<x\le1.
\end{cases}
\end{equation}
For the circular deployment, let $m_N$ denote the number of sensors on the outer ring, with $m_1=4$ and $m_N=8(N-1)$ for $N\ge2$. With $\phi=\min\{\pi/m_N,2\arcsin[x/(2N)]\}$, its early-warning area is
\begin{equation}\label{eq:early_warning_circular}
\begin{aligned}
&|\mathcal A_{\mathrm{ew}}^{\mathrm{Cir}}(x;N)|
=m_NR_i^2\Bigl[(x^2-N^2)\phi\\
&\quad{}+\frac{N^2}{2}\sin(2\phi)
+N\sin\phi\sqrt{x^2-N^2\sin^2\phi}\\
&\quad{}+x^2\arcsin\!\left(\frac{N\sin\phi}{x}\right)\Bigr].
\end{aligned}
\end{equation}
These expressions account for the exterior disk union, including gaps between adjacent sensing disks. {\color{black}The complete geometric derivations of \eqref{eq:early_warning_polygon}--\eqref{eq:early_warning_circular} are provided in Supplementary Section~S4.} Dividing the early-warning areas by the corresponding detection areas in \eqref{A_det} gives the ratios in Fig.~\ref{fig:bound}.
}

\subsection{\textcolor{reviewtext}{Radius selection under coverage requirements}}
{\color{black}
This inverse design is restricted to $0<x\le1$ and to the probability model of the selected layout: periodic-cell probabilities for the triangular and square layouts, and probabilities over the monitoring disk of radius $NR_i$ for the circular layout. {\color{black}For a given layout $\mathcal T$ and network scale $N$, define the detection probability as $P_{\mathrm{det}}^{\mathcal T}(x;N)\triangleq1-\mathrm{cp}_{0}^{\mathcal T}(x;N)$. Let $P_{\mathrm{det}}^{\mathrm{req}}\in(0,1)$ and $P_{\mathrm{loc}}^{\mathrm{req}}\in(0,1)$ denote the required detection probability and the required geometric localizability probability. The feasible normalized radii for the detection and geometric localizability requirements are
\begin{equation}
\left\{\begin{aligned}
&\mathcal X_{\mathrm{det}}^{\mathcal T,N}\triangleq
\left\{x\in(0,1]:P_{\mathrm{det}}^{\mathcal T}(x;N)\ge P_{\mathrm{det}}^{\mathrm{req}}\right\},\\*
&\mathcal X_{\mathrm{loc}}^{\mathcal T,N}\triangleq
\left\{x\in(0,1]:P_{\mathrm{loc}}^{\mathcal T}(x;N)\ge P_{\mathrm{loc}}^{\mathrm{req}}\right\},
\end{aligned}\right.
\end{equation}
and the corresponding required radii are $x_{\mathrm{det}}^{\mathcal T,N}\triangleq\inf\mathcal X_{\mathrm{det}}^{\mathcal T,N}$ and $x_{\mathrm{loc}}^{\mathcal T,N}\triangleq\inf\mathcal X_{\mathrm{loc}}^{\mathcal T,N}$. When both requirements must be satisfied, the required normalized perception radius is}
\begin{equation}\color{black}
x_{\mathrm{req}}^{\mathcal T,N}\triangleq\max\left\{x_{\mathrm{det}}^{\mathcal T,N},x_{\mathrm{loc}}^{\mathcal T,N}\right\}.
\end{equation}
For each of these fixed geometries and target regions, enlarging the sensing disks makes detection and at-least-three-sensor coverage events nested. Their area probabilities are continuous and nondecreasing in $x$, and tend to zero as $x\downarrow0$. Since the prescribed probabilities are positive, every finite threshold above is attained, and both requirements hold for $x_{\mathrm{req}}^{\mathcal T,N}\le x\le1$.

If either restricted feasible set is empty, the corresponding required radius is set to $+\infty$ by convention. This indicates that the requirement cannot be met within the analyzed range under the adopted coverage model. It does not rule out a feasible sensing radius with $x>1$. Larger radii can be evaluated numerically using the finite-coordinate coverage formulation in \eqref{eq:general_coverage_count}--\eqref{eq:general_task_prob}, with the intended sensor coordinates and monitoring region.

When $x_{\mathrm{req}}^{\mathcal T,N}$ defined above is finite, the modeled requirements hold for $x_{\mathrm{req}}^{\mathcal T,N}\le R_p/R_i\le1$. For fixed $R_i$, the corresponding radius threshold is $R_p=x_{\mathrm{req}}^{\mathcal T,N}R_i$. Using the same threshold to vary $R_i$ assumes that the deployment and monitoring region are scaled together. For a fixed physical monitoring region, each finite candidate must be checked using its actual sensor coordinates and boundary in \eqref{eq:general_coverage_count}--\eqref{eq:general_task_prob}.

{\color{reviewtext}The layout choice depends on the dominant deployment objective.} 
{\color{black}Positive-area three-sensor coverage first appears for $x>1/\sqrt{3}$ in the triangular unit cell and for $x>1/\sqrt{2}$ in the square and considered one- and two-layer circular layouts. At the respective critical values, the three-sensor intersections have zero area.}
Stronger localizability requirements should be assessed within the same stated model and range when using the required-radius threshold above.
Choosing a physical deployment also requires specifying its area, node count, and corresponding $R_i$.

Under a limited sensor budget, candidate deployments are first screened by $M_{\mathcal T}(N)\le M_{\max}$. If no radius satisfies both requirements within $0<x\le1$, the candidate is retained for finite-coordinate numerical evaluation at larger radii, subject to the available sensing range. This evaluation uses all $M$ sensors and holds the sensor coordinates and monitoring region fixed throughout the radius search. Both requirements are re-evaluated for this finite deployment without extrapolating the closed forms beyond their analyzed range.
Among candidates that satisfy both requirements, the final layout can be selected by comparing the required sensing radius, the detection efficiency $\eta_{\mathrm{det}}^{\mathcal T}(N)$, and the boundary-effect ratio $\beta^{\mathcal T}(x;N)$, with analytical quantities used only within their stated validity ranges.

}

{\color{black}
For bounded node displacement, the sufficient additive radius margin derived in Section~\ref{sec:drift_margin} is evaluated in Section~\ref{sec:drift_validation} using the actual displaced coordinates. This margin is tied to the specified displacement bound and does not calibrate acoustic-channel or detector uncertainty. When a compensated radius exceeds the analyzed range $0<x\le1$, coverage is evaluated from the finite sensor coordinates because the nominal closed forms no longer apply.
}

{\color{black}
\subsection{Coverage preservation under bounded node displacement}\label{sec:drift_margin}
Consider a fixed monitoring region $\mathcal A$ with finite positive area and nominal sensor coordinates $\{\mathbf s_i\}_{i=1}^{M}$. Let $R_0>0$ be the common nominal sensing radius. Suppose that every displaced coordinate $\widetilde{\mathbf s}_i$ satisfies $\|\widetilde{\mathbf s}_i-\mathbf s_i\|\le\delta$, where $\delta\ge0$ is the displacement bound. A common sensing radius $R_p\ge R_0+\delta$ after displacement is sufficient to retain every nominal sensor--target coverage incidence.

The complete proof is provided in Supplementary Section~S6.1.

The condition holds for every displacement satisfying the bound, without assuming a stochastic motion model. It is sufficient and need not be the smallest radius adjustment required to meet a prescribed coverage probability. Its guarantee is relative to the nominal finite deployment over the specified monitoring region.
}

\begin{figure*}
    \centering
    \subfigure[Triangular layout.]
    {\includegraphics[width=0.4\linewidth]{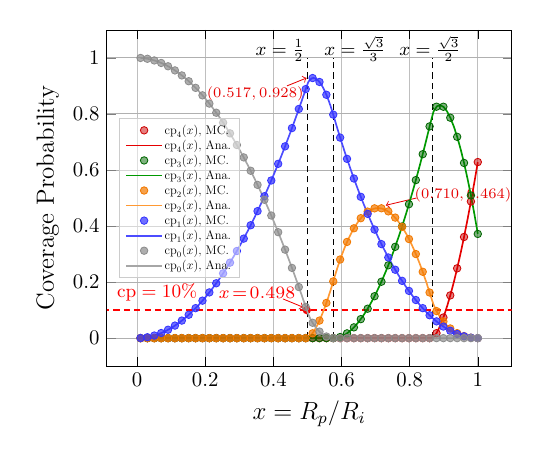}}
    \hspace{8mm}
    \subfigure[Square layout.]{\includegraphics[width=0.4\linewidth]{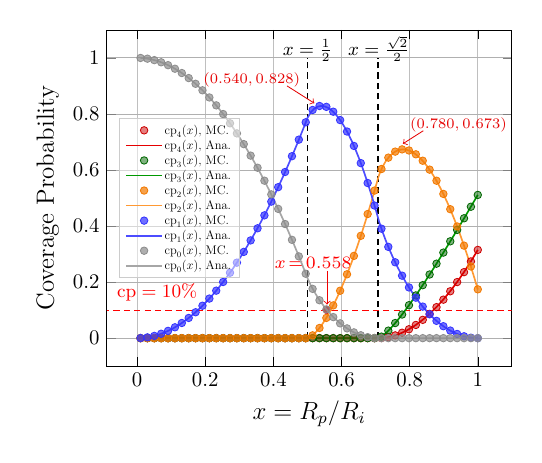}}
    \subfigure[Circular layout.]{\includegraphics[width=0.4\linewidth]{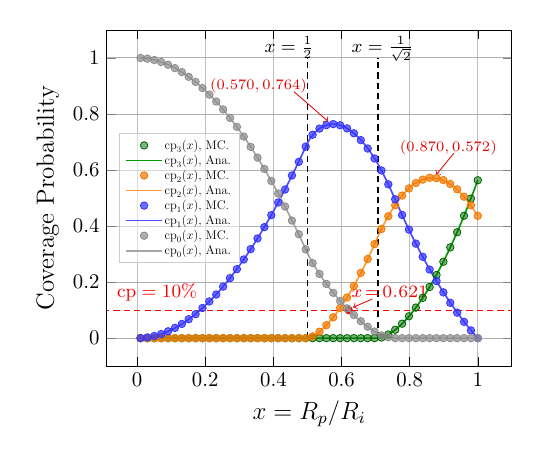}}
    \hspace{8mm}
    \subfigure[2-layer
    circular layout.]{\includegraphics[width=0.4\linewidth]{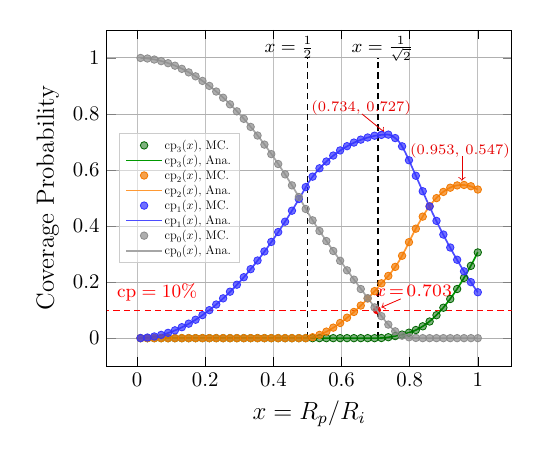}}
    \captionsetup{labelfont={color=black}}
    \caption{{\color{black}
{\color{black}Exactly-$k$ coverage probability} $\mathrm{cp}^{\mathcal T}_k(x)$ versus the normalized sensing radius $x=R_p/R_i$ under triangular, square, one-layer circular, and two-layer circular layouts. Markers show Monte Carlo results, solid curves show analytical results, vertical dashed lines mark topology changing thresholds, and the red dashed line $\mathrm{cp}=10\%$ indicates the $90\%$ detection-reliability reference. {\color{black}For the one- and two-layer circular layouts, $\mathrm{cp}_3^{\rm Cir}=P_{\rm loc}^{\rm Cir}$ over $0<x\le1$.}
}}
    \label{CP_total}
\end{figure*}

\begin{figure*}
    \centering
    \subfigure[Under-perception probability.]
    {\includegraphics[width=0.4\linewidth]{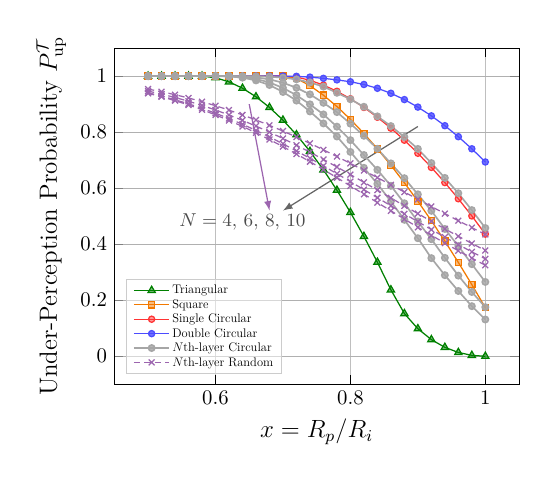}\label{un prob}}
    \hspace{6mm}
    \subfigure[Localization probability.]{\includegraphics[width=0.4\linewidth]{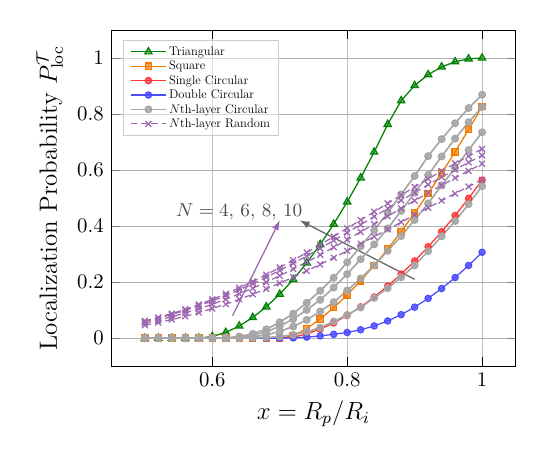}\label{loc prob}}
    \captionsetup{labelfont={color=black}}
    \caption{{\color{black}Under-perception probability $P_{\rm up}^{\mathcal T}$ and localization probability $P_{\rm loc}^{\mathcal T}$ {\color{black}($k\ge3$)} versus the normalized sensing radius $x=R_p/R_i$ for triangular, square, single- and double-layer circular layouts, together with $N$-layer circular layouts and matched random deployments for $N=4,6,8,10$.}}
    \label{CP_un_loc}
\end{figure*}

\section{\textcolor{reviewtext}{Simulation Results and Commentary}}
\label{sec:numerical}
In all figures,
we adopt the labels “MC.” and “Ana.” to differentiate the
Monte Carlo and Analytical results, respectively.
{\color{reviewtext}
The simulations have two purposes. First, the Monte Carlo samples verify the closed-form expressions derived from the geometric partitions. {\color{black}The triangular and square results in Fig.~\ref{CP_total} use representative periodic cells, whereas the one- and two-layer circular results use their corresponding finite monitoring regions. The finite-deployment comparison in Fig.~\ref{fig:covergence} additionally evaluates triangular and square localization probabilities over their complete monitoring regions. The early-warning-area calculation is treated separately in Section~\ref{sec:early_warning}.} Second, the same curves are used as design curves, from which one can read the minimum normalized sensing radius required for a target detection or localizability requirement. Thus, the simulations are not only consistency checks of the formulas, but also illustrate how the proposed analysis can be used for deployment planning.
}

\subsection{\textcolor{reviewtext}{Coverage Probabilities and Layout Comparison}}
\label{sec:coverage_order_results}
Fig.~\ref{CP_total} shows the evolution of the $k$th-order coverage probabilities $\mathrm{cp}_k^{\mathcal T}(x)$ with the normalized sensing radius $x=R_p/R_i$ for the triangular, square, one-layer circular, and two-layer circular layouts. The Monte Carlo markers are in excellent agreement with the analytical curves over the entire range of $x$, thereby substantiating the piecewise closed-form expressions obtained from the geometry-based partitioning.
The vertical dashed lines indicate the critical values of $x$ at which the overlap topology changes. When $x$ increases across these thresholds, neighboring sensing disks move from being disjoint to exhibiting pairwise intersections, and subsequently to forming triple or quadruple overlaps. As a result, higher-order coverage events emerge after their corresponding
thresholds and then evolve as probability mass is redistributed among
different coverage orders.
{\color{black}For the triangular layout, $\mathrm{cp}_3$ initially continues to increase after exact-four coverage appears. Its subsequent decline reflects the redistribution of covered area into exact-four coverage, while the task probability $P_{\rm loc}^{\rm Tri}=\mathrm{cp}_3^{\rm Tri}+\mathrm{cp}_4^{\rm Tri}$ remains nondecreasing. The geometric partitions identify the regions responsible for this change in coverage multiplicity, which does not indicate a loss of at-least-three-sensor observability.} In contrast, lower-order events, most notably $\mathrm{cp}_1$, typically follow a unimodal profile. This behavior reflects a redistribution of probability mass from sparse single coverage to redundant multi-coverage as overlaps expand. The threshold at which $\mathrm{cp}_0(x)$ vanishes marks the onset of full
coverage.
In the triangular panel, this occurs at $x=1/\sqrt{3}$, whereas the
rightmost line at $x=\sqrt{3}/2$ marks the onset of exact-four coverage.
The horizontal red dashed line at $\mathrm{cp}=10\%$ serves as a unified reliability criterion for sensing. Since $\mathrm{cp}_0(x)$ represents the probability that a point remains undetected, $\mathrm{cp}_0(x)\le 0.1$ is equivalent to $1-\mathrm{cp}_0(x)\ge 0.9$, meaning that the probability of being detected by at least one sensor reaches $90\%$. Therefore, the intersection of this line with $\mathrm{cp}_0(x)$ directly yields the minimum $x$ required to guarantee $90\%$ reliable sensing, as highlighted by the annotated intersection points in each panel.

The peak locations of $\mathrm{cp}_1(x)$ and $\mathrm{cp}_2(x)$ provide further operational insights. {\color{black}The maximum of $\mathrm{cp}_1$ identifies the regime where sensing is feasible but dominated by single-coverage regions, so overlap-induced constraints are scarce and {\color{black}multi-sensor observability remains limited}.} As $x$ increases further, overlaps proliferate and progressively shift probability mass from $\mathrm{cp}_1$ to $\mathrm{cp}_2$ and higher-order events, which necessarily causes $\mathrm{cp}_1$ to decline after its peak. Similarly, the peak of $\mathrm{cp}_2$ indicates the regime where double coverage is predominant, whereas beyond this point the growth of triple and quadruple overlaps diverts probability mass to higher-order events and reduces $\mathrm{cp}_2$.
{\color{black}A cross-layout comparison highlights the role of deployment geometry. Positive-area three-sensor coverage first appears above $x=1/\sqrt{3}$ in the triangular layout and $x=1/\sqrt{2}$ in the square and considered low-layer circular layouts. Beyond these thresholds, the overlap geometry and finite monitoring boundaries govern the growth of $P_{\mathrm{loc}}^{\mathcal T}$. These are comparisons at a common $x$, rather than at equal sensor density.}

Fig.~\ref{CP_un_loc} depicts two task-level probabilities as functions of the normalized sensing radius $x=R_p/R_i$ based on Definition~\ref{un and loc}. Fig.~\ref{un prob} shows the under-perception probability, which corresponds to the event that a target is covered by fewer than three sensors, and {\color{reviewtext}therefore does not satisfy the adopted geometric localizability condition.}
In Fig.~\ref{loc prob}, the localization probability $P_{\rm loc}^{\mathcal T}(x;N)$ corresponds to the complementary event of having at least triple coverage, i.e., $k\ge 3$, which {\color{reviewtext}satisfies the geometric localizability condition.} {\color{black}For the multilayer circular curves, this probability includes any nonzero contributions from $k=4,5,6$. The probability $\mathrm{cp}_3^{\rm Cir}$ alone describes exactly-three coverage. The bound of six applies to the nominal circular coordinates, not to the random deployment baseline.}
As $x$ increases, the overlap among neighboring sensing disks intensifies and progressively transfers probability mass from low-order coverage events to high-order ones.
Consequently, $P_{\rm up}^{\mathcal T}(x;N)$ decreases monotonically with $x$, whereas $P_{\rm loc}^{\mathcal T}(x;N)$ increases monotonically, in agreement with the earlier geometric regime analysis where regions
covered by at least three sensors emerge and expand after the critical
thresholds.
{\color{reviewtext}
To provide a comparison beyond formula verification, Fig.~\ref{CP_un_loc} also includes an $N$th-layer random deployment baseline. For each $N\in\{4,6,8,10\}$, the random baseline uses the same circular detection region and the same number of sensors as the corresponding $N$-layer circular layout. The sensor locations are independently and uniformly generated in the detection region, and the target locations are uniformly sampled from the same region. The random baseline is evaluated using the general finite-deployment coverage-count formulation in \eqref{eq:general_coverage_count}--\eqref{eq:general_task_prob}. In this evaluation, $\mathcal V$ is the random sensor coordinate set, $\mathcal A$ is the circular detection region, and $R_{p,i}=R_p=xR_i$ for all sensors. For each sampled target location $\mathbf z$, the coverage count $C(\mathbf z)$ gives the number of sensors that observe the target. The probabilities $P_{\rm up}$ and $P_{\rm loc}$ are then estimated from the events $C(\mathbf z)<3$ and $C(\mathbf z)\ge3$, respectively. This baseline is not intended as an optimized deployment method. It is used as an unstructured reference under the same geometric sensing model.
}
{\color{black}
The ordering in Fig.~\ref{CP_un_loc} reflects the coverage geometry at a common $x$, which does not impose equal sensor density. The triangular deployment reaches high $P_{\rm loc}$ at smaller $x$ in this comparison, followed by the square deployment. Discrete ring placement and finite boundaries leave a substantial fraction of the single- and double-layer circular monitoring regions with only one or two observing sensors. This ordering cannot be explained by sensor density alone.

} {\color{black}
For the circular layout, increasing $N$ adds sensors and enlarges the monitoring disk. The probability change depends on the coverage distribution in the added annulus, as characterized in Section~\ref{sec:adjacent_layer}. The smaller separation among the displayed finite-$N$ curves is a numerical observation and does not establish a limiting probability.
}
{\color{reviewtext}
Compared with the structured layouts, the random baseline shows a smoother transition as $x$ increases. Random placement may create local clusters that improve multi-coverage in some subregions, but it may also leave sparse subregions with insufficient coverage. Therefore, the random curves provide a useful unstructured reference, while the triangular, square, and circular layouts provide more traceable planning benchmarks with explicit geometric thresholds and closed-form performance laws.

}
{\color{black}The random baseline in Fig.~\ref{CP_un_loc} provides a comparison with unstructured placement under the same disk-sensing model, without imposing site-specific terrain constraints.}

\subsection{\textcolor{reviewtext}{Sensor Density and Deployment Size}}
\label{sec:density_size_results}

\begin{figure}[t]
\centering
\includegraphics[width=\columnwidth]{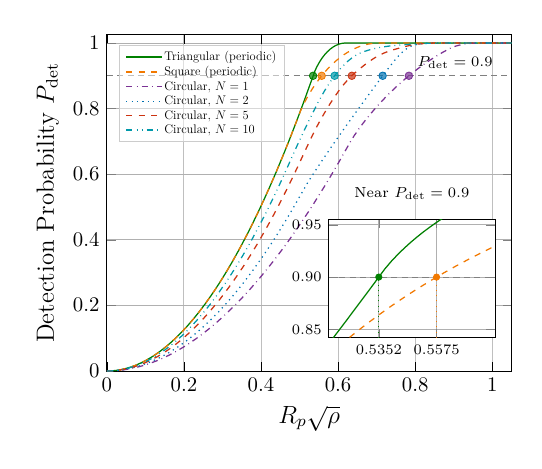}
\captionsetup{labelfont={color=black}}
\caption{\color{black}Detection probability versus $R_p\sqrt{\rho}$ for periodic triangular and square layouts and finite circular layouts with $N=1,2,5,10$. The horizontal dashed line marks $P_{\rm det}=0.9$, and the inset enlarges the triangular and square thresholds.}
\label{fig:density_normalized}
\end{figure}

{\color{black}
To account for unequal density, Fig.~\ref{fig:density_normalized} compares detection probabilities against $u=R_p\sqrt{\rho}$, where $\rho=M/A$ is the sensor density of a finite deployment. The periodic triangular and square references use $\rho_{\rm Tri}=2/(\sqrt{3}R_i^2)$ and $\rho_{\rm Sq}=1/R_i^2$, respectively, while the finite circular density is $\rho_{\rm Cir}=[4N(N-1)+5]/(\pi N^2R_i^2)$. Its ratio to the square density approaches $4/\pi$, so the approximately $27\%$ excess is an asymptotic statement rather than a property of every finite circular deployment. At $P_{\rm det}=0.9$, the triangular and square thresholds are $u\simeq0.535$ and $0.558$, respectively. The triangular radius advantage is thus about $4.0\%$ after density normalization, compared with $10.7\%$ when expressed in $x$. The corresponding circular thresholds are approximately $0.784$, $0.716$, $0.636$, and $0.591$ for $N=1,2,5,10$.

At a common $u$, the sum of the nominal sensing-disk areas per unit monitoring area is the same, $\pi u^2$, but their covered fractions need not coincide. In finite circular deployments, sensing-disk portions outside the monitoring boundary do not contribute to detection within that region, and the ring geometry distributes interior coverage unevenly. Boundary truncation and the spatial distribution of coverage therefore remain relevant even after density normalization. Fig.~\ref{fig:density_normalized} retains periodic triangular and square references. The finite deployments are compared under common area and budget constraints in Section~\ref{sec:worked_design}.
}

\begin{figure}
    \centering
    \includegraphics[width=1\linewidth]{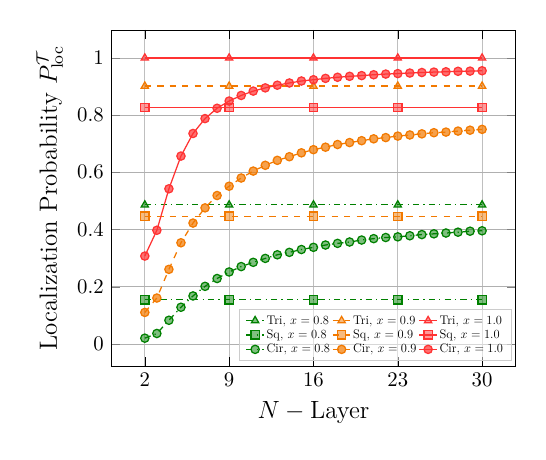}
    \captionsetup{labelfont={color=black}}
    \caption{\color{black} Probability $P_{\mathrm{loc}}^{\mathrm{Cir}}(x;N)$ of coverage by at least three sensors in circular deployments with $N=2,\ldots,30$ and $x=0.8,0.9,1.0$. For the triangular and square layouts, horizontal lines denote analytical probabilities and markers denote finite-deployment evaluations.}
    \label{fig:covergence}
\end{figure}

{\color{black}
Fig.~\ref{fig:covergence} displays circular localization probabilities for $N=2,\ldots,30$ and $x\in\{0.8,0.9,1.0\}$, together with the $N$-independent triangular and square analytical values. For the triangular and square layouts, the numerical markers use $2^{20}$ scrambled Sobol target points uniformly mapped over each complete finite monitoring region at $N=2,9,16,23,30$. Coverage by at least three sensors is determined from the actual finite coordinates. Across these layer counts and radius values, the maximum relative discrepancy $|P_{\rm loc,ana}-\widehat P_{\rm loc,fin}|/\widehat P_{\rm loc,fin}$ is $0.05382\%$, taking the finite-deployment estimate as the reference. The maximum absolute difference is $2.4032\times10^{-4}$. Under the conditions in Remark~\ref{rem:unit_cell_scope}, the two probabilities coincide analytically, so these numerical differences reflect finite-sample integration. The numerical markers therefore overlap the analytical lines at the scale of the figure.

For each tested radius, the circular probabilities increase over the sampled layer counts, with smaller adjacent changes toward the upper end of the displayed range. Since the circular monitoring disk also changes with $N$, adding sensors alone does not ensure a monotone probability increase, and the observed trends do not establish eventual monotonicity, asymptotic saturation, or a convergence rate. The finite-step bound in \eqref{eq:cp-difference-final} cannot be used as a bound on the cumulative change from many subsequent layers.
}

{\color{black}
\subsection{Sensitivity to Bounded Node Displacement}
\label{sec:drift_validation}
We evaluate complete triangular and square deployments with $M=91$ and $M=100$, respectively, under the sensor budget $M_{\max}=100$. Each monitoring region has area $A=10^4\,\mathrm{m}^2$ and remains fixed. Let $R_0$ denote the unrounded minimum radius satisfying $P_{\rm det}\ge0.9$ and $P_{\rm loc}\ge0.8$ according to Section~V-B, and let $\delta$ denote the maximum node displacement. We compare $R_p=R_0$ with the sufficient compensated radius $R_p=R_0+\delta$.

For each layout, we use $128$ independently displaced deployments at each $\delta/R_i\in\{0,0.01,0.02,0.05,0.10\}$, with $2^{17}$ scrambled Sobol target points per realization. The complete configuration, evaluation procedure, and numerical-refinement check are provided in Supplementary Section~S6.2.

\begin{figure}[t]
\color{black}
\captionsetup{labelfont={color=black}}
\centering
\includegraphics[width=\columnwidth]{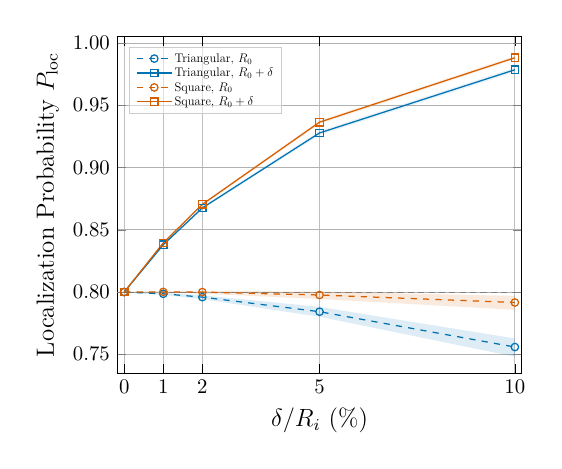}
\caption{\color{black} Sensitivity of finite-deployment at-least-three-sensor coverage ($P_{\mathrm{loc}}=\Pr\{C\ge3\}$) to bounded node displacement for the triangular ($M=91$, blue) and square ($M=100$, orange) candidates with $M_{\max}=100$ and nominal $P_{\rm loc}\ge0.8$. Dashed curves with circles use $R_p=R_0$, and solid curves with squares use $R_p=R_0+\delta$. Curves show means over $128$ realizations, and shaded bands show the $10$th--$90$th percentiles. The original monitoring regions are fixed, and $\delta/R_i$ uses each deployment's nominal spacing. The dotted reference is $P_{\mathrm{loc}}=0.8$.}
\label{fig:drift_sensitivity}
\end{figure}

Fig.~\ref{fig:drift_sensitivity} shows the mean at-least-three-sensor coverage and the $10$th--$90$th percentile range across the realizations. The comparison concerns the same two candidates with $M_{\max}=100$ and $P_{\rm loc}\ge0.8$, with their respective region shapes and sensor counts. The nominal finite-coordinate estimates are approximately $0.8$. At $\delta/R_i=0.10$, the uncompensated values are $0.7558$ and $0.7916$, while the compensated values are $0.9785$ and $0.9881$. Estimated $P_{\mathrm{det}}$ is one for every tested level and policy. The nominal joint design already provides substantial radius margin for one-sensor coverage, so the stricter three-sensor event reveals the sensitivity. Every sampled compensated coverage count was at least the nominal undisplaced count, consistent with the coverage-preservation argument in Section~\ref{sec:drift_margin}. 

\color{black}

The increased probabilities result from the increased sensing radius. The additive margin is sufficient to preserve the nominal finite-deployment coverage, although a smaller compensation may meet a prescribed coverage requirement. The nominal coverage must therefore first be checked over the intended region. For the square deployment, all nonzero compensated cases have $x>1$ and are evaluated directly from coordinates.
}

{\color{black}
\subsection{Layout and Sensing-Radius Selection}
\label{sec:worked_design}
Table~\ref{tab:design_guidelines} summarizes layout-specific operating points and deployment considerations. The listed $90\%$ detection thresholds are normalized radii $x$ read from Fig.~\ref{CP_total}, where $\mathrm{cp}_0(x)=10\%$. Equal $x$ does not imply equal sensor density. Fig.~\ref{fig:density_normalized} accounts for density, while the following comparison imposes common area and sensor-budget constraints.

\begin{table}[!b]
\color{reviewtext}
\centering
\captionsetup{labelfont={color=black}}
\caption{\color{black}Layout-specific operating points and deployment considerations.}
\label{tab:design_guidelines}
\scriptsize
\setlength{\tabcolsep}{3pt}
\renewcommand{\arraystretch}{1.25}
\begin{tabular}{@{}p{0.23\columnwidth}p{0.22\columnwidth}p{0.45\columnwidth}@{}}
\toprule
\textbf{Layout} &
\textcolor{black}{\textbf{$90\%$ detection threshold $x$}} &
\textbf{Design implication} \\
\midrule
Triangular &
\textcolor{black}{$x\approx0.498$} &
\textcolor{black}{Reaches high $P_{\mathrm{loc}}^{\rm Tri}(x)$ at smaller $x$ in the plotted comparison. Convert to physical radius under the area and node constraints.} \\
\midrule
Square &
$x\approx0.558$ &
\textcolor{black}{Regular-grid deployment with the highest asymptotic intended area per sensor at fixed $R_i$.} \\
\midrule
One-layer circular &
$x\approx0.621$ &
\textcolor{black}{Useful for centered surveillance, with three-sensor coverage starting at a larger $x$ than in the triangular layout.} \\
\midrule
Two-layer circular &
$x\approx0.703$ &
\textcolor{black}{Suitable for radial expansion. Evaluate additional layers under the intended area and sensor budget.} \\
\midrule
Random or irregular &
Evaluate numerically &
{\color{black}Recompute probabilities from the actual sensor coordinates and monitoring boundary under the disk model.} \\
\bottomrule
\end{tabular}
\end{table}

{\color{reviewtext}The square layout is a balanced choice when a simple regular grid and high detection-area efficiency are desired.}
{\color{black}The circular layout is suitable for radial expansion from a center node or for naturally circular monitoring regions, but Fig.~\ref{CP_un_loc}(b) and Fig.~\ref{fig:covergence} show that it may need more layers or a larger $x$ to reach the same localizability level.}
{\color{black}For circular candidates, smaller changes in the plotted probabilities can inform comparisons among finite layer counts under the intended monitoring-region and sensor-budget constraints, but do not identify a generally valid layer count beyond which further expansion ceases to be useful.}
{\color{reviewtext}Random or irregular deployments should be evaluated with the general coverage-count formulation rather than inferred directly from the closed-form structured-layout curves.}

Consider an intended surveillance area of $A=10^4\,\mathrm{m}^2$ and sensor budget limits $M_{\max}=100,200,300,400$. For each budget, we compare the largest complete triangular, square, and circular deployments satisfying $M\le M_{\max}$. Their spacings follow from the corresponding areas in \eqref{A_det}. The comparison retains each layout's prescribed region shape and reports its actual sensor count, since complete configurations need not exhaust the budget.

Table~\ref{tab:worked_design} gives the minimum physical sensing radii satisfying $P_{\rm det}\ge0.9$ together with either $P_{\rm loc}\ge0.8$ or $P_{\rm loc}\ge0.9$. The radii are computed by geometric area integration over each finite monitoring region using the actual sensor coordinates and all coverage orders. This evaluation also covers radii with $R_p/R_i>1$ without extrapolating the regime-limited analytical expressions. Independent coordinate-based checks use four scrambled Sobol sets of $2^{19}$ uniformly mapped target points per candidate. The pooled $P_{\rm loc}$ estimates agree with the integration targets to within $2\times10^{-4}$. At the unrounded thresholds, the localization requirement is active and the modeled detection probability is one.

\begin{table}[t]
\color{black}
\captionsetup{labelfont={color=black}}
\centering
\caption{\color{black}Required sensing radii for complete deployments with area $A=10^4\,\mathrm{m}^2$ under common sensor budget limits.}
\label{tab:worked_design}
\fontsize{7.5}{9}\selectfont
\setlength{\tabcolsep}{4pt}
\renewcommand{\arraystretch}{1.15}
\begin{tabular}{@{}rlrrr@{}}
\toprule
\textbf{Budget} & \textbf{Layout} & \textbf{Sensors} & \multicolumn{2}{c}{\textbf{Required $R_p$ (m)}} \\
$M_{\max}$ & & $M$ & $P_{\rm loc}\ge0.8$ & $P_{\rm loc}\ge0.9$ \\
\midrule
100 & Triangular & 91 & 10.984 & 11.389 \\
 & Square & 100 & 11.041 & 11.385 \\
 & Circular ($N=5$) & 85 & 11.835 & 12.479 \\
\midrule
200 & Triangular & 190 & 7.323 & 7.593 \\
 & Square & 196 & 7.644 & 7.882 \\
 & Circular ($N=7$) & 173 & 8.096 & 8.486 \\
\midrule
300 & Triangular & 300 & 5.731 & 5.942 \\
 & Square & 289 & 6.211 & 6.404 \\
 & Circular ($N=9$) & 293 & 6.146 & 6.421 \\
\midrule
400 & Triangular & 378 & 5.070 & 5.257 \\
 & Square & 400 & 5.230 & 5.393 \\
 & Circular ($N=10$) & 365 & 5.483 & 5.727 \\
\bottomrule
\end{tabular}
\par\vspace{3pt}
\begin{minipage}{\columnwidth}
\fontsize{7}{8.5}\selectfont
Both radius columns also impose $P_{\rm det}\ge0.9$. Each row uses the largest complete configuration of its layout within its budget. For circular deployments, $N$ is the number of layers. Sensing radii are rounded upward to $0.001$\,m.
\end{minipage}
\end{table}

At $M_{\max}=100$, the triangular and square candidates require almost identical radii for $P_{\rm loc}\ge0.9$, while the triangular candidate uses nine fewer sensors. At the three larger budgets, the triangular candidates require the smallest radii among the listed configurations. At $M_{\max}=300$, the nine-layer circular candidate requires a slightly smaller radius than the square candidate for $P_{\rm loc}\ge0.8$, and a similar radius for $P_{\rm loc}\ge0.9$. At $M_{\max}=400$, the circular candidate uses $365$ sensors and requires larger radii than the square candidate, which uses all $400$ sensors. The relative performance therefore also depends on how each complete configuration fits the budget.

These results support layout selection according to the sensing requirement, actual node count, and admissible region shape. For a fixed site boundary or an exactly fixed number of sensors, the coordinates and probabilities must be evaluated for those constraints. The $P_{\rm loc}$ requirement concerns at-least-three-sensor observability under the disk model, rather than estimator accuracy or end-to-end detection reliability.
}

\section{Conclusion and future work}

{\color{black}
This paper analyzed sensing coverage for structured underwater surveillance deployments under a homogeneous planar disk model. The regime-wise expressions for periodic triangular and square cells and finite one- and two-layer circular deployments describe the fractions of a uniformly monitored region observed by different numbers of sensors. Their sums support radius and spacing selection from detection and at-least-three-sensor observability requirements. A worked example demonstrates this selection under an intended-area requirement and a node budget, with independent checks using finite sensor coordinates. For larger circular deployments, the analysis bounds the effect of adding one layer without asserting convergence to an infinite-layer limit. A finite-coordinate displacement study evaluates sensitivity to bounded node-position uncertainty and the effect of a sufficient additive radius margin.

Future work will investigate analytical extensions to irregular deployments, heterogeneous sensing radii, and layered geometries, and combine the coverage analysis with externally calibrated probabilistic acoustic detection models. Time-dependent sensor drift, measurement fusion, and joint sensing and communication constraints are further directions for deployment design.
}

\bibliographystyle{IEEEtran}
\bibliography{ref}

\end{document}


\begin{center}
{\LARGE \textbf{Supplementary Material}}\\[2mm]
{\large\color{black} Traceable Geometric Analysis and Design of Multi-Sensor Coverage in Fixed Underwater Deployments}\\[1mm]
Heyou Liu, Jiajie Xu, Yingquan Li, and Mohamed-Slim Alouini
\end{center}
\vspace{2mm}
\noindent {\color{black}This file contains the complete geometric derivations supporting the main manuscript. Section~\ref{supp:square} derives the probabilities for all three square-layout regimes. Sections~\ref{supp:single-regime1}--\ref{supp:single-regime4} derive the four single-layer circular regimes. Section~\ref{supp:two-layer} presents the complete eight-regime two-layer circular construction. {\color{black}Section~\ref{supp:circular-order} proves the coverage-order bound for three or more circular layers.} Section~\ref{s3-triangular} presents the complete four-regime derivation for the triangular layout. {\color{black}Section~\ref{supp:early-warning} derives the actual exterior early-warning areas for the three finite layouts. Section~\ref{supp:finite-task} establishes the finite-deployment detection and localization probabilities for the complete triangular and square layouts. Section~\ref{supp:drift} provides the coverage-preservation proof and numerical-evaluation details for bounded node displacement.} References to the main manuscript are identified explicitly. Equations and figures in this file are numbered independently.}
\vspace{2mm}
\tableofcontents
\newpage

\section{\textcolor{black}{Detailed Derivation for the Square Layout}}\label{supp:square}

\subsection{\textcolor{black}{Regimes 1 and 2: Non-Overlapping and Pairwise-Overlapping Disks}}\label{supp:square-regimes12}

{\color{black}This subsection provides the complete geometric derivations for Regimes~1 and~2 of the square layout in the main manuscript.}

\begin{proof}\color{black}
In this layout, we consider a planar square network with spacing $R_i$. The unit cell contains four disks with a perception radius of $R_p$ centered at the corners of a square with an edge length of $R_i$. The cell detection area is $\mathcal A_{\mathrm{det}}^{\rm sq} = R_i^2$.
As shown in main-manuscript Fig.~5, the number of geometric regimes is $r = 1,2,3$.

For $0<R_p\le \frac{R_i}{2}$, as shown in main-manuscript Fig.~5(a), the four disks do not intersect inside the cell. The covered set is the union of four $90^\circ$ sectors of radius $R_p$, hence the probability that exactly one sensor detects the target is
\begin{align}
\mathrm{cp}_1^{\rm Sq,1}(x) = \frac{4\cdot \frac{90^\circ}{360^\circ}\pi R_p^2}{\mathcal A_{\mathrm{det}}^{\rm sq}}
= \frac{\pi R_p^2}{R_i^2}
= \pi x^2 .
\end{align}
The remaining probabilities are
\begin{align}
\begin{cases}
    \mathrm{cp}_0^{\rm Sq,1}(x) = 1-\mathrm{cp}_1^{\rm Sq,1} = 1-\pi\big(\frac{R_p}{R_i}\big)^2 = 1-\pi x^2,\\
\mathrm{cp}_2^{\rm Sq,1}(x)=\mathrm{cp}_3^{\rm Sq,1}(x)=\mathrm{cp}_4^{\rm Sq,1}(x)=0 .
\end{cases}
\end{align}

For the regime $\frac{R_i}{2}<R_p\leq\frac{R_i}{\sqrt{2}},$
as shown in main-manuscript Fig.~5(b), adjacent disks across each edge overlap while no triple or quadruple intersection appears inside the cell.
{\color{black}With the similar method in main-manuscript Eq.~{\color{black}(17)}, let $a=\sqrt{R_p^2-(R_i/2)^2}=R_i\sqrt{x^2-1/4}$ and $\alpha=\arccos(R_i/(2R_p))=\arccos(1/(2x))$, where $a$ is the half-length of the edge chord and $\alpha$ is the half subtended angle at either center.}

The two disk lens for distance \(R_i\) has area $A_{\mathrm{orange}}^{\rm small}=2\alpha R_p^2-R_ia $.
Exactly one half of each lens lies inside the square, hence the area covered by exactly two disks within the cell is
\begin{align}
A_{k=2}^{\rm Sq,2}=4\cdot\frac{A_{\mathrm{orange}}^{\rm small}}{2}
=4\alpha R_p^2-2R_i\,a .
\end{align}
The union area covered by exactly one disk equals the sum of four \(90^\circ\) sectors minus the pairwise overlaps,
\begin{align}
A_{k=1}^{\rm Sq,2}=4\cdot\frac{\pi}{4}R_p^2-2A_{k=2}^{\rm Sq,2}
=(\pi-8\alpha)R_p^2+4R_i\,a.
\end{align}

{\color{black}
Therefore, the coverage probability in this case are
\begin{align}
\begin{cases}
    \mathrm{cp}_2^{\rm Sq,2}(x)&=4\alpha x^2-2\sqrt{x^2-\frac14},\\
\mathrm{cp}_1^{\rm Sq,2}(x)&=(\pi-8\alpha)x^2+4\sqrt{x^2-\frac14},\\
\mathrm{cp}_0^{\rm Sq,2}(x)&=1-(\pi-4\alpha)x^2-2\sqrt{x^2-\frac14},\\
\mathrm{cp}_3^{\rm Sq,2}(x)&=\mathrm{cp}_4^{\rm Sq,2}(x)=0 .
\end{cases}
\end{align}
}
\end{proof}

\subsection{\textcolor{black}{Regime 3: Strong-Overlap Geometry and Coverage Probabilities}}\label{supp:square-regime3}

{\color{black}This section derives the square-cell strong-overlap probabilities in Eqs.~(25) and~(26) of the main manuscript.}

\begin{proof}
     Let $D_i$ denote the four clipped disks inside the square cell, and
recall that $A_s$, $A_2$, $A_3$ and $A_4$ are the aggregate areas of
single–, pairwise–, triple– and quadruple–overlap, respectively.
since there are four adjacent pairs and two diagonal pairs, and thus the sum of all six pairwise overlaps
\begin{align}
  A_2 \triangleq \sum_{1\le i<j\le4} |D_i\cap D_j|
  = 4(\alpha+\beta)R_p^2
        - 2R_i\bigl(a+\sqrt{2}\,b\bigr),
\end{align}
For the {\color{reviewtext}green} region inside the detection area, we integrate the four–fold overlap by vertical strips parallel to the $y$–axis.
Restrict attention to the first quadrant and denote by $x_0\in[0,a-\frac{R_i}{2}]$
the horizontal coordinate of such a strip measured from the symmetry axis $x=0$,
so that the strip is the line $\{(x_0,y)\}$ inside $S$.
At abscissa $x_0\ge 0$, the common vertical section of all four disks is
the intersection of the two intervals generated by the {\color{black}left pair of disks
with centers $(-\frac{R_i}{2},\pm\frac{R_i}{2})$}.
For that pair, the intersection with the vertical line $x=x_0$ is
{\color{black}$I(x_0)=\pm\left( \sqrt{R_p^2-\left(x_0+\frac{R_i}{2}\right)^2}-\frac{R_i}{2}\right)$,}
By symmetry, the {\color{reviewtext}green} region is given by
\begin{equation}
A_4
=4\int_{0}^{\,a-\frac{R_i}{2}}
\Big(\sqrt{R_p^2-(x_0+\frac{R_i}{2})^2}-\frac{R_i}{2}\Big)\,dx_0 .
\label{eq:sq-int-ri2}
\end{equation}
Let \(u=x_0+R_i/2\), and the domain $u\in [R_i/2,a]$, we have
\begin{equation}\label{eq:A4-final}
\begin{aligned}
&A_4=4\Bigg[\int_{\frac{R_i}{2}}^{a} \sqrt{R_p^2-u^2}\,\mathrm{d}u
-\frac{R_i}{2}\Big(a-\frac{R_i}{2}\Big)\Bigg]
\\
&=2R_p^2 \left(\frac{\pi}{2}-2\arcsin\frac{R_i}{2R_p}\right)
-2R_i \left(a-\frac{R_i}{2}\right).
\end{aligned}
\end{equation}
Dividing by detection area \(R_i^2\) and substituting \(x=R_p/R_i\) and
\(a=R_i\sqrt{x^2-\frac14}\) yields {\color{black}main-manuscript Eq.~{\color{black}(25)}}.

As for the triple-overlap area $A_3$, we apply the inclusion–exclusion principle to the union of the four clipped
disks inside the square gives
{\color{black}$\Bigl|\bigcup_{i=1}^4 D_i\Bigr| \;=\; A_s - A_2 + A_3 - A_4$.}
In this regime the union equals the whole cell, so
$|\cup_i D_i| = {\color{reviewtext}R_i^2}$, which allows us to solve for the
aggregate triple–intersection area as
{\color{black}$A_3 \;=\; R_i^2 - A_s + A_2 + A_4$.}

Next, we convert the aggregate intersection areas $A_s, A_2, A_3, A_4$
into the areas covered by exactly $k$ disks.  Let $A_{k=i}^{\rm Sq,3}$ denote the area
in the cell where exactly $k$ disks overlap, for $i=1,2,3,4$.  For four
overlapping sets, the standard combinatorial relations are
\begin{align}
\begin{cases}
      A_s = 1A_{k=1}^{\rm Sq,3} + 2A_{k=2}^{\rm Sq,3} + 3A_{k=3}^{\rm Sq,3} + 4A_{k=4}^{\rm Sq,3}, \\
  A_2 = 0A_{k=1}^{\rm Sq,3} + 1A_{k=2}^{\rm Sq,3} + 3A_{k=3}^{\rm Sq,3} + 6A_{k=4}^{\rm Sq,3}, \\
  A_3 = 0A_{k=1}^{\rm Sq,3} + 0A_{k=2}^{\rm Sq,3} + 1A_{k=3}^{\rm Sq,3} + 4A_{k=4}^{\rm Sq,3}, \\
  A_4 = A_{k=4}^{\rm Sq,3}.
\end{cases}
\end{align}
Moreover, since the cell is fully covered,
{\color{black}$R_i^2 = A_{k=1}^{\rm Sq,3} + A_{k=2}^{\rm Sq,3} + A_{k=3}^{\rm Sq,3} + A_{k=4}^{\rm Sq,3}$.}
Eliminating $A_{k=1}^{\rm Sq,3}$, $A_{k=2}^{\rm Sq,3}$ and $A_3$ from the above system while keeping
$A_4$ fixed yields a particularly simple expression for the area covered by
exactly three disks,
{\color{black}$A_{k=3}^{\rm Sq,3} \;=\; R_i^2 - A_s + A_2 - 3A_4$.}
Hence the normalized three–fold coverage probability in the last square
regime is
\begin{equation}
  \mathrm{cp}_3^{\mathrm{Sq,3}}(x)
  \;=\; \frac{A_{k=3}^{\rm Sq,3}}{R_i^2}
  \;=\; 1 - \frac{A_s}{R_i^2}
          + \frac{A_2}{R_i^2}
          - 3\,\mathrm{cp}_4^{\mathrm{Sq,3}}(x) .
  \label{eq:cp3-Sq,3-struct}
\end{equation}
Substituting the explicit expressions for $A_s$ and $A_2$, and using the
normalization $x = R_p/R_i$, we obtain the closed form coverage probabilities in {\color{black}main-manuscript Eq.~{\color{black}(26)}}.
\end{proof}

\section{\textcolor{black}{Detailed Derivation for Circular Multi-Layer Layouts}}\label{supp:circular}
\subsection{\textcolor{black}{Single-Layer Circular Deployment}}\label{supp:single}
\subsubsection{\textcolor{black}{Regime 1: Boundary Lenses and Coverage Probabilities}}\label{supp:single-regime1}

{\color{black}This section provides the complete geometric derivation for Regime~1 of the single-layer circular layout in the main manuscript.}

\begin{proof}\color{black}
In this scenario, we consider a circular detection cell of radius $R_i$ centered at the middle sensor shown in main-manuscript Fig.~6.
The perception radius is $R_p$ and the four neighbors are at distance $R_i$ along the
cardinal directions. In the non–overlap regime $0<R_p\le R_i/2$, inside the cell there is no
pairwise overlap among the four neighbor disks, and the covered set equals the union of
the full center disk and four identical intersection lenses between the detection circle
and a neighbor disk.

For the first regiem, let $x\triangleq R_p/R_i\in(0,1/2]$, and consider one layer neighbor disk. Denote the $\psi$ and $\varphi$ as the half subtended angle of the common chord seen from the neighbor center and the detection center, as shown in main-manuscript Fig.~6(a). According to the law of cosines, we can have
\begin{align}
\begin{cases}
    \cos\psi = \frac{R_i^2+R_p^2-R_i^2}{2R_iR_p}=\frac{x}{2}, \\
\cos\varphi   = \frac{R_i^2+R_i^2-R_p^2}{2R_iR_i}=1-\frac{x^2}{2}.
\end{cases}
\end{align}

\begin{lemma}[Circular-segment area]
For a circle of radius $r$ and central angle $\theta\in(0,\pi)$, the segment area is obtained by subtracting the area of the corresponding isosceles triangle from the area of the sector containing the central angle
\begin{align}
S(r,\theta)=\frac{r^2}{2}\,(\theta-\sin\theta).
\label{s211-eq:circular_segment_area}
\end{align}
\label{s211-Circular-segment area}
\end{lemma}

Therefore, the blue area is the sum of two circular segments from
the small and large circles, i.e.,
\begin{equation}\label{s211-eq:lens-basic}
\begin{aligned}
A_{\text{blue}}^{\rm Cir,1} &= S(R_p,2\psi) + S(R_i,2\varphi)\\
&= R_p^2(\psi-\frac12\sin 2\psi)
 + R_i^2(\varphi   -\frac12\sin 2\varphi). 
\end{aligned}
\end{equation}

Using $\sin 2(\cdot)=2\sin(\cdot)\cos(\cdot)$ together with
$\cos\psi=x/2$ and $\cos\varphi=1-x^2/2$, one has
\begin{align}
\sin 2\psi &= \frac{x}{2}\sqrt{4-x^2}, \label{s211-eq:sin2psi}\\
\sin 2\varphi &= x(1-\frac{x^2}{2})\sqrt{4-x^2}. \label{s211-eq:sin2}
\end{align}

Substituting \eqref{s211-eq:sin2psi} and \eqref{s211-eq:sin2} into \eqref{s211-eq:lens-basic} and simplifying yields a closed form
\begin{align}
A_{\text{blue}}^{\rm Cir,1}
= R_i^2\big[
x^2\arccos \frac{x}{2}
+\arccos(1-\frac{x^2}{2})
-\frac{x}{2}\sqrt{4-x^2}
\big]. \label{s211-eq:Cir,1 blue}
\end{align}

{\color{black}
The area inside the detection cell covered by exactly one disk equals the full center disk plus the four lenses, namely $A_{k=1}^{\rm Cir,1}=\pi R_p^2+4A_{\text{blue}}^{\rm Cir,1}$. Normalizing by the cell area $A_{\text{det}}=\pi R_i^2$ gives the coverage fractions
\begin{equation}
\left\{\begin{aligned}
&\mathrm{cp}_1^{\rm Cir,1}(x)=x^2+\frac{4A_{\rm blue}^{\rm Cir,1}}{\pi R_i^2},\\
&\mathrm{cp}_0^{\rm Cir,1}(x)=1-\mathrm{cp}_1^{\rm Cir,1}(x),\\
&\mathrm{cp}_k^{\rm Cir,1}(x)=0,\quad k\ge2.
\end{aligned}\right.
\end{equation}
}
\end{proof}

\subsubsection{\textcolor{black}{Regime 2: Pairwise Overlap and Coverage Probabilities}}\label{supp:single-regime2}

{\color{black}This section provides the complete geometric derivation for Regime~2 of the single-layer circular layout in the main manuscript.}

\begin{proof}\color{black}
For the regime \(\frac12 < x \le \frac{1}{\sqrt2}\),
the area of the intersection between one neighbor disk and
the detection circle is given in \eqref{s211-eq:Cir,1 blue}.
{\color{black}The center--neighbor orange overlap consists of two equal circular segments, giving}
\begin{equation}\label{s212-eq:circular orange lens}
\begin{aligned}
&A_{\rm orange}^{\rm Cir,2}(x) = {\color{black}2S\!\left(R_p,2\arccos\frac{R_i}{2R_p}\right)}\\
&=R_i^2\Big[
2x^2\arccos(\frac{1}{2x})
-\frac{1}{2}\sqrt{\,4x^2-1\,}\Big].      
\end{aligned}
\end{equation}

{\color{black}
The four center--neighbor overlaps are disjoint, with no triple overlap.
They give $A_{k=2}^{\rm Cir,2}=4A_{\rm orange}^{\rm Cir,2}$.
Subtracting twice this area from the sum of the five clipped sensing areas
gives $A_{k=1}^{\rm Cir,2}=\pi R_p^2+4A_{\rm blue}^{\rm Cir,1}
-8A_{\rm orange}^{\rm Cir,2}$.
The corresponding probabilities are
\begin{equation}\label{s212-eq:Aeq2}
\left\{\begin{aligned}
&\mathrm{cp}_2^{\rm Cir,2}(x)=\frac{4A_{\rm orange}^{\rm Cir,2}}{\pi R_i^2},\\
&\mathrm{cp}_1^{\rm Cir,2}(x)=x^2+\frac{4A_{\rm blue}^{\rm Cir,1}
-8A_{\rm orange}^{\rm Cir,2}}{\pi R_i^2},\\
&\mathrm{cp}_0^{\rm Cir,2}(x)=1-\mathrm{cp}_1^{\rm Cir,2}(x)-\mathrm{cp}_2^{\rm Cir,2}(x),\\
&\mathrm{cp}_k^{\rm Cir,2}(x)=0,\quad k\ge3.
\end{aligned}\right.
\end{equation}
}
\end{proof}

\Needspace{26\baselineskip}
\subsubsection{\textcolor{black}{Regime 3: Triple-Overlap Geometry and Coverage Probabilities}}\label{supp:single-regime3}

{\color{black}This section derives the single-layer Regime~3 probabilities in Eqs.~(31) and~(32) of the main manuscript.}

\begin{figure}[H]
\colorlet{reviewtext}{black}\color{reviewtext}
\captionsetup{labelfont={bf,color=black}}

    \centering    \includegraphics[width=0.42\linewidth]{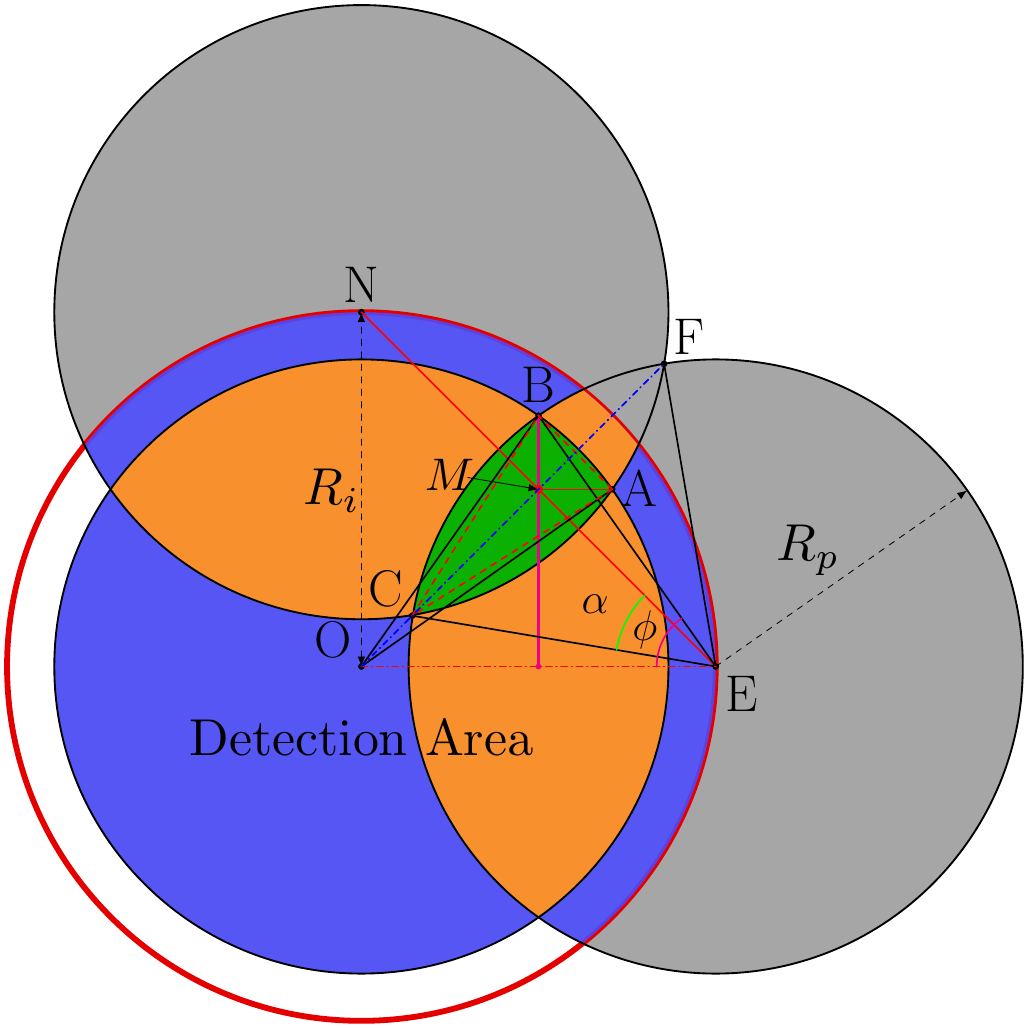}
\caption{{\color{reviewtext}Magnified view of the local triple-overlap region in the one-layer circular layout. The green region is covered by three disks and is used to compute the exactly three-sensor coverage area in the corresponding circular regime.}}
    \label{fig:green part}
\end{figure}
\begin{proof}
{\color{black}For the regime $\frac{1}{\sqrt{2}}\le x<\sqrt{2-\sqrt{2}}$, let $D_O$ be the sensing disk centered at $O=(0,0)$, and let the neighboring sensing disks $D_N$ and $D_E$ be centered at $\mathrm{N} = (0,R_i)$ and $\mathrm{E}=(R_i,0)$, all three sensing disks having radius $R_p$.
Denote points $\rm A$ and $\rm B$ as the inner intersections $\rm A\in \partial D_O\cap\partial D_N$ and
$\rm B\in \partial D_O\cap\partial D_E$ as shown in Fig.~6(c) of the main manuscript.}

    The green petal is the first–quadrant component given by
{\color{black}$\rm D_O\cap D_N\cap D_E$.}

A magnified view of the green area in {\color{black}Figs.~6(c) and~6(d) of the main manuscript} is shown in Fig. \ref{fig:green part}.
By the law of cosines for the pairs $\rm (O,E)$ and $\rm (N,E)$ one has the half-chord angle
{\color{black}$\cos\phi = \frac{R_i}{2R_p}=\frac{1}{2x}$, and $\cos\alpha=\frac{\sqrt2\,R_i}{2R_p}=\frac{1}{\sqrt2\,x}$.}
At $\rm O$, the rays $\rm OA$ and $\rm OB$ have polar angles $\frac{\pi}{2}-\phi$ and $\phi$, so the
central angle subtending the green arc on $\rm \partial D_O$ is
{\color{black}$\theta_{\rm O} = \angle \rm AOB = \phi - \left(\frac{\pi}{2}-\phi\right)= 2\phi-\frac{\pi}{2} >0\ \text{since }\phi>\frac{\pi}{4}$.}
At $\rm N$ and $\rm E$, the corresponding central angle are
{\color{black}$\theta_{\rm N}=\angle \rm NCA=\theta_{\rm E}=\angle \rm CEB =\phi+\alpha-\frac{\pi}{4}$.}
Thus, the green area in this case can be divided into the sum of the areas of a triangle and three circular arc segments with
{\color{black}$A_{\rm green}^{\rm Cir,3} = A_{\rm arcs}^{\rm Cir,3} + A_{\rm \triangle}^{\rm Cir,3}$,}
where the three arc–bounded pieces of the green petal contribute
\begin{equation}
\begin{aligned}
&A_{\rm arcs}^{\rm Cir,3}
= S(R_p,\theta_{\rm O}) + S(R_p,\theta_{\rm N})+S(R_p,\theta_{\rm E})
\\
&= \frac{R_p^2}{2}\Big[\theta_{\rm O}-\sin\theta_{\rm O}
+2\big(\theta_{\rm E}-\sin\theta_{\rm E}\big)\Big].
\end{aligned}
\end{equation}

To compute the area of the small triangle $ABC$ inside the green petal, construct
$\rm BH\perp OE$ with $\rm H\in OE$ and set $\rm M:=BH\cap NE$.
By the chord–bisector property on the detection circle, $\rm M$ is the midpoint of the chord $\rm NE$, hence
{\color{black}$\mathrm{ME=\frac{NE}{2}}=\frac{\sqrt{2}\,R_i}{2}=\frac{R_i}{\sqrt{2}}$.}
Point $\rm A$ is the reflection of $\rm B$ across the line $\rm NE$, so $\triangle \rm  MAB$ is a right isosceles triangle with the right angle at $M$. Consequently, we have $\mathrm {AB=\sqrt{2}\,MB}$ and $d_{\rm M}=\frac{\rm MB}{\sqrt{2}}$,
where $d_{\rm M}$ denotes the altitude from $\rm M$ to $\rm AB$.

Next, in the right triangle $\triangle \rm CEM$ one has $\mathrm{CE}=R_p$ and $\mathrm{ME}=R_i/\sqrt{2}$, which gives
{\color{black}$\mathrm{MC}=\sqrt{\mathrm{CE}^2-\mathrm{ME}^2}=\sqrt{R_p^2-R_i^2/2}$.}
Since $\cos\phi=R_i/(2R_p)$, it follows that
{\color{black}$\mathrm{EH}=R_p\cos\phi=\frac{R_i}{2}$,}
thus $\rm H$ is the midpoint of $\rm OE$. Using the right triangle $\triangle \rm BEH$ and $\mathrm {MH=\frac12\,ON}=R_i/2$,
\begin{align}
&\mathrm{BH^2=BE^2-EH^2}=R_p^2-\Big(\frac{R_i}{2}\Big)^2,\\*
&\mathrm{MB=BH-MH}=\sqrt{R_p^2-\Big(\frac{R_i}{2}\Big)^2}-\frac{R_i}{2}
=R_i \left(\sqrt{x^2-\frac14}-\frac12\right).
\end{align}
Hence, the height of $\triangle \rm ABC$ with base $AB$ is the sum of $\rm MC$ and $d_{\rm M}$, hence
{\color{black}$h_{\triangle \rm ABC}=\mathrm{MC}+d_{\rm M}=\sqrt{R_p^2-\frac{R_i^2}{2}}+\frac{\rm MB}{\sqrt{2}}$.}
Therefore the area of $\triangle ABC$ is
\begin{equation}
\begin{aligned}
&A_{\rm \triangle}^{\rm Cir,3}
=\frac12\,\mathrm{AB}\times h_{\triangle \rm ABC}
\\
&=\frac12\Big(\sqrt{2}\,\mathrm{MB}\Big) \left(\sqrt{R_p^2-\frac{R_i^2}{2}}+\frac{\rm MB}{\sqrt{2}}\right)\\
&=\frac{R_i^2}{2}\Big(\sqrt{x^2-\frac14}-\frac12\Big)
 \times\left(\sqrt{x^2-\frac14}-\frac12+\sqrt2\,\sqrt{x^2-\frac12}\right),
\end{aligned}
\end{equation}
and therefore the green petal area is
\begin{equation}\label{grean area Cir}
\begin{aligned}
&A_{\rm green}^{\rm Cir,3}(x) = A_{\rm arcs}^{\rm Cir,3} + A_{\rm \triangle}^{\rm Cir,3} \\
&= \frac{R_p^2}{2}\Big[\theta_{\rm O}-\sin\theta_{\rm O}
+2\big(\theta_{\rm E}-\sin\theta_{\rm E}\big)\Big]\\
&\quad+\frac{R_i^2}{2}\Big(\sqrt{x^2-\frac14}-\frac12\Big)
\left(\sqrt{x^2-\frac14}-\frac12+\sqrt{2x^2-1}\right),
\\
&=R_i^2 \bigg[
  2x^2\arccos \Big(\frac{1}{2x}\Big)
 + x^2\arccos \Big(\frac{1}{\sqrt2\,x}\Big)
 \\
 &- \frac{\pi}{2}x^2
 + \frac{1}{2}
 - \frac{1}{2} \left(\sqrt{4x^2-1}+\sqrt{2x^2-1}\right)
\bigg],
\end{aligned}
\end{equation}

where
{\color{black}$\theta_{\rm O} = 2\arccos \Big(\frac{1}{2x}\Big)-\frac{\pi}{2}$, and $\theta_{\rm N}=\theta_{\rm E}=\arccos \Big(\frac{1}{\sqrt2\,x}\Big)+\arccos \Big(\frac{1}{2x}\Big)-\frac{\pi}{4}$.}
The total green area inside the cell is the area detected by 3 sensors gives {\color{black}main-manuscript Eq.~{\color{black}(31)}} with
{\color{black}${\color{black}\mathrm{cp}_3^{\rm Cir,3}}(x)=4A_{\rm green}^{\rm Cir,3}(x)/(\pi R_i^2)$.}

We now compute the orange area, i.e., the part detected by exactly two disks.
The area of the orange portion can be divided into two parts. The larger orange portion is the area where the central circle intersects with the adjacent circle, where the center–neighbor orange overlap can be obtained by subtracting the corresponding isosceles triangle from the arc corresponding to {\color{reviewtext}$2\phi$} with
\begin{equation}\label{eq:integrated_recalled_orange}
\begin{aligned}
&A_{\rm orange}^{\rm Cir,2}(x) = {\color{reviewtext}2S(R_p,2\phi)= 2(R_p^2\phi-\frac{1}{2}R_p^2\sin2\phi)}\\
&=R_i^2\Big[
2x^2\arccos(\frac{1}{2x})
-\frac{1}{2}\sqrt{\,4x^2-1\,}\Big].      
\end{aligned}
\end{equation}
The smaller portion is the area of the lens at the intersection of two adjacent circles minus the area of the green portion with
\begin{equation}
\begin{aligned}
    &A_{\rm orange1}^{\rm Cir,3}= 2S(R_p,2\alpha) - A_{\rm green}^{\rm Cir,3}\\
    &=2R_p^2\left(\alpha-\frac12\sin2\alpha\right) -  A_{\rm green}^{\rm Cir,3},
\end{aligned}
\end{equation}
and thus the total orange section area is
\begin{equation}\label{Cir,3 orange area}
\begin{aligned}
    &A_{\rm orange}^{\rm Cir,3} (x)= 4 \left(A_{\rm orange}^{\rm Cir,2}(x) - 2A_{\rm green }^{\rm Cir,3} + A_{\rm orange 1}^{\rm Cir,3}\right)\\
    &= 4 \Big(A_{\rm orange}^{\rm Cir,2}(x) - 2A_{\rm green }^{\rm Cir,3}(x) + 2S(R_p,2\alpha)-A_{\rm green }^{\rm Cir,3}(x)\Big)\\
&= 4A_{\rm orange}^{\rm Cir,2}(x) + 8S(R_p,2\alpha) - 12A_{\rm green }^{\rm Cir,3}(x)\\
&= 4R_i^2 \left[\,2x^2\arccos \Big(\frac{1}{2x}\Big)-\frac{1}{2}\sqrt{4x^2-1}\,\right]
   + 8x^2R_i^2\,\alpha
   - 4R_i^2\sqrt{2x^2-1}
   - 12A_{\rm green }^{\rm Cir,3}(x)\\
&= R_i^2\bigg[-16x^2 \arccos \Big(\frac{1}{2x}\Big)
   - 4x^2 \arccos \Big(\frac{1}{\sqrt{2}\,x}\Big)
   + 6\pi x^2 \\
   &- 6
   + 4\sqrt{4x^2-1}
   + 2\sqrt{2x^2-1}\bigg],
\end{aligned}
\end{equation}
The corresponding coverage probability of the target detected by 2 sensors gives {\color{black}main-manuscript Eq.~{\color{black}(32)}} with
{\color{black}$\mathrm{cp}_2^{\rm Cir,3}(x) = A_{\rm orange}^{\rm Cir,3}(x)/(\pi R_i^2)$.}
As for the blue area, we can use the blue area in {\color{black}main-manuscript Eq.~{\color{black}(27)}}, which is given by
\begin{align}
A_{\text{blue}}^{\rm Cir,1}
= R_i^2\big[
x^2\arccos \frac{x}{2}
+\arccos(1-\frac{x^2}{2})
-\frac{x}{2}\sqrt{4-x^2}
\big]. \label{eq:integrated_recalled_blue}
\end{align}
to subtract the orange and green area, to obtain {\color{black}main-manuscript Eq.~{\color{black}(32)}}
\begin{align}
    &\mathrm{cp}_1^{\rm Cir,3}(x) = \frac{\pi R_p^2 + 4A_{\rm blue}^{\rm Cir,1} - 2A_{\rm orange}^{\rm Cir,3}-12A_{\rm green}^{\rm Cir,3}}{\pi R_i^2} .
\end{align}
\end{proof}

\subsubsection{\textcolor{black}{Regime 4: Boundary Clipping and Coverage Probabilities}}\label{supp:single-regime4}

{\color{black}This section derives the excluded area in main-manuscript Eq.~{\color{black}(34)} and the single-layer Regime~4 probabilities in main-manuscript Eq.~{\color{black}(35)}.}

\begin{figure}[!htbp]
\colorlet{reviewtext}{black}\color{reviewtext}
\captionsetup{labelfont={bf,color=black}}

    \centering
    \includegraphics[width=0.42\linewidth]{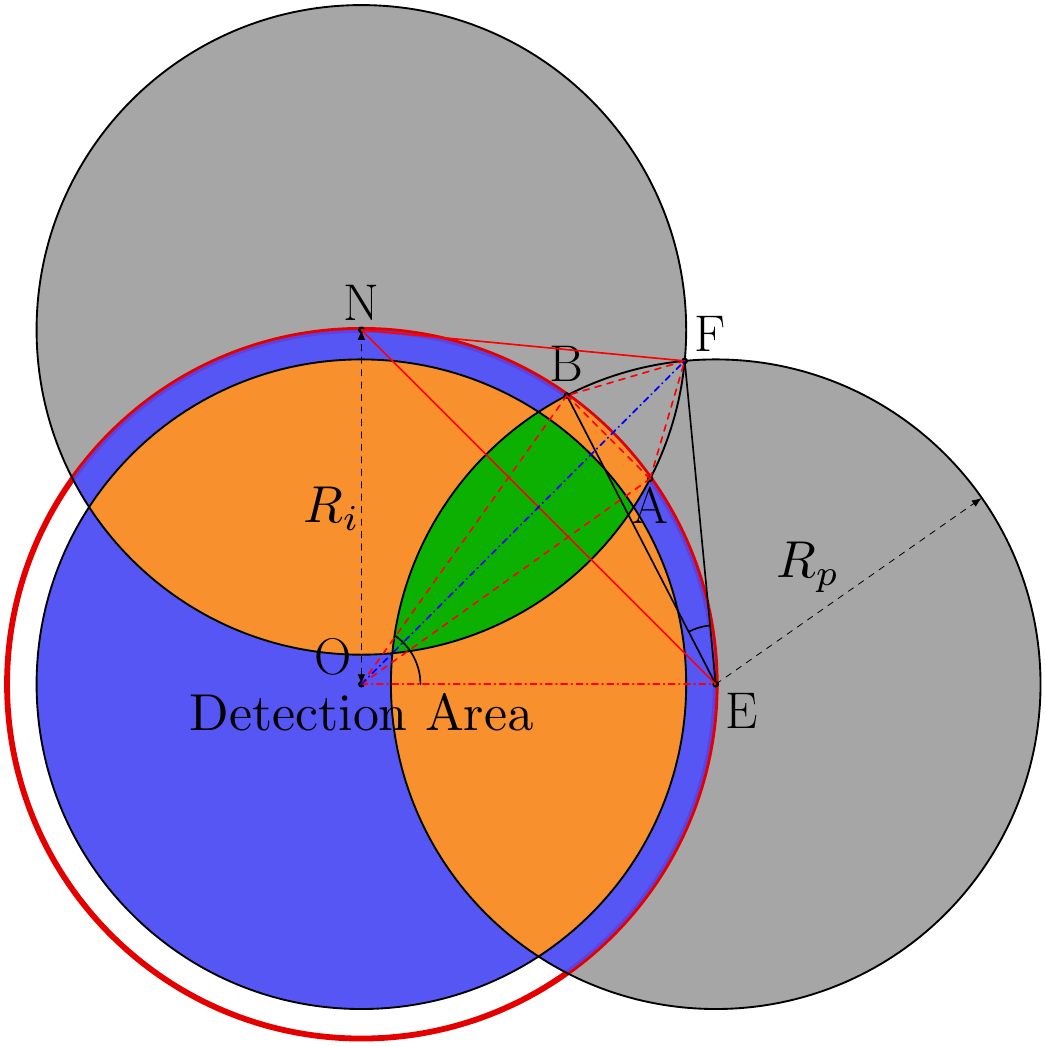}
    \caption{{\color{black}
Magnified view of the auxiliary pairwise-overlap region in the one-layer circular layout. The gray lens is formed by two adjacent perception disks and is used to compute the exactly two-sensor area after excluding the local triple-overlap contribution.
}}
    \label{fig:Cir,4 large}
\end{figure}
\begin{proof}\color{black}

For the regime $\sqrt{2-\sqrt{2}}<x\leq1$, the only difference is that a portion of the lens area where adjacent circles intersect extends beyond the detection area, i.e., the gray area $\rm Arcs(ABF)$ within it, as shown in Fig. \ref{fig:Cir,4 large}. To solve this area, we denote by $\rm A$ and $\rm B$ the intersections of the
detection-circle boundary with the boundaries of $D_{\rm N}$ and
$D_{\rm E}$, respectively, and use a similar method as before, breaking down the gray area into the sum of the areas of a triangle and two symmetrical circular arcs, and then subtracting the sum of the areas of the other circular arc, which is given by
\begin{equation}
\begin{aligned}
    &A_{\rm gray}^{\rm Cir,4} = A_{\triangle \rm ABF} + 2S(R_p, \theta_{\rm BEF})-S(R_i, \theta_{\rm AOB})\\
    & = A_{\triangle \rm ABF} + R_p^2\big(\theta_{\rm BEF} -\sin\theta_{\rm BEF} \big) - \frac{R_i^2}{2}\big(\theta_{\rm AOB}-\sin\theta_{\rm AOB}\big)
    ,
\end{aligned}
\end{equation}

where the angle $\theta_{\rm BEF}$ and $\theta_{\rm AOB}$ are given by
\begin{equation}
\left\{\begin{aligned}
&\theta_{\rm BEF} = \theta_{\rm NEF} - \theta_{\rm NEB} =  \theta_{\rm NEF}-(\theta_{\rm BEO} - \frac{\pi}{4})\\
&\quad = \arccos\Big(\frac{(\sqrt{2}R_i)^2+R_p^2-R_p^2}{2\sqrt{2}R_iR_p}\Big) - \Big(\arccos(\frac{R_p}{2R_i})-\frac{\pi}{4}\Big)\\
&\quad = \arccos\big(\frac{R_i}{\sqrt{2}R_p}\big)- \arccos\big(\frac{R_p}{2R_i}\big)+\frac{\pi}{4} ,\\
&\quad = \arccos\big(\frac{1}{\sqrt{2}x}\big)- \arccos(\frac{x}{2})+\frac{\pi}{4},\\
&\theta_{\rm AOB} = 2(\theta_{\rm BOE} - \frac{\pi}{4}) = 2\arccos\big(1-\frac{R_p^2}{2R_i^2}\big) -\frac{\pi}{2}\\
&\quad =2\arccos\big(1-\frac{x^2}{2}\big) -\frac{\pi}{2}.
\end{aligned}\right.
\end{equation}
And thus the area of the $\triangle \rm ABF$ is given in \eqref{top 1},
where $\mathrm{AB} = 2R_i\sin\frac{\theta_{\rm AOB}}{2}$, and $\mathrm{BF} = 2R_p\sin\frac{\theta_{\rm BEF}}{2}$.

\begin{equation}\label{top 1}
\begin{aligned}
A_{\triangle \rm ABF}
&=\frac12\,\mathrm{AB}\sqrt{\mathrm{BF}^2-\frac14\mathrm{AB}^2}\\
&=\frac{R_i^2}{8}\left(x\sqrt{4-x^2}+x^2-2\right) \times\left(x^2-x\sqrt{4-x^2}+2\sqrt{2x^2-1}\right).
\end{aligned}
\end{equation}
{\color{black}
Substitution gives main-manuscript Eq.~{\color{black}(34)}, with $\eta=\theta_{\rm BEF}$ and $\zeta=\theta_{\rm AOB}$. The four excluded pieces have exactly two observing sensors, so subtracting their total area gives the probabilities in main-manuscript Eq.~{\color{black}(35)}.
}

\end{proof}

\Needspace{26\baselineskip}
\subsection{\textcolor{black}{Two-Layer Circular Deployment}}\label{supp:two-layer}

{\color{black}This section derives the eight-regime areas in main-manuscript Table~III and the two-layer probabilities in main-manuscript Eq.~{\color{black}(38)}.}

\begin{figure}[H]
    \colorlet{reviewtext}{black}\color{reviewtext}\captionsetup{labelfont={bf,color=black}}
\centering
    \subfigure[Regime 1]{\includegraphics[width=0.24\linewidth]{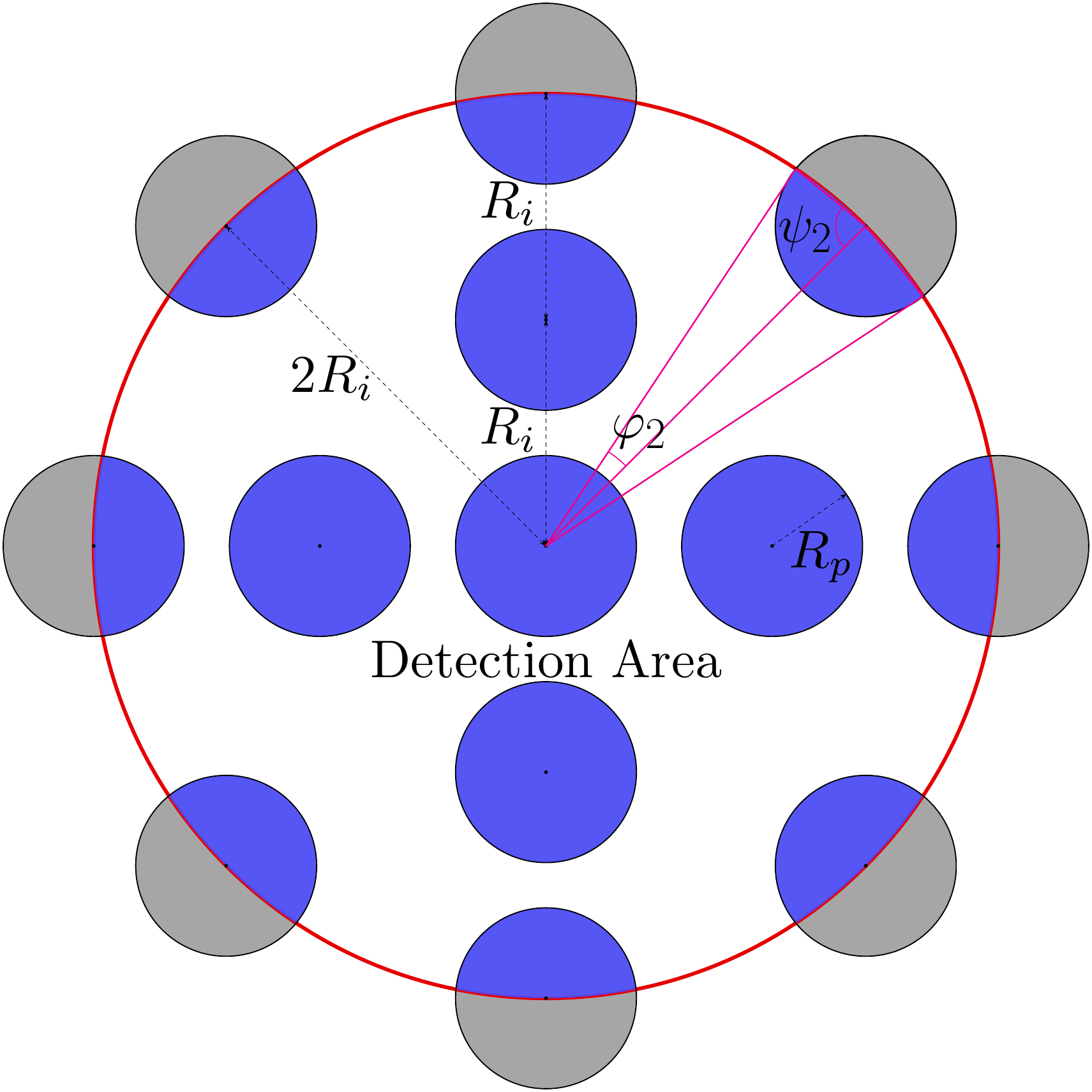}\label{CCir,111}}
    \subfigure[Regime 2]{\includegraphics[width=0.24\linewidth]{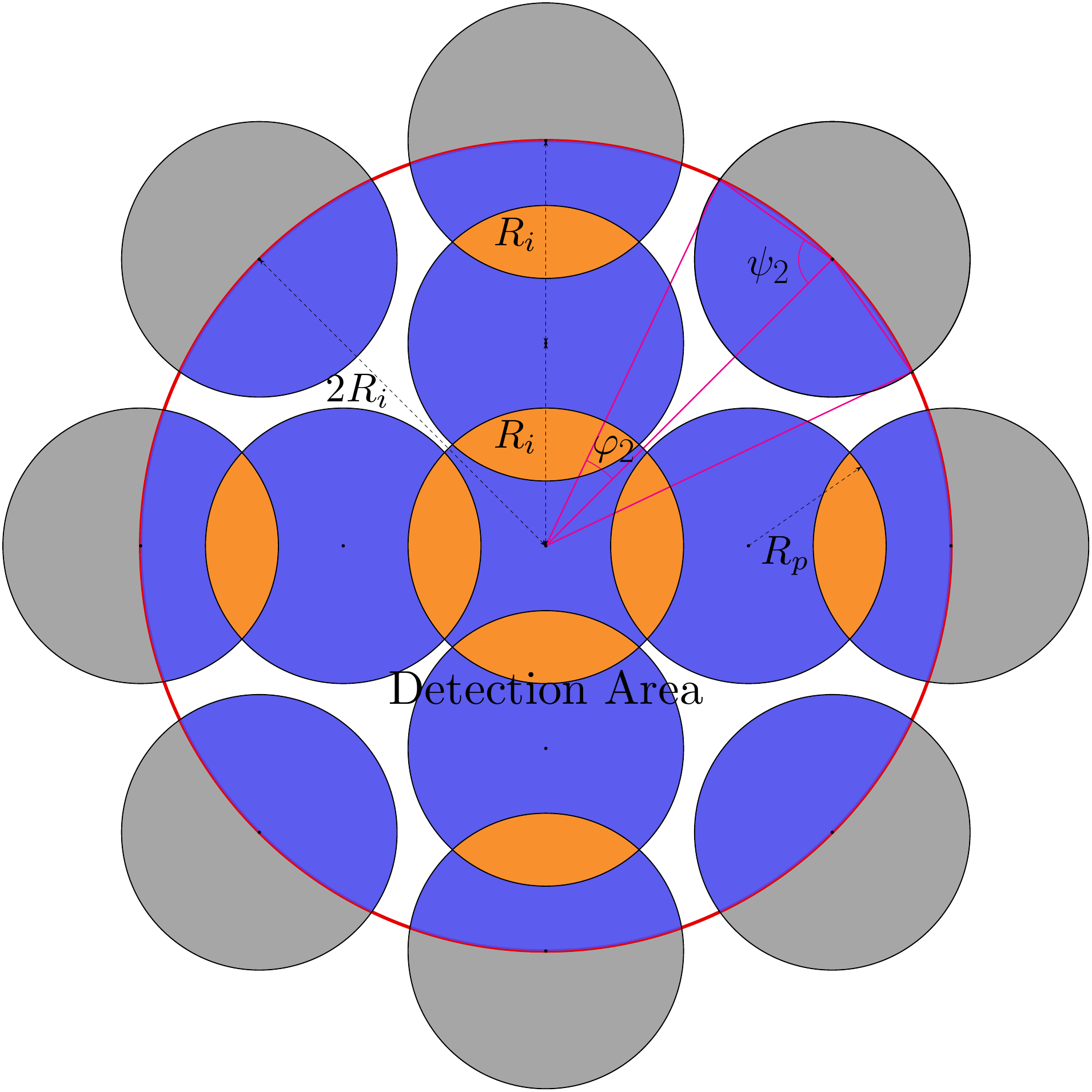}\label{CCir,222}}
    \subfigure[Regime 3]{\includegraphics[width=0.24\linewidth]{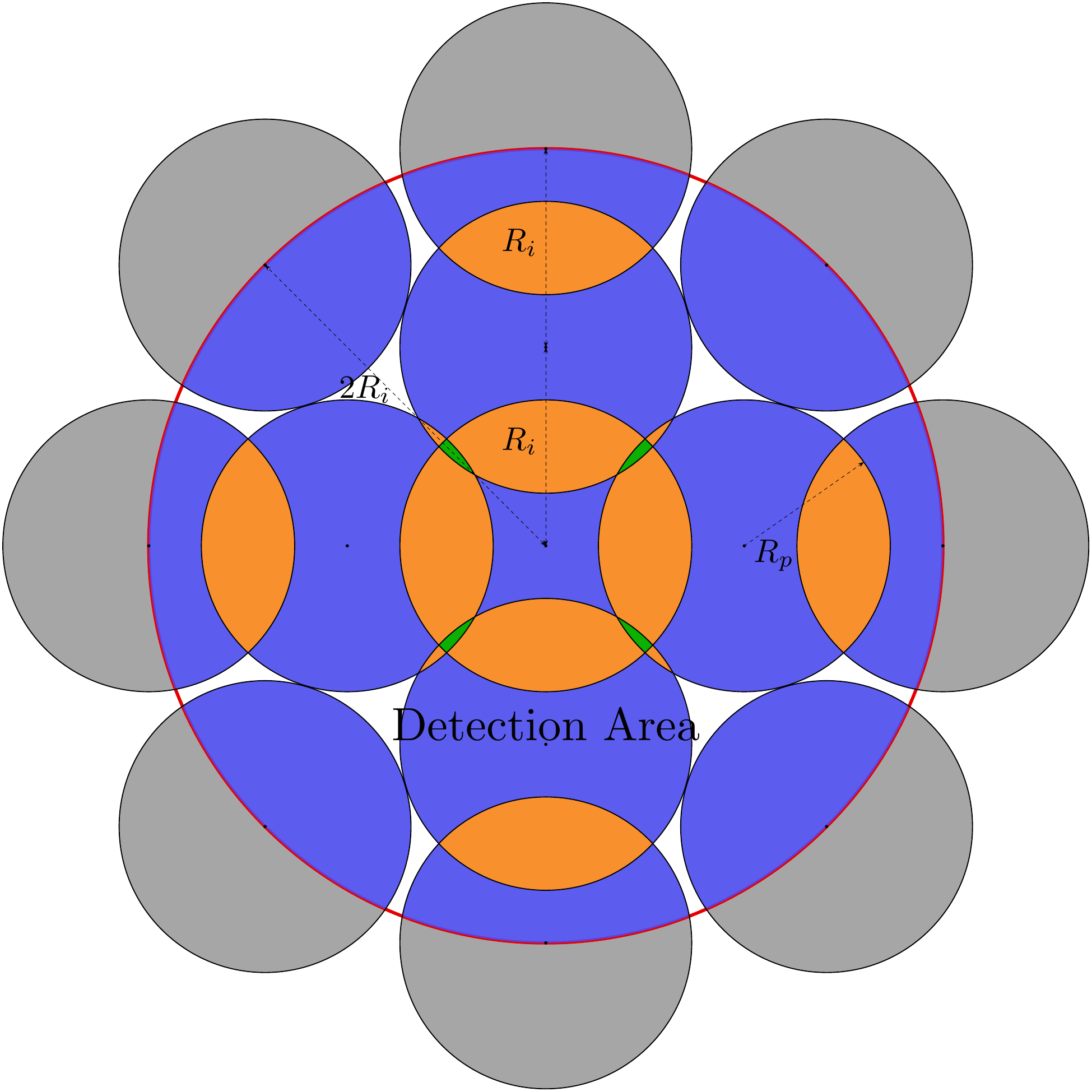}\label{CCir,333}}
    \subfigure[Regime 4]{\includegraphics[width=0.24\linewidth]{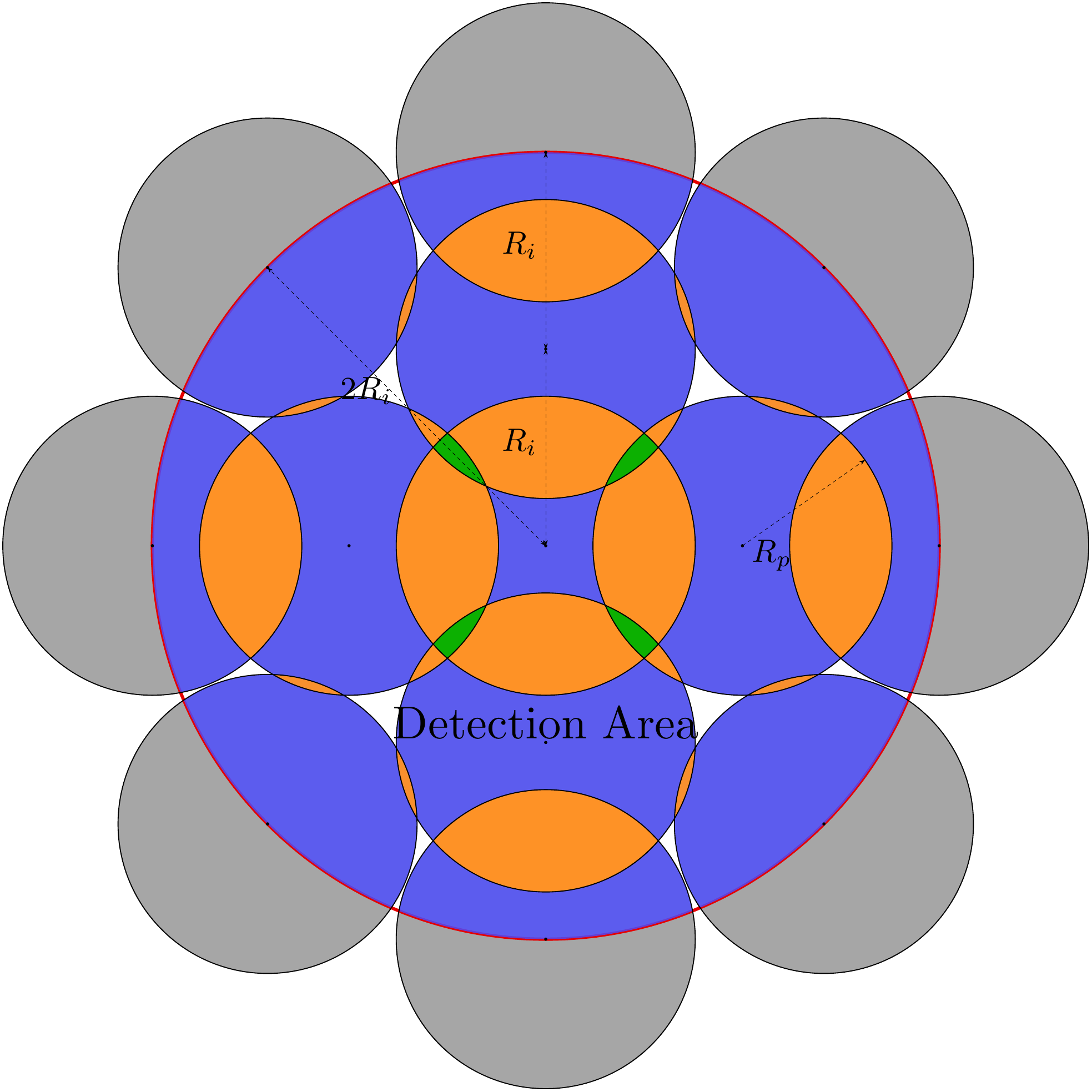}\label{CCir,444}}\\[2mm]
    \subfigure[Regime 5]{\includegraphics[width=0.24\linewidth]{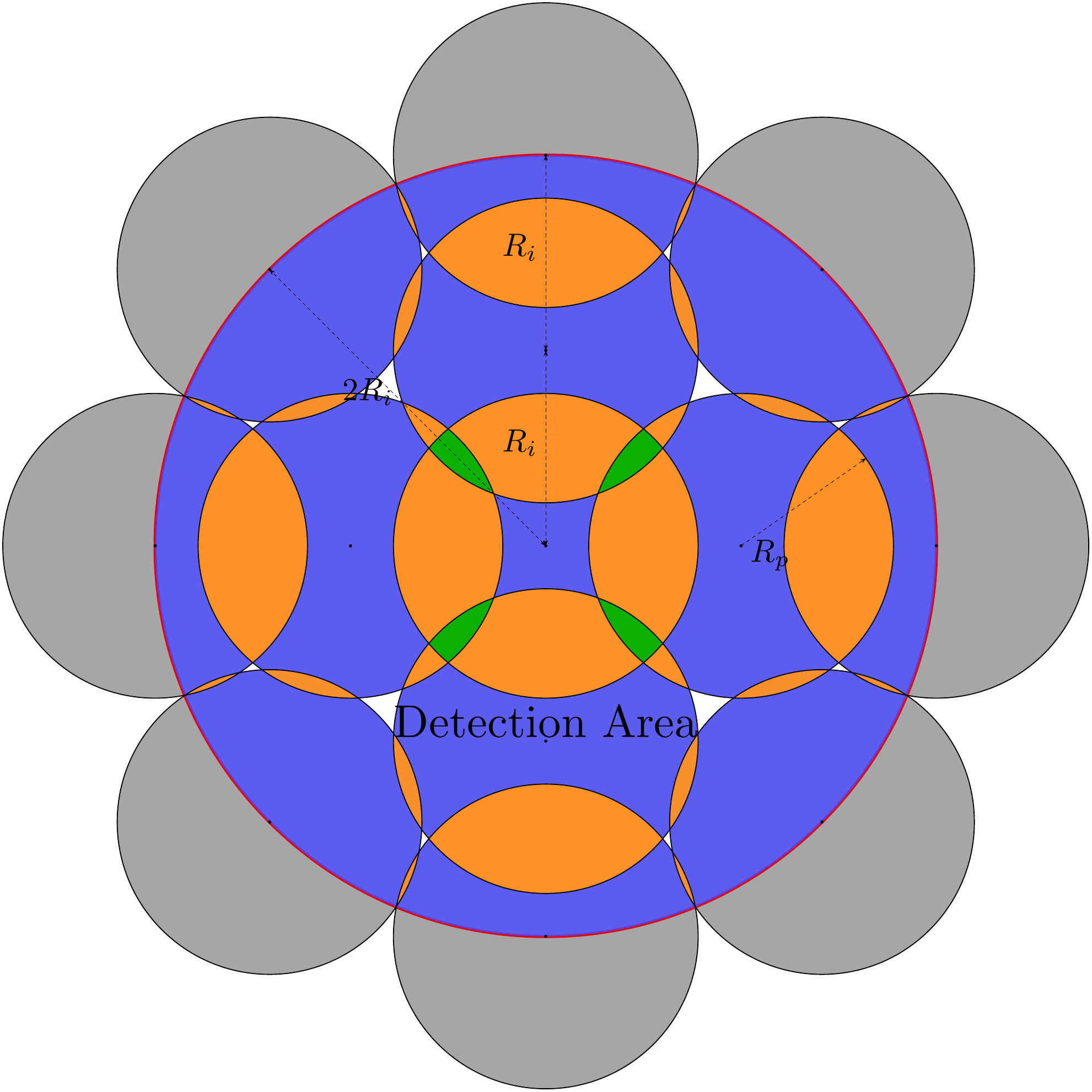}\label{CCir,555}}
    \subfigure[Regime 6]{\includegraphics[width=0.24\linewidth]{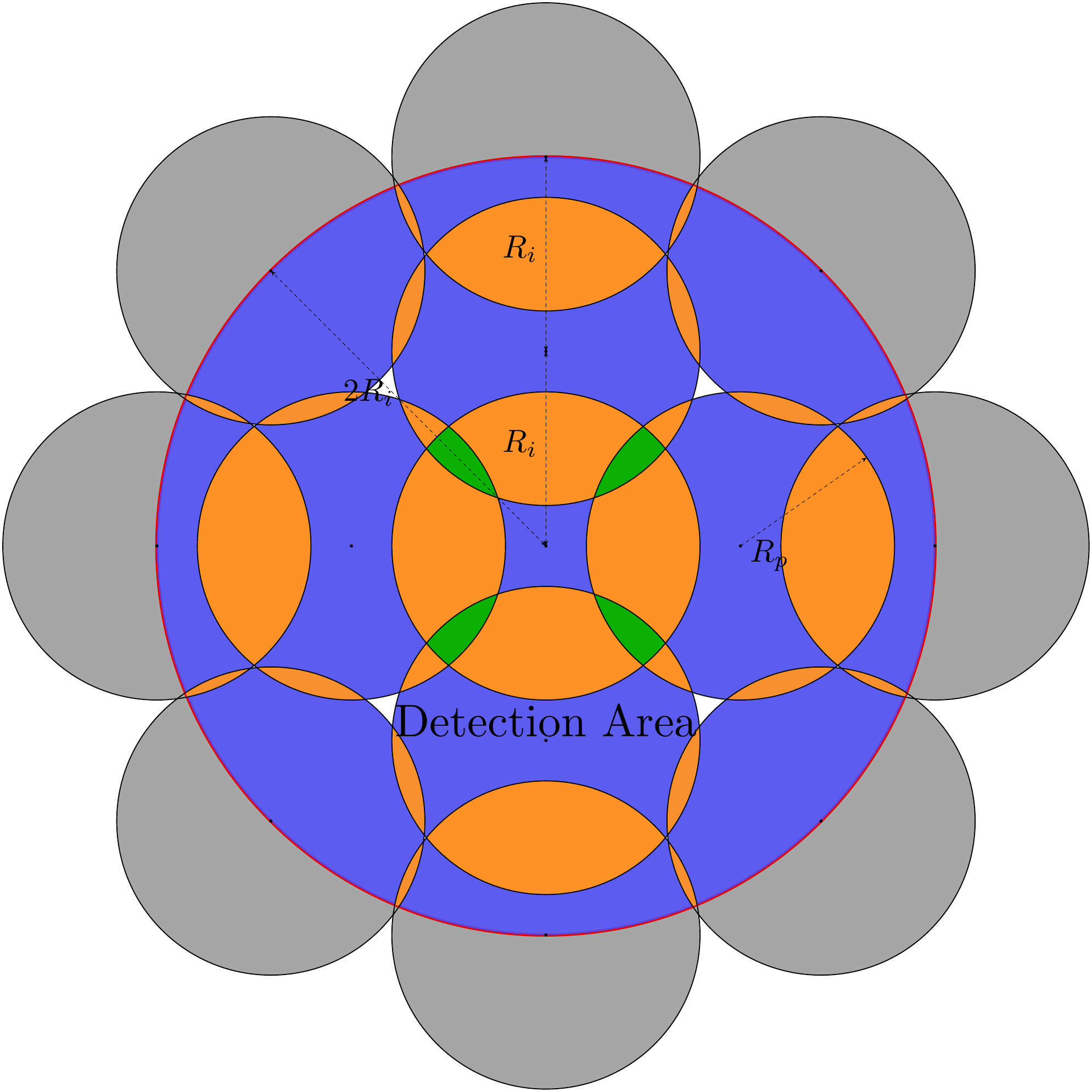}\label{CCir,666}}
    \subfigure[Regime 7]{\includegraphics[width=0.24\linewidth]{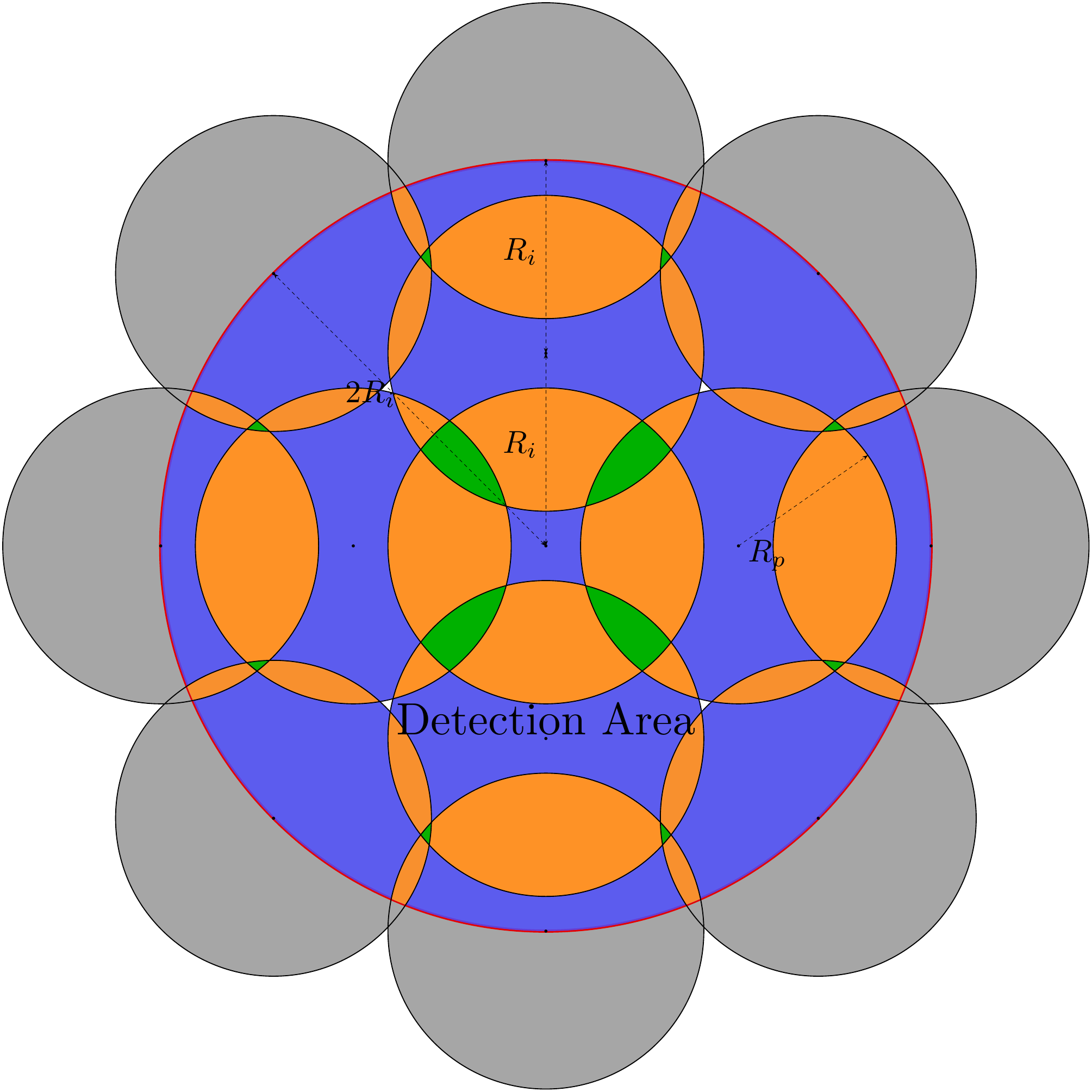}\label{CCir,777}}
    \subfigure[Regime 8]{\includegraphics[width=0.24\linewidth]{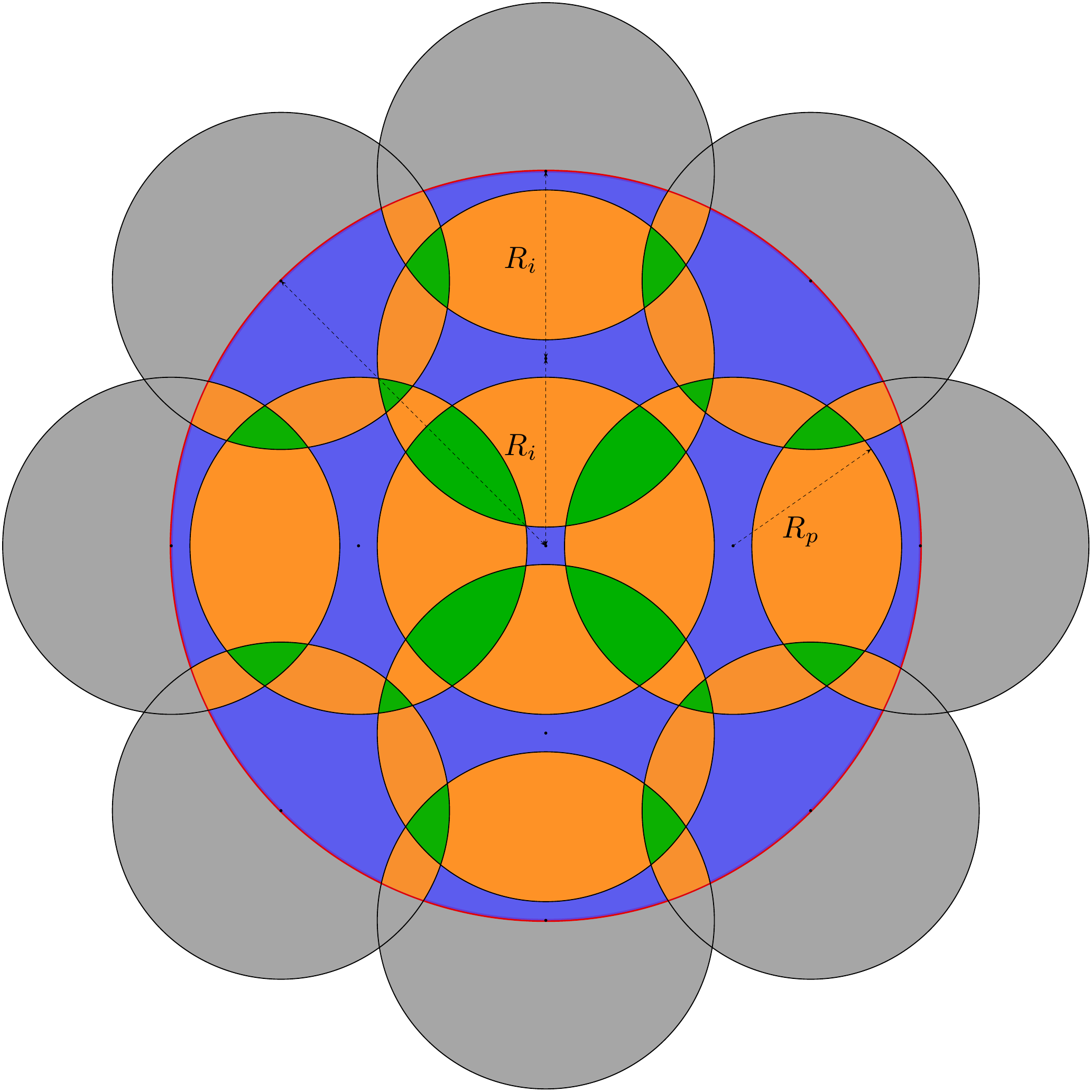}\label{CCir,888}}
    \caption{{\color{reviewtext}
Geometric regimes of the two-layer circular layout. The detection region is the disk of radius $2R_i$, and the gray disks denote perception disks with radius $R_p=xR_i$. The eight panels show the regimes used to derive $\mathrm{cp}_k^{\mathrm{CCir},r}(x)$ as the overlap topology changes with $x$.
}}
    \label{fig: cCir,1}
\end{figure}
{\color{black}
In the two-layer scenario depicted in Fig.~\ref{fig: cCir,1}, the detection radius is $2R_i$ and the outer-ring centers are at distance $2R_i$ from the center. The overlap topology changes through the eight regimes shown in Fig.~\ref{fig: cCir,1}. {\color{black}The complete regime-by-regime construction is included below.}

The closed-form construction follows the same pattern in each regime. Let $A_{k=i}^{\rm CCir,r}(x)$ denote the area covered by exactly $i$ sensors in regime $r$. After the regime-specific clipped lenses and triple-overlap patches are evaluated, the coverage probabilities are obtained by
{\color{black}$\mathrm{cp}_i^{\rm CCir,r}(x)=\frac{A_{k=i}^{\rm CCir,r}(x)}{4\pi R_i^2},\quad i=0,1,2,3$.}
For example, the later regimes are obtained from the previous ones by adding or subtracting the additional triple-overlap patches $A_{\mathrm{green}}^{\mathrm{corner}}(x)$ and $A_{\mathrm{green}}^{\mathrm{NEP_1}}(x)$, whose detailed geometry is given below.}
{\color{black}For $x\triangleq R_p/R_i\in(0,1/2]$, consider one outer-ring disk whose center is at distance $2R_i$ from $O$, as shown in Fig.~\ref{CCir,111}.}
Denote $\psi_2$ and $\varphi_2$ as the half subtended angles of the common chord
seen from the outer-ring center and the detection-center $O$, respectively.
By the law of cosines with $(R,r,d)=(2R_i,R_p,2R_i)$,
\begin{align}
\begin{cases}
    \cos\psi_2 =  \frac{(2R_i)^2+R_p^2-(2R_i)^2}{2\cdot 2R_i\cdot R_p}
= \frac{x}{4},\\
\cos\varphi_2 =  \frac{(2R_i)^2+(2R_i)^2-R_p^2}{2\cdot 2R_i\cdot 2R_i}
= 1-\frac{x^2}{8}.
\end{cases}
\end{align}
Using $\sin 2(\cdot)=2\sin(\cdot)\cos(\cdot)$ gives
\begin{align}
\begin{cases}
    \sin 2\psi_2 = 2\sin\psi_2\cos\psi_2
= \frac{x}{8}\sqrt{16-x^2},\\
\sin 2\varphi_2 = 2\sin\varphi_2\cos\varphi_2
= \frac{x}{4}(1-\frac{x^2}{8})\sqrt{16-x^2}.
\end{cases}
\end{align}

The intersection blue area in this regieme between the small disk and the detection disk is the sum of
two circular segments with
\begin{equation}\label{eq: circular 2 blue}
\begin{aligned}
&A_{\rm blue}^{\rm CCir,1} = S(R_p,2\psi_2)+S(2R_i,2\varphi_2) \\
&= R_p^2 \Big(\psi_2-\frac12\sin 2\psi_2\Big)
 + (2R_i)^2 \Big(\varphi_2-\frac12\sin 2\varphi_2\Big) \\
&= R_i^2 \left[
x^2\arccos \frac{x}{4}
+4\,\arccos \Big(1-\frac{x^2}{8}\Big)
-\frac{x}{2}\sqrt{16-x^2}
\right].
\end{aligned}
\end{equation}
Inside the detection cell of radius $2R_i$, the center disk and the four
first-ring disks are fully contained, contributing $5\pi R_p^2$.
All eight outer-ring lenses are disjoint in the regime $x\le 1/2$.
Therefore the exactly-once covered area is
{\color{black}$A_{k=1}^{\rm CCir,1}=5\pi R_p^2+8A_{\rm blue}^{\rm CCir,1}$.}
Normalizing by the detection-cell area $A_{\text{det}}=4\pi R_i^2$ yields
\begin{align}
&\mathrm{cp}_1^{\rm CCir,1}(x)
=\frac{A_{k=1}^{\rm CCir,1}}{4\pi R_i^2}=\frac{5x^2}{4}
+\frac{2}{\pi}\bigg(x^2\arccos \frac{x}{4}
+4\arccos\big(1-\frac{x^2}{8}\big)
-\frac{x}{2}\sqrt{16-x^2}\bigg), \\
&{\color{reviewtext}\mathrm{cp}_0^{\rm CCir,1}(x)=1-\mathrm{cp}_1^{\rm CCir,1}(x)},\quad
\mathrm{cp}_{k\ge 2}^{\rm CCir,1}(x)=0.
\end{align}

When $\frac12<x\le\frac{1}{\sqrt2}$, the layout is shown in Fig.~\ref{CCir,222}, where the blue region is given in \eqref{eq: circular 2 blue}.
For the center–neighbor pair \((d=R_i)\), the orange overlap area is identical to the one-layer case given in {\color{black}main-manuscript Eq.~{\color{black}(29)}}.
Inside the detection cell, the center and four neighbors are fully contained
and the eight outer disks contribute as lenses.
There are exactly 8 equal orange overlaps,
no triple overlaps.
Therefore
\begin{align}
A_{k=2}^{\rm CCir,2}(x) &= 8A_{\rm orange}^{\rm Cir,2}(x), \label{orange Cir,22}\\
A_{k=1}^{\rm CCir,2}(x) &= 5\pi R_p^2
             + 8A_{\rm blue}^{\rm CCir,1}(x)
             - 2A_{k=2}^{\rm CCir,2}(x).
\end{align}
Normalizing by \(A_{\mathrm{det}}=4\pi R_i^2\) yields
\begin{equation}\label{eq:cp2-2layer 2nd}
\left\{\begin{aligned}
&\mathrm{cp}_2^{\rm CCir,2}(x)
= \frac{A_{k=2}^{\rm CCir,2}(x)}{4\pi R_i^2}
 = \frac{2}{\pi} \left[
2x^2\arccos \Big(\frac{1}{2x}\Big)
-\frac{1}{2}\sqrt{\,4x^2-1\,}\right],\\
&\mathrm{cp}_1^{\rm CCir,2}(x)
{\color{reviewtext}= \frac{A_{k=1}^{\rm CCir,2}(x)}{4\pi R_i^2}}= \frac{5x^2}{4}
 + \frac{2}{\pi} \Big[
x^2\arccos \Big(\frac{x}{4}\Big)
+4\,\arccos \Big(1-\frac{x^2}{8}\Big)
-\frac{x}{2}\sqrt{\,16-x^2\,}\Big]\\
&\quad - \frac{4}{\pi} \left[
2x^2\arccos \Big(\frac{1}{2x}\Big)
-\frac{1}{2}\sqrt{\,4x^2-1\,}\right],\\
&{\color{reviewtext}\mathrm{cp}_0^{\rm CCir,2}(x) = 1-\mathrm{cp}_1^{\rm CCir,2}(x)-\mathrm{cp}_2^{\rm CCir,2}(x)},\\
&\mathrm{cp}_{k\ge3}^{\rm CCir,2}(x)=0.
\end{aligned}\right.
\end{equation}

When $\frac{1}{\sqrt{2}} <x <\frac{\sqrt{5-2\sqrt{2}}}{2}$,
the central circle intersects with the adjacent circles of the first layer in three layers, as shown in Fig. \ref{CCir,333}, where the green area is obtained from \eqref{grean area Cir}, and
the blue, orange area can be obtained by \eqref{eq: circular 2 blue}, {\color{black}main-manuscript Eq.~{\color{black}(29)}} and \eqref{Cir,3 orange area}.
Hence, the corresponding coverage area in this regime are given by
\begin{align}
\begin{cases}
    A_{k=3}^{\rm CCir,3}(x) = 4\,A_{\rm green}^{\rm Cir,3}(x), \\
A_{k=2}^{\rm CCir,3}(x) = 4A_{\rm orange}^{\rm Cir,2} + A_{\rm orange}^{\rm Cir,3} , \\
A_{k=1}^{\rm CCir,3}(x) = 5\pi R_p^2 +8A_{\rm blue}^{\rm CCir,1}(x)
-  2\left(4A_{\rm orange}^{\rm Cir,2} + A_{\rm orange}^{\rm Cir,3}\right) - 3\cdot4A_{\rm green }^{\rm Cir,3},\\
{\color{reviewtext}A_{k=0}^{\rm CCir,3}(x) = 4\pi R_i^2 - \sum_{i=1}^3 A_{k=i}^{\rm CCir,3}(x).}
\end{cases}
\end{align}
Normalizing by the detection-cell area \(A_{\rm det}=4\pi R_i^2\) yields the coverage probability
{\color{black}$\mathrm{cp}_i^{\rm CCir,3}(x) = \frac{A_{k=i}^{\rm CCir,3}(x)}{4\pi R_i^2},\quad i = 0,1,2,3$.}

When $\frac{\sqrt{5-2\sqrt{2}}}{2}<x<\sqrt{2-\sqrt{2}}$, the circle in the first layer begins to intersect with the circle on the hypotenuse of the outermost layer, which is the small lens in the orange area, as shown in Fig. \ref{CCir,444}, where the distance between the two circles is
\begin{equation}
\begin{aligned}
    &\cos\frac{\pi}{4} = \frac{(2R_i)^2+R_i^2-d_{hypo}^2}{2\cdot2R_i\cdot R_i} \\
    &\implies d_{hypo} = \sqrt{5-2\sqrt{2}}R_i,
\end{aligned}
\end{equation}
No new family of triple-overlap regions is created in this regime, and
the existing green area continues to be given by
$A_{\rm green}^{\rm Cir,3}(x)$.
The area of the small orange lens is
\begin{equation}
\begin{aligned}
    &A_{\rm orange}^{\rm small} = 2S(R_p,2\arccos \frac{d_{hypo}}{2R_p})\\
    &= R_i^2 \bigg[2x^{2}\arccos \Big(\frac{\sqrt{\,5-2\sqrt{2}\,}}{2x}\Big)
   -  \frac{\sqrt{\,5-2\sqrt{2}\,}}{2}
    \sqrt{\,4x^{2}-(5-2\sqrt{2})}
\bigg].
\end{aligned}
\end{equation}
Thus, the corresponding coverage area are
\begin{align}
\begin{cases}
        A_{k=3}^{\rm CCir,4}(x) = 4\,A_{\rm green}^{\rm Cir,3}(x), \\
    A_{k=2}^{\rm CCir,4}(x) = A_{k=2}^{\rm CCir,3}(x)+8 A_{\rm orange}^{\rm small} (x) , \\
    {\color{reviewtext}A_{k=1}^{\rm CCir,4}(x) = A_{k=1}^{\rm CCir,3}(x) - 2\cdot8A_{\rm orange}^{\rm small} (x)} ,\\
    {\color{reviewtext}A_{k=0}^{\rm CCir,4}(x) = 4\pi R_i^2 - \sum_{i=1}^3 A_{k=i}^{\rm CCir,4}(x).}
\end{cases}
\end{align}
Normalizing by the detection-cell area \(A_{\rm det}=4\pi R_i^2\) yields the coverage probability
{\color{black}$\mathrm{cp}_i^{\rm CCir,4}(x) = \frac{A_{k=i}^{\rm CCir,4}(x)}{4\pi R_i^2},\quad i = 0,1,2,3$.}

When $\sqrt{2-\sqrt{2}}<x<\sqrt{8-4\sqrt{2+\sqrt{2}}}$ the
outermost eight disks also start to overlap with their nearest
neighbors on the outer ring, as illustrated in Fig. \ref{CCir,555}.
These new pairwise overlaps produce an additional family of small
orange lenses near the detection boundary, while no new triple
coverage is created in this regime.
Let the distance between two adjacent outer–ring centers be
{\color{black}$d_{\text{out}} = 2\cdot 2R_i\sin\frac{\pi}{8} = 4R_i\sin\frac{\pi}{8} = 2\sqrt{2-\sqrt{2}}\,R_i$,}
and define the corresponding half–subtended angle at each center as
{\color{black}$\varphi_{\text{out}}(x) \triangleq \arccos \left(\frac{d_{\text{out}}}{2R_p}\right)$,}
Using the circular–segment function
\(
S(R,\theta)=\frac12 R^2(\theta-\sin\theta)
\),
the area of a single new orange lens between two outermost neighbours is
{\color{black}$A_{\text{orange}}^{\text{small,out}}(x) = 2\,S \bigl(R_p,2\varphi_{\text{out}}(x)\bigr)$.}
In this regime, all eight such lenses lie completely inside the
detection disk of radius \(2R_i\), and no new triple overlaps are created.
Relative to the previous regime CCir,4, regime CCir,5 therefore only modifies
the areas covered by exactly one and exactly two disks.
Hence, in regime CCir,5 we obtain
\begin{align}
\begin{cases}
    \mathrm{cp}_3^{\text{CCir,5}}(x) = \mathrm{cp}_3^{\text{CCir,4}}(x),\\
\mathrm{cp}_2^{\text{CCir,5}}(x) = \mathrm{cp}_2^{\text{CCir,4}}(x) + \frac{2}{\pi R_i^2}A_{\text{orange}}^{\text{small,out}}(x),\\
\mathrm{cp}_1^{\text{CCir,5}}(x) = \mathrm{cp}_1^{\text{CCir,4}}(x) - \frac{4}{\pi R_i^2}A_{\text{orange}}^{\text{small,out}}(x),\\
{\color{reviewtext}\mathrm{cp}_0^{\text{CCir,5}}(x)= 1 - \sum_{i=1}^3\mathrm{cp}_{k=i}^{\text{CCir,5}}(x).}
\end{cases}
\end{align}

{\color{reviewtext}When $\sqrt{8 - 4\sqrt{2+\sqrt{2}}}<x<\sqrt{\frac{14 - 9\sqrt{2}}{2}}$, the detection circle starts to clip these lenses.
Let $\psi_{\text{out}}(x)$ denote the half-subtended angle of the outer-disk--detection-circle common chord at an outer center, as shown in Fig.~\ref{CCir,666}. By the law of cosines,}
\begin{equation}
{\color{reviewtext}
\psi_{\text{out}}(x) \triangleq
\arccos\big(\frac{R_p}{4R_i}\big)
= \arccos(\frac{x}{4}).}
\end{equation}
{\color{reviewtext}The portion of one outer--outer lens that remains inside the detection circle is bounded by two identical outer-disk arcs, one detection-circle arc, and their chord triangle. Its area is}
\begingroup
\color{reviewtext}
\begin{equation}\label{eq:Asmall-in}
\begin{aligned}
&A_{\text{orange}}^{\text{small,in}}(x)
=2R_i^2\sin\left(\varphi_2-\frac{\pi}{8}\right) \times\left[2\cos\left(\varphi_2-\frac{\pi}{8}\right)
-2\cos\frac{\pi}{8}+\sqrt{x^2-(2-\sqrt{2})}\right]\\
&\quad{}+2S\left(R_p,
\varphi_{\rm out}(x)+\psi_{\rm out}(x)-\frac{3\pi}{8}\right)\\
&\quad{}+S\left(2R_i,2\varphi_2-\frac{\pi}{4}\right).
\end{aligned}
\end{equation}
\endgroup

We obtain particularly simple corrections also relative to the fourth two–layer
regime (CCir,4).
Since the triple–overlap green area is unchanged, and thus the exactly–two and exactly–one coverage probabilities are modified only by
the eight clipped lenses:
\begin{align}
\begin{cases}
\operatorname{cp}_3^{\text{CCir,6}}(x)
= \operatorname{cp}_3^{\text{CCir,4}}(x),\\
\operatorname{cp}_2^{\text{CCir,6}}(x)
= \operatorname{cp}_2^{\text{CCir,4}}(x)
   + \frac{2}{\pi R_i^2}A_{\text{orange}}^{\text{small,in}}(x),
\label{eq:cp2-CCir,6}\\
\operatorname{cp}_1^{\text{CCir,6}}(x)
= \operatorname{cp}_1^{\text{CCir,4}}(x)
   - \frac{4}{\pi R_i^2}A_{\text{orange}}^{\text{small,in}}(x),\\
   \operatorname{cp}_0^{\text{CCir,6}}(x)
{\color{reviewtext}= 1 - \sum_{i=1}^3\mathrm{cp}_{k=i}^{\text{CCir,6}}(x).}
\end{cases}
\end{align}

\begin{figure}[H]
\colorlet{reviewtext}{black}\color{reviewtext}
\captionsetup{labelfont={bf,color=black}}

    \centering
    \includegraphics[width=0.35\linewidth]{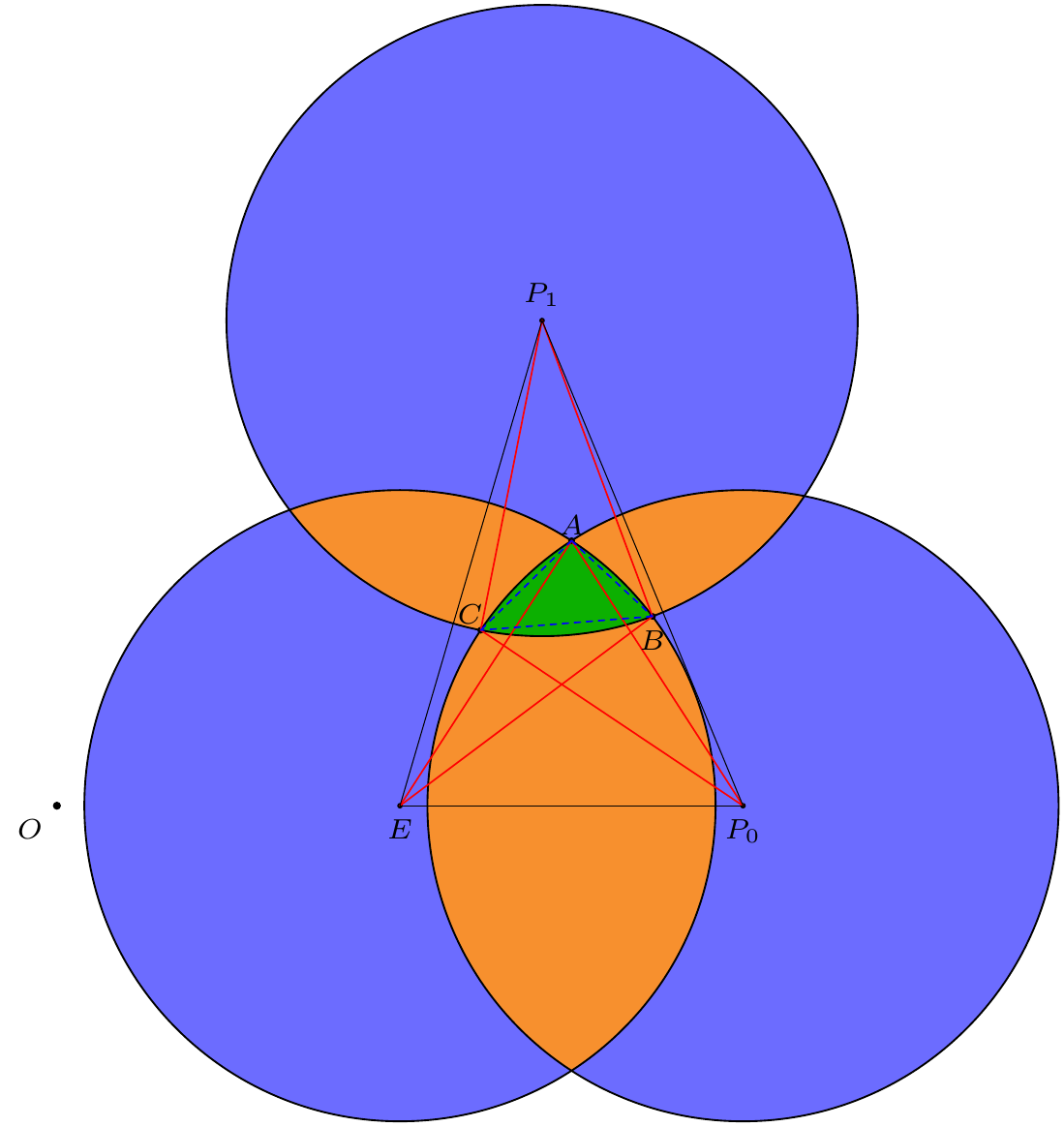}
    \caption{{\color{black}Magnified view of the corner triple-overlap region in Regime 7 of the two-layer circular layout. The green region is covered by three disks centered at $E$, $P_0$, and $P_1$, and its area is computed from triangle $\mathrm{ABC}$ and three circular segments.}}
    \label{fig:CCir,7 large}
\end{figure}

When $\sqrt{\frac{14 - 9\sqrt{2}}{2}}<x<\sqrt{\frac{137-48\sqrt{2}}{98}}$,
The four circles in the first layer initially overlap with the two adjacent circles in the outermost layer by three areas.
In this regime, the geometry of Fig. \ref{CCir,777} creates {\color{reviewtext}eight} additional corner triple–overlap regions inside the detection disk.
Each such region is the intersection of one inner–layer disk and two outer–layer disks and has area $A_{\mathrm{green}}^{\mathrm{corner}}(x)$ defined in \eqref{CCir,7 corner} and derived in {\color{reviewtext}\eqref{corner expression}}.
Compared with regime CCir,6, each new corner triple–overlap created in regime CCir,7 contributes an additional area {\color{reviewtext}$A_{\mathrm{green}}^{\mathrm{corner}}(x)$} to the region covered by exactly three disks.
At the same time, the local rearrangement of the overlapping disks removes three orange lenses of total area {\color{reviewtext}$3A_{\rm green}^{\mathrm{corner}}(x)$} from the region covered by exactly two disks and replaces them by three blue caps of the same total area {\color{reviewtext}$3A_{\mathrm{green}}^{\mathrm{corner}}(x)$} that are covered by exactly one disk.
Summing these contributions over the eight symmetric corner configurations gives the net area changes.
Hence, the coverage probabilities in regime CCir,7 are obtained from those of CCir,6 by the simple corrections
\begin{align}
\begin{cases}
     \mathrm{cp}_3^{\mathrm{CCir,7}}(x)
  = \mathrm{cp}_3^{\mathrm{CCir,6}}(x)
     + \frac{8\cdot A_{\mathrm{green}}^{\mathrm{corner}}(x)}{4\pi R_i^2}, \\
  \mathrm{cp}_2^{\mathrm{CCir,7}}(x)
  = \mathrm{cp}_2^{\mathrm{CCir,6}}(x)
     - \frac{3\cdot8A_{\mathrm{green}}^{\mathrm{corner}}(x) }{4\pi R_i^2},\\
  \mathrm{cp}_1^{\mathrm{CCir,7}}(x)
  = \mathrm{cp}_1^{\mathrm{CCir,6}}(x)+\frac{3\cdot8A_{\mathrm{green}}^{\mathrm{corner}}(x) }{4\pi R_i^2}, \\
  \mathrm{cp}_0^{\mathrm{CCir,7}}(x)
  {\color{reviewtext}= 1 - \sum_{i=1}^3\mathrm{cp}_{k=i}^{\mathrm{CCir,7}}(x)}
\end{cases}
\end{align}
The detailed derivations are provided as {\color{reviewtext}follows}.

\begin{proof}
    As shown in Fig. \ref{fig:CCir,7 large}. There are a total of 8 such newly added green areas, and the rest remain unchanged.
In the considered configuration three identical disks of radius $R_{\mathrm{p}}$ are centered at $E$, $P_0$, and $P_1$, where $\theta_{\rm P_1OP_0} = \frac{\pi}{4}$.
Straightforward geometry gives the distances between the {\color{black}three centers} as $|EP_0| = R_{\mathrm{i}}$, $
  |EP_1| = R_{\mathrm{i}}\sqrt{5-2\sqrt{2}}$, $
  |P_0P_1| = 2 R_{\mathrm{i}}\sqrt{2-\sqrt{2}}$.

Let $A$, $B$, and $C$ denote the three vertices of the green triple overlap region, lying on the pairwise intersections of the disks centered at $(E,P_0)$, $(E,P_1)$, and $(P_0,P_1)$, respectively.
The green triple overlap region is the union of the chord triangle $\rm ABC$ and three circular segments supported by chords $\rm AB$, $\rm AC$, and $\rm BC$ on the circles centered at $\rm E$, $\rm P_0$, and $\rm P_1$.
Its area can be written as
\begin{align}
  A_{\mathrm{green}}^{\rm corner}
  = S_{\triangle \rm ABC} + S_{\rm E} + S_{\rm P_0} + S_{\rm P_1},
  \label{CCir,7 corner}
\end{align}
where $S_{\triangle \rm  ABC}$ is the area of triangle $\rm  ABC$ and $S_{\rm E}$, $S_{\rm P_0}$, $S_{\rm P_1}$ denote the areas of the three circular segments.

For any pair of disks with centers $X$ and $Y$ at distance $|XY|$ and common radius $R_{\mathrm{p}}$ the two intersection points are seen from $X$ under a half angle
{\color{black}$\alpha_{XY} = \arccos \Big(\frac{|XY|}{2 R_{\mathrm{p}}}\Big)$.}
In particular
\begin{align}
\begin{cases}
      \alpha_{\rm EP_0} = \arccos \Big(\frac{|\rm EP_0|}{2 R_{\mathrm{p}}}\Big),\\
  \alpha_{\rm EP_1} = \arccos \Big(\frac{|\rm EP_1|}{2 R_{\mathrm{p}}}\Big),\\
  \alpha_{\rm P_0P_1} = \arccos \Big(\frac{|\rm P_0P_1|}{2 R_{\mathrm{p}}}\Big).
\end{cases}
\end{align}
The triangle formed by the three centers has internal angles
\begin{align}
\begin{cases}
      \delta_{\rm E}
  = \rm \arccos \Big(
     \frac{|EP_0|^{2} + |EP_1|^{2} - |P_0P_1|^{2}}
          {2 |EP_0|\,|EP_1|}
   \Big),\\
  \delta_{\rm P_0}
  = \rm \arccos \Big(
     \frac{|EP_0|^{2} + |P_0P_1|^{2} - |EP_1|^{2}}
          {2 |EP_0|\,|P_0P_1|}
   \Big),\\
  \delta_{\rm P_1}
  =\rm  \arccos \Big(
     \frac{|EP_1|^{2} + |P_0P_1|^{2} - |EP_0|^{2}}
          {2 |EP_1|\,|P_0P_1|}
   \Big).
\end{cases}
\end{align}
On the disk centered at $\rm E$ the rays from $\rm E$ to the two intersection points with the disks centered at $P_0$ and $P_1$ form half angles $\alpha_{\rm EP_0}$ and $\alpha_{\rm EP_1}$ with the radii $\rm EP_0$ and $\rm EP_1$ while the angle between $\rm EP_0$ and $\rm EP_1$ equals $\delta_{\rm E}$.
The central angle subtended by the arc supported by chord $\rm AB$ on the disk centered at $\rm E$ is therefore
{\color{black}$\theta_{\rm E} = \alpha_{\rm EP_0} + \alpha_{\rm EP_1} - \delta_{\rm E}$.}
By the same argument the central angles of the arcs supported by chords $\rm AC$ and $\rm BC$ on the disks centered at $\rm P_0$ and $\rm P_1$ are
{\color{black}$\theta_{\rm P_0} = \alpha_{\rm EP_0} + \alpha_{\rm P_0P_1} - \delta_{\rm P_0}$, and $\theta_{\rm P_1} = \alpha_{\rm EP_1} + \alpha_{\rm P_0P_1} - \delta_{\rm P_1}$.}

Since all three arcs lie on circles of radius $R_{\mathrm{p}}$ the corresponding chord lengths are
\begin{align}
\begin{cases}
      \rm AB = 2 R_{\mathrm{p}} \sin \Big(\frac{\theta_{\rm E}}{2}\Big),\\
 \rm  AC = 2 R_{\mathrm{p}} \sin \Big(\frac{\theta_{\rm P_0}}{2}\Big),\\
  \rm BC = 2 R_{\mathrm{p}} \sin \Big(\frac{\theta_{\rm P_1}}{2}\Big).
\end{cases}
\end{align}
Heron’s formula gives the area of triangle $\rm ABC$.
With
{\color{black}$s = \frac{\rm AB + AC + BC}{2}$,}
the area is
\begin{align}
  S_{\triangle \rm ABC}^{\rm CCir,7}
  = \sqrt{s(s-\mathrm{AB})(s-\mathrm{AC})(s-\mathrm{BC})}.
\end{align}

Using the circular-segment formula in
\eqref{s211-eq:circular_segment_area}, the three circular-segments that bound the triple overlap region satisfy
\begin{align}
\begin{cases}
      S_{\mathrm{E}}   = \frac{R_{\mathrm{p}}^{2}}{2}\bigl(\theta_{\rm E}   - \sin\theta_{\rm E}\bigr),\\
  S_{\mathrm{P_0}} = \frac{R_{\mathrm{p}}^{2}}{2}\bigl(\theta_{\rm P_0} - \sin\theta_{\rm P_0}\bigr),\\
  S_{\mathrm{P_1}} = \frac{R_{\mathrm{p}}^{2}}{2}\bigl(\theta_{\rm P_1} - \sin\theta_{\rm P_1}\bigr).
\end{cases}
\end{align}
Substituting these expressions finally yields the area of the green triple overlap region
\begin{align}
  A_{\mathrm{green}}^{\rm corner}
  = S_{\triangle \rm  ABC}^{\rm CCir,7}
  + S_{\rm E}
  + S_{\rm P_0}
  + S_{\rm P_1}.\label{corner expression}
\end{align}
\end{proof}

When $\sqrt{\frac{137-48\sqrt{2}}{98}}<x<1$, the four $\mathrm{NEP}_1$–type triple–overlap regions
inside the detection disk follow exactly the same redistribution pattern as the
corner triple–overlaps in the previous regime.
Each new green patch is fully contained in the pairwise overlap of two disks
and does not touch any uncovered or exactly–one region.
In this regime, we consider the three disks centered at $\rm N$, $\rm E$, and $\rm P_1$, all with radius $R_p$.
with the similar method, the coverage probability in this case can be obtained by regime CCir,7
\begin{align}
\begin{cases}
      \mathrm{cp}_3^{\mathrm{CCir,8}}(x)
  &= \mathrm{cp}_3^{\mathrm{CCir,7}}(x)
     {\color{reviewtext}+ \frac{4\cdot A_{\mathrm{green}}^{\mathrm{NEP_1}}(x)}{4\pi R_i^2}}, \\
  \mathrm{cp}_2^{\mathrm{CCir,8}}(x)
  &= \mathrm{cp}_2^{\mathrm{CCir,7}}(x)
     {\color{reviewtext}- \frac{3\cdot4A_{\mathrm{green}}^{\mathrm{NEP_1}}(x) }{4\pi R_i^2}}, \\
  \mathrm{cp}_1^{\mathrm{CCir,8}}(x)
  &= \mathrm{cp}_1^{\mathrm{CCir,7}}(x){\color{reviewtext}+\frac{3\cdot4A_{\mathrm{green}}^{\mathrm{NEP_1}}(x) }{4\pi R_i^2}}, \\
  \mathrm{cp}_0^{\mathrm{CCir,8}}(x)
  &{\color{reviewtext}= 1 - \sum_{i=1}^3\mathrm{cp}_{k=i}^{\mathrm{CCir,8}}(x).}
\end{cases}
\end{align}
The detailed derivations are provided as {\color{reviewtext}follows}.

\begin{proof}
    Similarly, with the center point $\rm O$, we place the centers at
$\rm N=(0,R_i),\, E=(R_i,0),\,
P_1=\bigl(\sqrt{2}R_i,\sqrt{2}R_i\bigr),$
straightforward geometry gives
\begin{equation}
 |\mathrm{NE}| = R_i\sqrt{2},
 \quad
 |\mathrm{NP}_1| = |\mathrm{EP}_1| = R_i\sqrt{5-2\sqrt{2}} .
 \label{eq:NE-NP1-dist}
\end{equation}

Let $\rm A\in N\cap E$, $\rm B\in E\cap P_1$, and $\rm C\in N\cap P_1$ denote the three
vertices of the green triple–overlap region.
Its area can be written as
\begin{equation}
 A_{\text{green}}^{\rm NEP_1} = S_{\triangle \rm  ABC} + S_{\rm N} + S_{\rm E} + S_{\rm P_1},
 \label{eq:A-green-decomp-NEP1}
\end{equation}
where $S_{\triangle \rm ABC}$ is the area of the chord triangle $\rm ABC$ and
$S_{\rm N},S_{\rm E},S_{\rm P_1}$ are the areas of the three circular segments supported by
{\color{reviewtext}$\rm AC,AB,BC$} on the disks centered at $\rm N,E,P_1$.

For any pair of centers $\rm X,Y$ we define the half angle
\begin{equation}
 \alpha_{\rm XY} = \arccos \Bigl(\frac{|\mathrm{XY}|}{2R_p}\Bigr).
 \label{eq:alpha-XY-NEP1}
\end{equation}
From \eqref{eq:NE-NP1-dist} we obtain
\begin{equation}
 \alpha_{\rm NE} = \arccos \Bigl(\frac{|\mathrm{NE}|}{2R_p}\Bigr),
 \,
 \alpha_{\rm NP_1} = \alpha_{\rm EP_1}
               = \arccos \Bigl(\frac{|{\rm NP_1}|}{2R_p}\Bigr).
 \label{eq:alpha-NE-NP1}
\end{equation}
The triangle $\rm NEP_1$ has internal angles
\begin{align}
 &\delta_{\rm N} = \delta_{\rm E}
 = \arccos\Bigl(\frac{|\mathrm{NE}|}{2|\mathrm{NP_1}|}\Bigr),
 \\
 &\delta_{\rm P_1}
 = \arccos\Bigl(\rm \frac{2|{NP_1}|^2-|NE|^2}{2|NP_1|^2}\Bigr).
 \label{eq:delta-NEP1}
\end{align}
The central angles of the three boundary arcs are therefore $\theta_{\rm E} = \theta_{\rm N} = \alpha_{\rm NE} + \alpha_{\rm NP_1} - \delta_{\rm N}$ and $\theta_{\rm P_1} = \alpha_{\rm NP_1} + \alpha_{\rm EP_1} - \delta_{\rm P_1}$.
Since all three arcs lie on circles of radius $R_p$, the corresponding chord
lengths are {\color{reviewtext}$\mathrm{AB} = \mathrm{AC} = 2R_p\sin\Bigl(\frac{\theta_{\rm N}}{2}\Bigr)$, $\mathrm{BC} = 2R_p\sin\Bigl(\frac{\theta_{\rm P_1}}{2}\Bigr)$.}
Let the {\color{reviewtext}semiperimeter} of a triangle $s = \frac{\rm AB+BC+CA}{2}$,
then Heron's formula gives
\begin{equation}
 S_{\triangle \rm ABC} =
 \sqrt{s(s-\mathrm{AB})(s-\mathrm{BC})(s-\mathrm{AC})} .
 \label{eq:S-ABC-NEP1}
\end{equation}

And thus the corresponding circular segment are
\begin{equation}
 S_{\rm N} = S_{\rm E} = \frac{R_{\mathrm{p}}^{2}}{2}\bigl(\theta_{\rm E}   - \sin\theta_{\rm E}\bigr),
 \quad
 S_{\rm P_1} = \frac{R_{\mathrm{p}}^{2}}{2}\bigl(\theta_{\rm P_1}   - \sin\theta_{\rm P_1}\bigr).
 \label{eq:SN-SE-SP1-NEP1}
\end{equation}
Substituting \eqref{eq:S-ABC-NEP1} and \eqref{eq:SN-SE-SP1-NEP1} into
\eqref{eq:A-green-decomp-NEP1} finally yields the desired area
\begin{equation}
 A_{\text{green}}^{ \rm NEP_1} = S_{\triangle \rm ABC} +R_{\mathrm{p}}^{2}\bigl(\theta_{\rm E}   - \sin\theta_{\rm E}\bigr)
   + \frac{R_{\mathrm{p}}^{2}}{2}\bigl(\theta_{\rm P_1}   - \sin\theta_{\rm P_1}\bigr).
\end{equation}
\end{proof}

\Needspace{10\baselineskip}
{\color{black}
\subsection{Coverage-Order Bound for Three or More Layers}\label{supp:circular-order}

Following the single- and two-layer analyses in Sections~\ref{supp:single} and~\ref{supp:two-layer}, we show that no region of positive area is covered by more than six sensors in the nominal circular layout with $N\ge3$ and $0<x\le1$.

\begin{proof}
Normalize all distances by $R_i$ and consider a target $\bm z$ at distance $r=\|\bm z\|>0$ from the center. Exclude the perception-circle boundaries, which, together with the origin, have zero area. If a sensor on ring $n$ covers this target, the reverse triangle inequality gives $|r-n|<x$. Since $2x\le2$, at most two adjacent integer ring radii can satisfy this condition.

For a contributing ring $n\ge2$, let $\beta_n$ be the half-angle of its arc inside the radius-$x$ disk centered at the target. The cosine rule and the arithmetic--geometric mean inequality give
\begin{align*}
\cos\beta_n
=\frac{r^2+n^2-x^2}{2rn}
\ge\frac{\sqrt{n^2-x^2}}{n},
\end{align*}
so $\beta_n\le\arcsin(x/n)$. Ring $n$ has angular spacing $\Delta_n=\pi/[4(n-1)]$. Using $x\le1$ and $\arcsin t\le t/\sqrt{1-t^2}$ for $0\le t<1$, we obtain
\begin{align*}
\frac{2\beta_n}{\Delta_n}
\le\frac{8(n-1)}{\pi}\arcsin\frac1n
\le\frac8\pi\sqrt{\frac{n-1}{n+1}}
<3.
\end{align*}
Four sensors on this ring would span at least three angular spacings, so at most three can cover the target.

For the first ring, $\cos\beta_1=(r^2+1-x^2)/(2r)>0$, hence $\beta_1<\pi/2$. Its four sensors have spacing $\pi/2$, so at most two cover the target. If the center sensor also covers the target, then $r<x$. Every ring $n\ge2$ is at distance at least $n-r\ge2-r>x$ from the target, so only the center sensor and at most two first-ring sensors contribute.

Otherwise, coverage comes from at most two adjacent rings. Each contributes at most three sensors, giving at most six in total. Since the excluded set has zero area, the same bound holds for every coverage order with positive-area support.
\end{proof}
}

\section{\textcolor{black}{Detailed Derivation for the Triangular Layout}}\label{s3-triangular}

{\color{black}This section provides the complete geometric derivations for all four triangular-layout regimes in Section~III-A of the main manuscript. The corresponding geometry is shown in main-manuscript Fig.~4.}

\begin{proof}\color{black}

In this layout, we consider a planar triangular network with inter-node spacing $R_i$ and the sensor with perception radius $R_p$. The unit detection cell is the equilateral triangle formed by three neighboring sensors with side length $R_i$.
The detection area of the equilateral triangle is $\mathcal A_{\mathrm{det}}^{\rm Tri} = \frac{\sqrt{3}}{4}R_i^2$.
Here we refer to the four regimes in main-manuscript Fig.~4 as $r = 1,2,3,4$.

For the case when $0<R_p\le \frac{R_i}{2}$, as shown in main-manuscript Fig.~4(a), the three disks centered at the triangle vertices do not overlap inside the cell. The covered set within the cell is the union of three circular sectors with angle $60^\circ$ and radius $R_p$, thus the coverage probability that only one sensor detect the target is
\begin{align}
    \mathrm{cp}_1^{\rm Tri,1}(x)= \frac{3\cdot\frac{60^\circ}{360^\circ}\pi R_p^2}{\mathcal A_{\mathrm{det}}^{\rm Tri}} =  \frac{2\sqrt{3}\,\pi}{3}x^2,
\end{align}
where the rest of detect coverage probability are
\begin{align}
&\mathrm{cp}_0^{\rm Tri,1}(x)=1-\mathrm{cp}_1^{\rm Tri,1}(x)=1-\frac{2\sqrt{3}\,\pi}{3}x^2,\\
&\mathrm{cp}_2^{\rm Tri,1}(x)=\mathrm{cp}_3^{\rm Tri,1}(x) = \mathrm{cp}_4^{\rm Tri,1}(x)=0.
\end{align}

For the next regime with pairwise overlaps but no triple overlap, as shown in main-manuscript Fig.~4(b), the range is
$
\frac{R_i}{2}< R_p < \frac{R_i}{\sqrt{3}},
$
where the two disks centered at the endpoints of any edge intersect inside the cell, while the three disks do not share a common intersection. Let
\begin{align}
\begin{cases}
    a=\sqrt{R_p^{2}-\left(\frac{R_i}{2}\right)^{2}}=R_i\sqrt{x^{2}-\frac{1}{4}},\\
\alpha=\arccos(\frac{R_i}{2R_p})=\arccos(\frac{1}{2x}),
\end{cases}
 \label{s3-alpha alpha}
\end{align}
where \(a\) is the {\color{black}half-length} of the chord formed by two disks of radius \(R_p\) at separation \(R_i\) and \(\alpha\) is the corresponding half subtended angle at each center, which are used to compute the circular segment and the lens area.

{\color{black}The full lens area formed by two equal disks of radius $R_p$ at distance $R_i$ is $A_{\mathrm{lens}}=2\alpha R_p^{2}-R_i a$.}
Only half of this lens lies inside the equilateral triangle, hence the total area covered by exactly two disks within the cell, marked in orange color, is
\begin{align}
A_{ k=2}^{\rm Tri,2}=3\cdot\frac{A_{\mathrm{lens}}}{2}
=3\alpha R_p^{2}-\frac{3}{2}R_i\,a .\label{s3-only 2}
\end{align}
Each vertex contributes a $60^\circ$ sector of area $\frac\pi6R_p^{2}$, with the inclusion-exclusion on the three sectors and the three half-lenses, the area covered by exactly one disk within the cell is
\begin{align}
A_{k=1}^{\rm Tri,2}=3\cdot\frac{\pi}{6}R_p^{2}-2A_{k=2}^{\rm Tri,2}
=(\frac{\pi}{2}-6\alpha)R_p^{2}+3R_i\,a.
\end{align}

{\color{black}
With $\mathcal A_{\mathrm{det}}^{\rm Tri}=\frac{\sqrt{3}}{4}R_i^{2}$, the coverage fractions are
\begin{align}
\begin{cases}
    \mathrm{cp}_2^{\rm Tri,2}(x)&=4\sqrt{3}\big(\alpha x^{2}-\frac{1}{2}\sqrt{x^{2}-\frac{1}{4}}\big),\\
\mathrm{cp}_1^{\rm Tri,2}(x)&=\frac{4}{\sqrt{3}}\big((\frac{\pi}{2}-6\alpha)x^{2}
+3\sqrt{x^{2}-\frac{1}{4}}\big),\\
\mathrm{cp}_0^{\rm Tri,2}(x)&=1-\frac{4}{\sqrt{3}}\big(\big(\frac{\pi}{2}-3\alpha\big)x^{2}
+\frac{3}{2}\sqrt{x^{2}-\frac{1}{4}}\big),\\
\mathrm{cp}_3^{\rm Tri,2}(x)&=\mathrm{cp}_4^{\rm Tri,2}(x)=0 .
\end{cases}
\end{align}
}

For the third regime where a common intersection exists, as shown in main-manuscript Fig.~4(c), corresponding to the range $
\frac{R_i}{\sqrt{3}}\le R_p \le \frac{\sqrt{3}}{2}R_i$, where the three disks have a triple overlap inside the cell, marked in green, and the union already covers the entire equilateral triangle, thus we have ${\color{black}\mathrm{cp}_0=0}$.

{\color{black}The sum of single circle contributions within the cell equals the area of three $60^\circ$ sectors, $A_{\rm sec}=3\times\frac{\pi}{6}R_p^2=\frac{\pi}{2}R_p^2$.}
The sum of the pairwise overlaps that lie inside the cell equals one half of each two disk lens is given in \eqref{s3-only 2},
and thus with inclusion exclusion on the cell,  the triple overlap area (marked as green) is
\begin{equation}
\begin{aligned}
A_{k=3}^{\rm Tri,3} &=
\mathcal A_{\mathrm{det}}^{\rm Tri}-A_{\rm sec}+A_{ k=2}^{\rm Tri,2}\\
&=  \mathcal A_{\mathrm{det}}^{\rm Tri}-\frac{\pi}{2}R_p^{2}+3\alpha R_p^{2}-\frac{3}{2}R_i a .
\end{aligned}
\end{equation}

{\color{black}
Hence the fractions covered by exactly $k$ disks are
\begin{align}
\begin{cases}
    \mathrm{cp}_3^{\rm Tri,3}(x)&= 1-\frac{2\pi}{\sqrt{3}}x^{2}
+\frac{12}{\sqrt{3}}\alpha x^{2}-\frac{6}{\sqrt{3}}\sqrt{x^{2}-\frac{1}{4}},\\
\mathrm{cp}_2^{\rm Tri,3}(x)&=-3+\frac{6\pi}{\sqrt{3}}x^{2}
-\frac{24}{\sqrt{3}}\alpha x^{2}+\frac{12}{\sqrt{3}}\sqrt{x^{2}-\frac{1}{4}},\\
\mathrm{cp}_1^{\rm Tri,3}(x)&=3-\frac{4\pi}{\sqrt{3}}x^{2}
+\frac{12}{\sqrt{3}}\alpha x^{2}-\frac{6}{\sqrt{3}}\sqrt{x^{2}-\frac{1}{4}},\\
\mathrm{cp}_0^{\rm Tri,3}(x)&=\mathrm{cp}_4^{\rm Tri,3}(x)=0 .
\end{cases}
\end{align}
}
For the final regime shown in main-manuscript Fig.~4(d), the range is
$\frac{\sqrt{3}}{2}R_i<R_p\le R_i$.
In a periodic triangular deployment, the coverage count inside the representative cell must include not only the three sensors at its vertices, denoted by $A$, $B$, and $C$, but also the three neighboring sensors located opposite its edges.
{\color{black}Let $h\triangleq\sqrt{3}R_i/2$ and $\gamma=\arccos(h/R_p)=\arccos(\sqrt{3}/(2x))$.}
The perception disk of the sensor opposite one edge enters the cell through that edge and forms a circular cap of area
\begin{align}
A_{\rm cap}=R_p^2\gamma-h\sqrt{R_p^2-h^2}
=R_p^2\gamma-h^2\tan\gamma .
\end{align}

To determine its coverage order, set $A=(0,0)$, $B=(R_i,0)$, $C=(R_i/2,h)$, and let $D_{AB}=(R_i/2,-h)$ be the sensor opposite edge $AB$.
For every point $\bm z=(u,v)$ in the cap, $0\le u\le R_i$, $v\ge0$, and
\begin{align*}
\|\bm z-C\|^2-\|\bm z-D_{AB}\|^2&=-4hv\le0,\\*
\|\bm z-A\|^2-\|\bm z-D_{AB}\|^2&=R_i u-R_i^2-2hv\le0,\\*
\|\bm z-B\|^2-\|\bm z-D_{AB}\|^2&=-R_i u-2hv\le0.
\end{align*}

{\color{black}These inequalities show that every point in the cap is covered by the three cell-vertex sensors and the sensor opposite the edge, giving exactly four observing sensors.}
The same argument applies to the other two edges.
Moreover, the three opposite-edge sensors are pairwise separated by $2R_i$, so their cap interiors are disjoint for $R_p\le R_i$ and no coverage order above four occupies positive area.
Normalizing one cap by $\mathcal A_{\mathrm{det}}^{\rm Tri}=\sqrt{3}R_i^2/4$, define
\begin{align}
\delta(x)\triangleq\frac{A_{\rm cap}}{\mathcal A_{\mathrm{det}}^{\rm Tri}}
=\frac{4}{\sqrt{3}}x^2\gamma-\sqrt{3}\tan\gamma .
\end{align}
If only the three vertex sensors are retained, opposite-edge clipping changes the Regime~3 expressions into
$\mathrm{cp}_2^{\rm Tri,3}(x)+3\delta(x)$ and
$\mathrm{cp}_3^{\rm Tri,3}(x)-3\delta(x)$.
After the three exterior neighbors are included, the fraction $3\delta(x)$ is transferred once more from exactly-three coverage to exactly-four coverage.
Therefore, the normalized coverage probabilities in this regime are
\begin{align}
\begin{cases}
\mathrm{cp}_0^{\rm Tri,4}(x)=0,\\
\mathrm{cp}_1^{\rm Tri,4}(x)=\mathrm{cp}_1^{\rm Tri,3}(x),\\
\mathrm{cp}_2^{\rm Tri,4}(x)=\mathrm{cp}_2^{\rm Tri,3}(x)+3\delta(x),\\
\mathrm{cp}_3^{\rm Tri,4}(x)=\mathrm{cp}_3^{\rm Tri,3}(x)-6\delta(x),\\
\mathrm{cp}_4^{\rm Tri,4}(x)=3\delta(x).
\end{cases}
\end{align}
At $x=\sqrt{3}/2$, $\delta(x)=0$, so the expressions are continuous with Regime~3.
At $x=1$, they give
$\mathrm{cp}_3^{\rm Tri,4}(1)=4-2\pi/\sqrt{3}\approx0.372401$ and
$\mathrm{cp}_4^{\rm Tri,4}(1)=2\pi/\sqrt{3}-3\approx0.627599$.
Furthermore, $P_{\rm loc}^{\rm Tri}=\mathrm{cp}_3^{\rm Tri}+\mathrm{cp}_4^{\rm Tri}$ equals the former aggregate at-least-three curve, so the task-level localizability probability is unchanged by this exact-order correction.
\end{proof}

\section{\textcolor{black}{Exact Early-Warning Areas of Finite Deployments}}\label{supp:early-warning}

{\color{black}
Let $\mathcal D$ denote the intended monitoring region and let $\mathcal C=\bigcup_{i=1}^{M}B(\mathbf s_i,R_p)$ be the union of the sensing disks. The early-warning area is $|\mathcal C\setminus\mathcal D|$. This definition counts only covered points outside the monitoring region and does not require its interior to be fully covered. Throughout this section, $x=R_p/R_i$ satisfies $0<x\le1$.
}

\subsection{\textcolor{black}{Triangular and Square Deployments}}\label{supp:early-warning-polygon}

{\color{black}
Normalize lengths by $R_i$. The triangular and square monitoring polygons have side length $L=N-1$, with one sensor at each unit-spaced boundary position. The exterior of either convex polygon can be partitioned, apart from sets of zero area, according to the nearest point on the polygon. Projection onto the interior of a side gives an outward perpendicular strip. Projection onto a vertex gives its exterior normal cone. These strips and cones are disjoint, so their covered areas can be added without counting overlaps twice.

We first show that sensors away from a side cannot extend coverage beyond the envelope of the sensors on that side. By symmetry, take the side to lie on $[0,L]\times\{0\}$ and the monitoring polygon above it. An exterior point in its strip is $\mathbf z=(u,-v)$, where $0<u<L$ and $v>0$. For a square-lattice sensor $\mathbf q=(i,j)$ with $j\ge1$, the boundary sensor $\mathbf s=(i,0)$ satisfies $\|\mathbf z-\mathbf q\|^2-\|\mathbf z-\mathbf s\|^2=j^2+2jv>0$.

For the triangular layout, write an interior-row sensor as $\mathbf q=(i+j/2,\sqrt{3}j/2)$, where $i,j$ are nonnegative integers, $j\ge1$, and $i+j\le L$. If $j$ is even, its vertical projection is a boundary sensor and is closer to $\mathbf z$. If $j$ is odd, put $a=i+j/2$ and choose the nearer of the boundary sensors at $a-1/2$ and $a+1/2$. Both sensors are present on the finite side. For this choice, $|u-s_x|^2=|u-a|^2-|u-a|+1/4$, and hence
\begin{equation}\label{supp:eq:side-dominance}
\|\mathbf z-\mathbf q\|^2-\|\mathbf z-\mathbf s\|^2
=\frac{3j^2}{4}+\sqrt{3}jv+|u-a|-\frac14>0.
\end{equation}
Thus, in either layout, the nearest sensor to an exterior point in the side strip lies on that side.

Between two consecutive boundary sensors, the distance along the side to the nearer sensor ranges from $0$ to $1/2$ and back to $0$. At horizontal distance $t$ from that sensor, the covered height in the outward direction is $\sqrt{x^2-t^2}$ when $t\le x$, and zero otherwise. The covered area associated with one unit gap is therefore
\begin{equation}\label{supp:eq:side-gap}
g(x)=2\int_0^{\min\{x,1/2\}}\sqrt{x^2-t^2}\,\mathrm dt
=\begin{cases}
\pi x^2/2,&0<x\le1/2,\\[1mm]
\frac12\sqrt{x^2-\frac14}+x^2\arcsin\!\left(\frac{1}{2x}\right),&1/2<x\le1.
\end{cases}
\end{equation}
Each side contains $N-1$ gaps. The strips consequently contribute $3(N-1)g(x)$ and $4(N-1)g(x)$ for the triangular and square polygons, respectively.

Next consider the normal cone of a vertex $\mathbf v$. Every point in this cone has the form $\mathbf z=\mathbf v+\mathbf w$, with $\mathbf w\cdot(\mathbf s-\mathbf v)\le0$ for every sensor $\mathbf s$ inside the polygon. It follows that
\begin{equation}\label{supp:eq:vertex-dominance}
\|\mathbf z-\mathbf s\|^2
=\|\mathbf w\|^2+\|\mathbf s-\mathbf v\|^2-2\mathbf w\cdot(\mathbf s-\mathbf v)
\ge\|\mathbf w\|^2.
\end{equation}
The vertex sensor is therefore nearest throughout its normal cone. The covered portion is exactly a sector of radius $x$, with angle equal to the exterior angle at the vertex. Since the exterior angles sum to $2\pi$, all vertex cones together contribute $\pi x^2$. Restoring the length scale gives
\begin{equation}\label{supp:eq:early-warning-polygon}
\left\{\begin{aligned}
&|\mathcal A_{\rm ew}^{\rm Tri}(x;N)|=R_i^2\bigl[3(N-1)g(x)+\pi x^2\bigr],\\
&|\mathcal A_{\rm ew}^{\rm Sq}(x;N)|=R_i^2\bigl[4(N-1)g(x)+\pi x^2\bigr].
\end{aligned}\right.
\end{equation}
The construction accounts for the actual sensing-disk envelope on every exterior strip and cone, including gaps between sensing disks.
}

\subsection{\textcolor{black}{Circular Deployments}}\label{supp:early-warning-circle}

{\color{black}
After normalization by $R_i$, the intended monitoring disk has radius $N$. Every sensor on an inner ring has distance at most $N-1$ from the origin. Since $x\le1$, its sensing disk lies within the monitoring disk and contributes no exterior area. It is therefore sufficient to consider the outermost ring, which contains $m_N=4$ sensors when $N=1$ and $m_N=8(N-1)$ sensors when $N\ge2$.

Partition the exterior into angular sectors of width $2\pi/m_N$, each centered on the radial direction of one outer-ring sensor. For an exterior point of radius $q\ge N$, its squared distance to an outer-ring sensor at angular separation $\theta$ is $q^2+N^2-2qN\cos\theta$. Thus, the sensor on the sector centerline is nearest throughout that sector. Its sensing-disk intersection with a ray satisfies
\begin{equation}\label{supp:eq:circle-ray}
q^2-2Nq\cos\theta+N^2\le x^2,
\qquad
q_+(\theta)=N\cos\theta+\sqrt{x^2-N^2\sin^2\theta},
\end{equation}
where $q_+(\theta)$ is the outer intersection radius whenever the ray reaches the sensing disk.

For $q\ge N$, the squared distance is nondecreasing in $q$. An exterior covered segment therefore exists precisely when the point at $q=N$ is covered. The distance of that point to the sensor is $2N\sin(|\theta|/2)$. Combining its coverage condition with the sector boundary gives $|\theta|\le\phi$, where $\phi=\min\{\pi/m_N,2\arcsin[x/(2N)]\}$. On these rays, the exterior covered segment runs from $N$ to $q_+(\theta)$. Symmetry within each sector and across the ring then gives
\begin{equation}\label{supp:eq:circle-area-integral}
\begin{aligned}
\frac{|\mathcal A_{\rm ew}^{\rm Cir}(x;N)|}{m_NR_i^2}
&=\int_0^\phi\bigl[q_+(\theta)^2-N^2\bigr]\,\mathrm d\theta\\
&=\int_0^\phi\Bigl[x^2-N^2+N^2\cos(2\theta)
+2N\cos\theta\sqrt{x^2-N^2\sin^2\theta}\Bigr]\,\mathrm d\theta.
\end{aligned}
\end{equation}
In the last term, the substitution $t=N\sin\theta$ yields $2\int_0^{N\sin\phi}\sqrt{x^2-t^2}\,\mathrm dt$. Evaluating this integral and the two elementary terms gives
\begin{equation}\label{supp:eq:early-warning-circle}
\begin{aligned}
&|\mathcal A_{\rm ew}^{\rm Cir}(x;N)|
=m_NR_i^2\Bigl[(x^2-N^2)\phi+\frac{N^2}{2}\sin(2\phi)\\
&\quad +N\sin\phi\sqrt{x^2-N^2\sin^2\phi}
+x^2\arcsin\!\left(\frac{N\sin\phi}{x}\right)\Bigr].
\end{aligned}
\end{equation}
This calculation retains the unfilled angular gaps when $\phi<\pi/m_N$ and avoids double counting where adjacent outer-ring sensing disks overlap. Dividing each early-warning area by its intended monitoring area gives the corresponding boundary-effect ratio $\beta^{\mathcal T}(x;N)$.
}

\section{\textcolor{black}{Detection and Localization Probabilities in Complete Finite Triangular and Square Deployments}}\label{supp:finite-task}

{\color{black}
Consider the complete nominal triangular or square deployment with $N\ge2$, including every sensor on its polygonal boundary. Targets are uniformly distributed over the respective polygonal monitoring region. For $0<x\le1$, we show that the finite-deployment detection and at-least-three-sensor probabilities coincide with their periodic-cell counterparts. The claim concerns $P_{\rm det}$ and $P_{\rm loc}$, rather than the complete exactly-$k$ distribution.
}

\begin{proof}\color{black}
Normalize lengths by $R_i$. The complete triangular monitoring region is tiled by unit equilateral triangles whose vertices all belong to the finite deployment. Fix one such cell, a vertex $\mathbf v$, and any triangular-lattice node $\mathbf q$ that is not a vertex of the cell. At each cell vertex $\mathbf w$, the lattice spacing gives $\|\mathbf w-\mathbf q\|\ge1$, while $\|\mathbf w-\mathbf v\|\le1$. The difference $\|\mathbf z-\mathbf q\|^2-\|\mathbf z-\mathbf v\|^2$ is affine in $\mathbf z$ and is nonnegative at all three cell vertices. It is therefore nonnegative at every point of their convex hull. Consequently, all three cell vertices are no farther from a target in the cell than any nonvertex lattice node.

If an omitted node outside the finite deployment covers a target, the three cell vertices already cover that target. Removing exterior nodes therefore changes neither the event of coverage by at least one sensor nor the event of coverage by at least three sensors. The finite deployment and the infinite triangular lattice have identical detection and localization indicators throughout each cell.

The complete square monitoring region is tiled by unit squares with all four vertices present. For an interior point of any one square, every other square-lattice node is more than one unit away. Indeed, after translating the cell to $(0,1)^2$, any nonvertex integer-lattice node has at least one coordinate outside $\{0,1\}$ and differs from the target by more than one in that coordinate. Thus, for $0<x\le1$, only the four cell vertices can cover an interior target. Removing sensors outside the finite deployment leaves both coverage events unchanged. Cell edges and equality cases have zero area and do not affect the probabilities for a uniformly distributed target.

The periodic lattice gives the same event-area fractions in congruent cells. Averaging the identical event indicators over all cells in either finite monitoring polygon therefore gives $P_{\rm det,fin}^{\mathcal T}(x;N)=P_{\rm det,cell}^{\mathcal T}(x)$ and $P_{\rm loc,fin}^{\mathcal T}(x;N)=P_{\rm loc,cell}^{\mathcal T}(x)$ for $\mathcal T\in\{\mathrm{Tri},\mathrm{Sq}\}$. In a triangular boundary cell, an absent exterior fourth observer may change exactly-four coverage into exactly-three coverage. This changes the individual coverage-order probabilities while preserving both task events, which explains why the stated equality does not extend to every finite triangular exactly-$k$ probability.
\end{proof}

\section{\textcolor{black}{Bounded Node Displacement}}\label{supp:drift}

{\color{black}
This section provides the complete proof of the sufficient radius margin in main-manuscript Section~V-C and the detailed numerical evaluation associated with main-manuscript Fig.~11.
}

\subsection{\textcolor{black}{Coverage Preservation}}\label{supp:drift-proof}

{\color{black}
Consider a fixed monitoring region $\mathcal A$ with finite positive area and nominal sensor coordinates $\{\mathbf s_i\}_{i=1}^{M}$. Let $R_0>0$ be the common nominal sensing radius. Suppose that every displaced coordinate $\widetilde{\mathbf s}_i$ satisfies $\|\widetilde{\mathbf s}_i-\mathbf s_i\|\le\delta$, where $\delta\ge0$ is the displacement bound. A common sensing radius $R_p\ge R_0+\delta$ after displacement is sufficient to retain every nominal sensor--target coverage incidence.
}

\begin{proof}\color{black}
To establish this condition, consider any target location $\mathbf z$ covered by nominal sensor $i$, so that $\|\mathbf z-\mathbf s_i\|\le R_0$. The triangle inequality gives
\begin{align*}
\|\mathbf z-\widetilde{\mathbf s}_i\|
&\le \|\mathbf z-\mathbf s_i\|+\|\mathbf s_i-\widetilde{\mathbf s}_i\|\\*
&\le R_0+\delta\le R_p.
\end{align*}
Thus, each sensor that originally covered $\mathbf z$ still covers it after displacement and radius compensation. The coverage count cannot decrease at any target location. For every $k=1,\ldots,M$, the nominal at-least-$k$ coverage event is therefore contained in the compensated event. Averaging over the unchanged monitoring region shows that the corresponding coverage probability cannot decrease.
\end{proof}

\subsection{\textcolor{black}{Numerical Evaluation}}\label{supp:drift-evaluation}

{\color{black}
We quantify the effect of bounded position uncertainty using the triangular and square candidates with $M_{\max}=100$ and $P_{\rm loc}\ge0.8$ in main-manuscript Table~V. The surveillance region remains fixed as the sensors move. Let $R_0$ denote the unrounded nominal radius satisfying this localization requirement and $P_{\rm det}\ge0.9$. The triangular case uses $M=91$, $R_i\simeq12.664\,\mathrm m$, and $R_0\simeq10.984\,\mathrm m$. The square case uses $M=100$, $R_i\simeq11.111\,\mathrm m$, and $R_0\simeq11.041\,\mathrm m$. All calculations retain the unrounded spacings and radius thresholds underlying main-manuscript Table~V. Let $\delta$ denote the maximum node displacement. We evaluate the sufficient radius margin established in Section~\ref{supp:drift-proof} by comparing $R_p=R_0$ and $R_p=R_0+\delta$.

For each layout, we displace every sensor independently and uniformly within a disk of radius $\delta$ around its nominal coordinate. We use $\delta/R_i\in\{0,0.01,0.02,0.05,0.10\}$ and $128$ independently displaced deployments at each level. Each displacement level is normalized by the corresponding deployment's nominal spacing $R_i$. These are controlled geometric sensitivity scenarios. Displaced sensors remain in the evaluation even if they move outside the original region. Each realization uses $2^{17}$ uniformly mapped, scrambled Sobol target points in that unchanged region. We compare the same displaced coordinates and target samples at $R_p=R_0$ and $R_p=R_0+\delta$, and evaluate main-manuscript Eqs.~(11)--(13) by counting all $M$ sensors without imposing a nominal-layout coverage-order limit.

At $\delta/R_i=0.05$, the uncompensated mean $P_{\mathrm{loc}}$ is $0.7842$ for the triangular deployment and $0.7976$ for the square deployment. With the additive radius margin, these values become $0.9277$ and $0.9364$. At $\delta/R_i=0.10$, the displacement bounds are $1.266$ and $1.111\,\mathrm m$, for the triangular and square deployments, respectively, giving compensated radii of $12.250$ and $12.152\,\mathrm m$.

To assess target-integration error separately, we re-evaluated $16$ fixed displaced deployments at each of the $5\%$ and $10\%$ levels using four independent scrambles of $2^{18}$ targets. For these fixed realizations, refinement changed the mean probability by less than $6.1\times10^{-5}$ and each individual estimate by less than $6.1\times10^{-4}$. Thus, the observed larger-displacement coverage loss is resolved by the numerical evaluation.
}